\documentclass{article}

\title{The Parametricity Axiom}
\author{Jem Lord}
\date{December 9, 2026}

\usepackage{amssymb}
\usepackage{amsmath}
\usepackage{amsthm}
\usepackage{microtype}
\usepackage{tikz}
\usepackage{tikz-cd}
\usetikzlibrary{decorations.pathmorphing}
\usepackage{manfnt} 
\usepackage{scalefnt} 
\usepackage{adjustbox} 
\usepackage{mathtools}
\usepackage{xcolor}
\usepackage[pdftex,pdfpagelabels,bookmarks,hyperindex,hyperfigures]{hyperref}
\usepackage[backend=bibtex]{biblatex}
\bibliography{bibliography-coherence.bib}
\usepackage{fontsize}
\usepackage[capitalise]{cleveref}

\newtheorem{thm}{Theorem}[subsection]
\newtheorem{prop}[thm]{Proposition}
\newtheorem{lemma}[thm]{Lemma}
\newtheorem{corol}[thm]{Corollary}
\newtheorem{constr}[thm]{Construction}
\theoremstyle{definition}
\newtheorem{defn}[thm]{Definition}
\newtheorem{remark}[thm]{Remark}
\newtheorem{example}[thm]{Example}

\newtheorem*{defn*}{Definition}

\newtheorem*{theorem*}{Theorem}

\definecolor{math-colour}{rgb}{0.9,0.5,0.0}

\newcommand{\defword}[1]{\textbf{#1}}
\newcommand{\defeq}{\coloneq}
\newcommand{\yeet}[1]{}
\definecolor{comment-colour}{rgb}{0.5,0.0,1.0}

\newcommand{\cat}[1]{\mathbf{#1}}
\newcommand{\ul}[1]{\underline{#1}}
\newcommand{\cC}{\mathcal{C}}
\newcommand{\cD}{\mathcal{D}}
\newcommand{\cE}{\mathcal{E}}
\newcommand{\cM}{\mathcal{M}}

\newcommand{\cP}{\mathcal{P}}
\newcommand{\cS}{\mathcal{S}}
\newcommand{\cT}{\mathcal{T}}
\newcommand{\cU}{\mathcal{U}}
\newcommand{\cV}{\mathcal{V}}

\newcommand{\bbA}{\mathbb{A}}

\newcommand{\bbI}{\mathbb{I}}
\newcommand{\bbM}{\mathbb{M}}
\newcommand{\bbN}{\mathbb{N}}
\newcommand{\bbP}{\mathbb{P}}
\newcommand{\bbR}{\mathbb{R}}

\renewcommand{\sl}{\mathsf{l}} 
\newcommand{\sr}{\mathsf{r}}
\renewcommand{\sc}{\mathsf{c}} 

\newcommand{\0}{\mathbf{0}}
\newcommand{\1}{\mathbf{1}}
\newcommand{\2}{\mathbf{2}}
\newcommand{\3}{\mathbf{3}}
\newcommand{\cube}{{\mbox{\mancube}}}

\newcommand{\Set}{\cat{Set}}

\newcommand{\Prop}{\mathsf{Prop}}

\newcommand{\Hom}{\operatorname{Hom}}
\newcommand{\Ob}{\mathrm{Ob}}
\newcommand{\fact}[1]{\operatorname{Fact}(#1)}

\newcommand{\polynat}{\mathsf{PolyNat}}

\newcommand{\FinNE}{\cat{FinSet}_{\neq\emptyset}}
\newcommand{\el}{\mathsf{el}}

\newcommand{\set}[2]{\left\{#1~\middle|~#2\right\}}
\newcommand{\PSh}[1]{\cat{PSh}(#1)}

\newcommand{\factl}[1]{\operatorname{fact}_L(#1)}
\newcommand{\factr}[1]{\operatorname{fact}_R(#1)}
\newcommand{\facteq}[1]{\operatorname{fact}_=(#1)}

\newcommand{\isos}[2]{\mathsf{Isos}_{#1}(#2)}
\newcommand{\constpath}[3]{\mathsf{cp}_{#1}(#2,#3)}

\newcommand\ScaleExists[1]{\vcenter{\hbox{\scalefont{#1}$\exists$}}}

\DeclareMathOperator*\bigexists{%
	\vphantom\sum
	\mathchoice{\ScaleExists{2}}{\ScaleExists{1.4}}{\ScaleExists{1}}{\ScaleExists{0.75}}}

\newcommand{\mor}[1]{\xrightarrow{#1}}
\newcommand{\angles}[1]{\left\langle#1\right\rangle}
\newcommand{\op}{\mathsf{op}}
\newcommand{\modal}{\lozenge}

\newcommand{\id}{\mathsf{id}}
\newcommand{\idl}{\mathsf{idl}}
\newcommand{\idr}{\mathsf{idr}}
\newcommand{\after}{\circ}
\newcommand{\refl}{\mathsf{refl}}
\newcommand{\ap}{\mathsf{ap}}
\newcommand{\fibre}[2]{{#1}^{-1}\{#2\}} 
\newcommand{\const}{\mathsf{const}}

\newcommand{\yon}{\mathbf{y}}
\newcommand{\polysuc}{\ul{\mathtt{suc}}}
\newcommand{\jankqedhere}{\vskip-22pt\qedhere\vskip11pt} 

\begin{document}

\maketitle

\begin{abstract}
	A new approach to parametric polymorphism is proposed: postulating a single general-purpose parametricity axiom, which may be directly assumed in many dependent type theories and proof assistants.
	The parametricity axiom implies special properties of the category of sets; this enables the derivation of parametricity results inside the theory using elementary reasoning.
	These properties hold for a wide range of categories and imply results such as automatic naturality of transformations, correctness of impredicative encodings, and higher coherence properties for wild categories.
	The parametricity axiom has many models, including toposes, internal presheaf categories, $(\infty,1)$-Grothendieck toposes, cubical assemblies, and internal presheaves of assemblies.
	The axiom states: for all small types $A : \cU$ and certain large types $L$ including $\cU$, all functions $L \to A$ are constant.
\end{abstract}

\section{Introduction} \label{section-A1}

	The goal of this paper is to promote parametricity metatheorems into theorems. Here's an example: construct for each set or type $A$ a total function $\alpha_A : A \times A \to A$. If you didn't use case analysis on $A$ to define $\alpha$,\footnote{This is necessary to ban definitions like ``if $A$ is $\{0,1\}$ then output $0$, otherwise output the first input''. More subtly, we also don't want to permit case analysis on $=_A$; for further discussion on what happens if we do, see \cref{parametricity-with-equality}.} then you either selected $(x,y) \mapsto x$ or $(x,y) \mapsto y$.
	
	In other words, there are only two definable members of $\prod_{A:\cU} A \times A \to A$.
	
	This is a consequence of parametricity results, which state that polymorphic functions ---members of types like $\prod_{A:\cU} A \times A \to A$ (families of functions $A \times A \to A$ which are defined over all types $A$)--- behave uniformly with regards to the type provided.
	
	However, just because there are only two \emph{definable} members of $\prod_{A:\cU} A \times A \to A$ doesn't mean there are only two members of $\prod_{A:\cU} A \times A \to A$, or that $\2 \cong \prod_{A:\cU} A \times A \to A$. Correspondingly, parametricity results are commonly \emph{meta}theorems: they are about a given language or theory $\cT$, instead of formulated inside $\cT$.
	
	
	The goal of this paper is to promote these metatheorems into theorems. This both enables parametricity theorems for a theory $\cT$ to be obtained in $\cT$, as they are formulated about from the parametricity axiom IPA (no extra judgement shapes, type formers, term formers, or $\equiv$-equations), and greatly widens the scope of what parametricity theorems can be applied to.
	
	For instance, compare the following two theorems, which both approximately say ``all transformations are natural'':
	
\begin{theorem*}[\textbf A]
	Suppose that in the theory $\mathcal{T}$ that $X : \cU \vdash F[X] : \cU$ and $X : \cU \vdash G[X] : \cU$ are given with $X$ appearing only covariantly in $F$ and $G$. For any $\vdash \alpha : \prod_{X:\cU} F[X] \to G[X]$, the naturality equation $X : \cU, Y : \cU, h : X \to Y \vdash G[h] \after \alpha_X \equiv \alpha_Y \after F[h] : F[X] \to G[Y]$ holds.
\end{theorem*}
	
\begin{theorem*}[\textbf B]
	Assume the universe $\cU$ satisfies the isomorph parametricity axiom (IPA). For all functors $F,G : \Set_\cU \to \Set_\cU$, all families $\alpha : \prod_{X : \Set_\cU} F(X) \to G(X)$ and all functions $h : X \to Y$, the naturality equation $G(h) \after \alpha_X = \alpha_Y \after F(h) : F(X) \to G(Y)$ holds.
\end{theorem*}
	
	Theorem A is a typical result obtained with relational parametricity, and Theorem B is obtained in this paper (as \cref{theorem-B-expanded}). Theorem B is in many aspects nicer than theorem A. For instance, Theorem B:
\begin{itemize}
	\item can be stated in natural language;
	\item is proved inside the type theory it is stated in;
	\item can be applied without any restrictions on the variables occurring free in the expressions $F$, $G$ and $\alpha$;
	\item can be applied to $F$ and $G$ which are functorial up to propositional equality ($=$) but not judgemental equality ($\equiv$ i.e.\ having the same normal form);
	\item can be used in the presence of axioms (such as countable choice, the limited principle of omniscience, or axioms from synthetic mathematics) which one may want to use when constructing such $F$, $G$ or $\alpha$;
	\item and is compatible with most extensions of the type theory.
\end{itemize}
	
	Moreover, theorem B remains true if $F,G : \Set_\cU \to \Set_\cU$ are replaced by $F,G : \cC \to \cD$ if $\cC$ is any category of algebras or Grothendieck topos and $\cD$ is any locally small category. Accepting such a parametricity axiom means you never again have to prove such transformations are natural. There are other significant consequences, particularly for impredicative or univalent reasoning, which are discussed later in \S1.2.
	
	Why accept the parametricity axiom IPA?
	
	Most common models $\bbM$ of dependent type theory can be extended to a new model $\bbM'$ without adding new terms to existing types, such that each universe $\cU$ of $\bbM$ is included in a universe $\cU' \supseteq \cU$ of $\bbM'$ where $\cU'$ satisfies IPA. If you care about type theory because you want to use it to reason inside such $\bbM$, then you may want to add IPA to your arsenal and work inside the larger model $\bbM'$. In particular, IPA is consistent and doesn't imply any `taboos' (like LPO, MP, all functions $\bbN \to \bbN$ being computable, all functions $\bbR \to \bbR$ being continuous, or the negation of any of these). It seems plausible that such $\bbM$ could include all models of dependent type theory satisfying UIP (including the initial one) but this is not known.
	
	
	In the presence of impredicativity, IPA implies that the impredicative encodings like $\prod_{X :\cU} X^X \to X^X$ for $\bbN$, $\prod_{X:\cU} (\prod_{i:I} A_i \to X) \to X$ for $\bigexists_{i:I} A_i$, and $\bigexists_{X:\cU} (X \times A + 1)^X \times X$ for $\mathsf{CoList}(A)$ all satisfy the desired universal properties and propositional $\eta$-rules.
	
	Homotopically, IPA implies that any `sufficiently-complete univalent wild category' has a \emph{unique} way of composing $k$ composable morphisms, so it's possible to state and obtain (infinitely much) coherence data.
	
\paragraph{The trick}
	Most of the proofs follow a general principle, which can be summarised as follows:
	
	Suppose you want to show that two values $s,t$ of type $T$ are equal. Write some expression $M[?] : T$ with a hole in it, such that filling that hole in with $c_0 : C$ gives a term $M[c_0]$ with $M[c_0] = s$ and filling it with $c_1 : C$ gives a term $M[c_1]$ with $M[c_1] = t$. If $C,M,c_0,c_1$ can be chosen as above \emph{such that all functions $C \to T$ are constant}, then in particular $M[c_0] = M[c_1]$ so $s = t$.
	
	Based on this, we build up an increasingly large library of types $C$ such that all functions from $C$ to $T$ are constant, and an increasingly large number of ways to take advantage of this library.
	
	It's very useful to arrange this data using category theory. This generalises the fruitful choice of $C$ where, for a given function $f : A \to B$, $C$ consists of quadruples of a type $X$, a function $l : A \to X$, a function $r : X \to B$ and an identification $f = r \after l$.
	
\paragraph{Section contents}
	
	\S1.2 describes how different users of type theories with different interests might use the results contained in this paper.
	\S2 introduces some preliminary facts about orthogonality.
	\S3 introduces the notion ``$\cC$ factors orthogonally to $\angles{T_i}_{i:I}$'' for a (wild) category $\cC$ and a type family $\angles{T_i}_{i:I}$, and uses this to derive many parametricity results.
	\S4 introduces the parametricity axioms, and shows how they can be used to show that many (wild) categories $\cC$ that occur in practice factor orthogonally to $\angles{A}_{A:\cU}$.
	\S5 builds several models of the parametricity axioms.
	
	Not all of these sections are dependent on previous sections.
	The dependency diagram between sections is
	
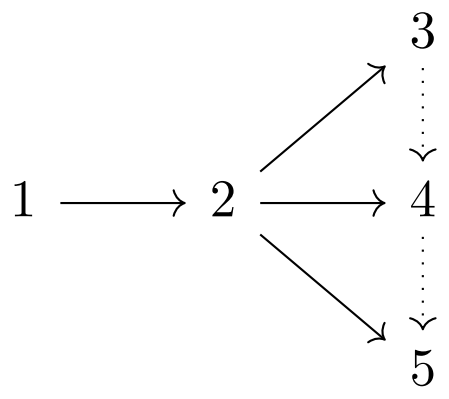
\[\begin{tikzcd}
		&   & 3 \\
		1 & 2 & 4 
		\\&   & 5
		\arrow[from=2-1, to=2-2]
		\arrow[from=2-2, to=1-3]
		\arrow[from=2-2, to=2-3]
		\arrow[from=2-2, to=3-3]
		\arrow[dotted, from=1-3, to=2-3]
		\arrow[dotted, from=2-3, to=3-3]
	\end{tikzcd}\]
	where a solid arrow indicates dependency between sections, and a dotted arrow indicates that the latter section mostly uses only definitions of the former.
	
	To be precise: \S4 depends only on \S2, \S3.0, \cref{definition-factorisation} and \cref{definition-factors-orthogonally}; \S5 depends only on \S2, \S4.0, \S4.1.0 and \S4.2.
	
\subsection{Foundations}
	
	The ambient theory this work is done in is quite weak, roughly amounting to a dependent type theory with $\1$, $\Pi$, $\Sigma$ and $=$ types, and function extensionality: that for any $f,g : \prod_{a:A} B_a$, $f = g$ iff $\prod_{a:A} f(a) = g(a)$.\footnote{In absence of ``all types are sets'' the homotopy type theorist will be relieved to recall from Exercise 2.16 of the HoTT Book \cite{HoTTBook} that this implies the obvious function is an equivalence.}. We do not need to assume UIP (that for any $p,q : a = b$ that $p = q$).
	
	A constructive set theory like CZF or IZF can be used in place of dependent type theory (see \cref{models-over-CZF} for the only complication). We can't directly work in simple type theories like System F, but can often still reason about them by embedding them into dependent type theories (such as embedding System F (or F$\omega$) into the Calculus of Constructions).
	
	The language used primarily follows the tradition of homotopy type theory. Readers not familiar with this may want to use the following dictionary:
\begin{center}
\begin{tabular}{|c|c|} \hline
	HoTT Terminology & Meaning  \\ \hline
	Type & Set \\
	$A$ is $\cU$-small & $A$ is a set in the universe $\cU$ \\
	the type $A$ is contractible & $\exists a:A. \forall b:A.~ a = b$ \\
	the type $A$ is a proposition & $\forall a,b : A.~ a = b$  \\
	$f : A \to B$ is an equivalence & $\forall b:B. \exists! a:A.~ f(a) = b$ \\
	$A \cong B$ & Set of equivalences $A \to B$ \\
	Path $p : a = b$ & Witness of the equality $a = b$ \\ 
	Dependent sum & Disjoint union $\sum$ \\ 
	Dependent product & Indexed product $\prod$ \\
	Judgemental equality $\equiv$ & Equal via expanding definitions \\ \hline
\end{tabular}
\end{center}
	
	A \defword{universe} in the context of this paper is a type $\cU$ and family $\el_\cU$ that is closed under $\1$, $\sum$, $\prod$ and $=$, and has a type $\0_\cU$ for which for any $A:\cU$, $(\0_\cU \to A) \cong \1$ and $(\0_\cU \to \cU) \cong \1$. $\el_\cU$ may be omitted when clear from context.
	
	For example, closure of $\el_\cU$ under $\sum$ types means that there will be a function $\bar\Sigma : \prod_{A :\cU} (\el_\cU(A) \to \cU) \to \cU$ with
	\[\el_\cU(\bar\Sigma_A B) \simeq \sum_{a : \el_\cU(A)} \el_\cU(B~a)\]
	wherein $X \simeq Y$ can be read as judgemental equality $\equiv$, equivalence $\cong$, or judgemental isomorphism i.e.\ a pair of functions $f : X \to Y$ and $g : Y \to X$ with $g(f(x)) \equiv x$ and $f(g(y)) \equiv y$. No results in this paper change based on choice of $\simeq$ used here, but judgemental isomorphism is chosen for concreteness.
	
	Almost always $\0_\cU = \0$ will be the empty type, but this is not required; $\cU$ can also be a (sub)universe corresponding to an open or closed modality.
	
	That the universe is only given by a type family (as opposed to having types as elements, or that there's some code-decode bijection between $\Gamma \vdash {?} ~ \mathsf{type}_i$ and $\Gamma \vdash {?} : \cU$) is necessary for us to be able to construct new universes, which is used in \cref{section-A5} to produce models for the parametricity axiom.

\subsection{Recipes for parametricity results}
	
	The results provided in the main body of this work are general-purpose and mostly not specialised to particular use-cases. Here we discuss how the results from later sections can be combined in order to be useful to a wide array of mathematical situations.
	
	There are three parametricity axioms; in decreasing order of strength, these are the univalent, realignment and isomorph parametricity axioms (UPA, RPA and IPA). These all express properties of a universe $\cU$; the isomorph parametricity axiom, for instance, states:
\begin{defn*}[IPA]
	The universe $\cU$ satisfies the isomorph parametricity axiom iff for all $\cU$-small types $T$:
\begin{itemize}
	\item All functions from $\cU$ to $T$ are constant
	\item For any type family $A : I \to \cU$, all functions from $\prod_{i:I} \sum_{B:\cU} A_i \cong B$ to $T$ are constant
\end{itemize}
\end{defn*}
	
	IPA is ``the parametricity axiom'': it is sufficient for obtaining the desired parametricity results, and the default one to use. The stronger axioms commonly hold in models, and sometimes give cleaner results.
	
\subsubsection{Organising parametricity with universes}
	
	Typically, universes are used to organise types by size, to avoid contradictions. There may be a hierarchy of universes
\[\begin{tikzcd}
	{\cU_0} & {\cU_1} & {\cU_2} & \cdots
	\arrow["\subseteq"{marking, allow upside down}, draw=none, from=1-1, to=1-2]
	\arrow["\subseteq"{marking, allow upside down}, draw=none, from=1-2, to=1-3]
	\arrow["\subseteq"{marking, allow upside down}, draw=none, from=1-3, to=1-4]
\end{tikzcd}\]
	organising types by size so that $\cU_0$ contains the ``small'' types, $\cU_1$ contains the ``large'' types, $\cU_2$ contains the ``very large'' types, and so on.
	
	Usually (including in \S1.2.3 and \S1.2.4) the parametricity axiom will hold for some of the universes of interest.
	Although the parametricity axioms only pertain to single universes, it's important to see how they will typically interact with hierarchies of universes and how universes can be used to organise parametricity.
	
	Typically in models of the axiom (besides those with an impredicative universe) there will be hierarchies of universes
\[\begin{tikzcd}
	{\Delta \cU_0} & {\Delta \cU_1} & {\Delta \cU_2} & \cdots \\
	{\widetilde\cU_0^\modal} & {\widetilde\cU_1^\modal} & {\widetilde\cU_2^\modal} & \cdots \\
	{\widetilde\cU_0} & {\widetilde\cU_1} & {\widetilde\cU_2} & \cdots
	\arrow["\subseteq"{marking, allow upside down}, draw=none, from=1-1, to=1-2]
	\arrow["\subseteq"{marking, allow upside down}, draw=none, from=1-1, to=2-1]
	\arrow["\subseteq"{marking, allow upside down}, draw=none, from=1-2, to=1-3]
	\arrow["\subseteq"{marking, allow upside down}, draw=none, from=1-2, to=2-2]
	\arrow["\subseteq"{marking, allow upside down}, draw=none, from=1-3, to=1-4]
	\arrow["\subseteq"{marking, allow upside down}, draw=none, from=1-3, to=2-3]
	\arrow["\subseteq"{marking, allow upside down}, draw=none, from=2-1, to=2-2]
	\arrow["\subseteq"{marking, allow upside down}, draw=none, from=2-1, to=3-1]
	\arrow["\subseteq"{marking, allow upside down}, draw=none, from=2-2, to=2-3]
	\arrow["\subseteq"{marking, allow upside down}, draw=none, from=2-2, to=3-2]
	\arrow["\subseteq"{marking, allow upside down}, draw=none, from=2-3, to=2-4]
	\arrow["\subseteq"{marking, allow upside down}, draw=none, from=2-3, to=3-3]
	\arrow["\subseteq"{marking, allow upside down}, draw=none, from=3-1, to=3-2]
	\arrow["\subseteq"{marking, allow upside down}, draw=none, from=3-2, to=3-3]
	\arrow["\subseteq"{marking, allow upside down}, draw=none, from=3-3, to=3-4]
\end{tikzcd}\]
	where the universes $\widetilde\cU_i^\modal$ will satisfy the parametricity axiom IPA. (See \cref{figure-universe-table} in \cref{section-A5} for a summary of the properties of these universes.) Moving rightwards in this diagram corresponds to an increase in the size of types the universe can contain, as for the ordinary universe hierarchies. 
	
	For our purposes, it can be useful to think of types as including `discrete' types and `connected' types, for which all functions from connected types to discrete types are constant. From this perspective (and often in a precise sense, when `discrete' means `$\modal$-modal' and `connected' means `$\modal$-connected') the $\Delta\cU_-$ are discrete universes of discrete types, the $\widetilde\cU_-^\modal$ are connected universes of discrete types, and the $\widetilde\cU_-$ are connected universes of arbitrary types; moving downwards corresponds to being `less discrete'.
	
	Additionally, usually $\Delta\cU_i$ is $\Delta\cU_{i+1}$-small, each of $\Delta\cU_i$, $\widetilde\cU_i^\modal$ and $\widetilde\cU_i$ are $\widetilde\cU_{i+1}$-small, but $\widetilde\cU_i^\modal$ is \emph{not} $\widetilde\cU_{i+1}^\modal$-small. 
	
	A universe $\cV$ which satisfies the parametricity axiom doesn't also satisfy LEM or have a subobject classifier (unless trivial) as $\mathsf{isEmpty} : \cV \to \Prop$ would be non-constant. However the universes $\Delta\cU_-$ and $\widetilde\cU_-$ may still possess subobject classifiers, and the $\Delta\cU_-$ may moreover satisfy LEM or the axiom of choice, as seen in the presheaf model of \cref{presheaves-model-rpa} and \cref{constant-universes-nice}.
	
\subsubsection{In general constructive-compatible mathematics}
	
	Typical results arising from relational parametricity are of the form ``if you explicitly write down a closed term $F$ of type $T$, then $F$ satisfies some equation/property obtained from the structure of the type $T$''. However this tells you nothing about whether \emph{internally} all $F$ in $T$ satisfy the property, and such results require an arduous detour; they are obtained not within the type theory itself but by reasoning about its metatheory.
	
	We do not have these shortcomings. The parametricity results obtained above are derived from an axiom (IPA) that one can add to the ambient theory of constructive mathematics $\cT$ one is working within. Parametricity results can be obtained in the same manner as ordinary mathematical results with much less detour. The results obtained are also stronger on account of being internal -- for example, whereas relational parametricity says that all closed terms of $\prod_{X :\cU} X^X \to X^X$ are of the form $f \mapsto f^n$ for some natural $n$, IPA implies that this map $\bbN \to \prod_{X :\cU} X^X \to X^X$ is an isomorphism (by \cref{polynat-is-nat} and \cref{ipa-implies-factor-orthogonally}).
	
	As IPA is an axiom, it can be combined with reasoning obtained under other axioms. For example, suppose one wants to do some functional analysis under the assumption of countable choice (e.g.\ so that all sequentially-complete metric spaces are also filter-complete) or that $[0,1]$ is compact (as a topological space). This is not a problem, and parametricity results can be applied here too, because the parametricity axiom can be assumed in parallel with other axioms.
	
	The results we get appear quite different to those typical of relational parametricity, in that they are all formulated in the language of category theory.
	\emph{This is a blessing!} Much of mathematics can be and is organised using categories already, so the results we get are instantly useful.
	
	For example, for nice enough categories we get that:
\begin{itemize}
	\item transformations are natural e.g.\ $\mathsf{map}_f(\alpha_A(a)) = \alpha_B(\mathsf{map}_f(a))$ for $A \mor{f} B$ (\cref{transformations-are-natural})
	\item that preserving $\id$ is sufficient for functoriality e.g.\ $\mathsf{map}_g \after \mathsf{map}_f = \mathsf{map}_{g \after f}$ from just $\mathsf{map}_\id = \id$ (\cref{functor-preserves-composition})
	\item that functors equal on objects are equal (\cref{functors-determined-by-object-actions})
	\item that the product of all objects of a category is initial e.g.\ the large product $\prod_{X:\cU,s:X \to X,z:X} (X,s,z)$ is isomorphic to $(\bbN,+1,0)$ (\cref{product-of-all-objects-is-initial})
\end{itemize}
	wherein most complete categories are `nice enough' by \cref{ipa-implies-factor-orthogonally}.

	There are also lots of models of the parametricity axiom. In particular one can obtain presheaf models as in \cref{presheaves-model-rpa} to get a universe $\cV$ satisfying RPA (hence IPA). Moreover, $\cV$ contains a copy $\Delta\cU \subseteq \cV$ of the base model's universe $\cU$ as a subuniverse, and most axioms which held of $\cU$ will also hold of $\Delta\cU$, see \cref{constant-universes-nice}. This lets one expand their internal logic (by moving to the presheaf category) and extend it with a universe satisfying RPA.

\subsubsection{In homotopy type theory}
	
	There is not, as of writing, a definition of ``$(\infty,1)$-category'' inside plain Homotopy Type Theory. So it is, of course, impossible to state theorems saying ``$\cC$ is an $(\infty,1)$-category'' or ``$F$ is an $(\infty,1)$-functor''. But, even if it were, one might imagine that the proofs of these things would be quite annoying, involving possibly an infinite tower of coherence conditions until all of the basic legwork and theory is set up.
	
	The Univalent Parametricity Axiom (\cref{axiom-upa}) states that $\cU$ is a univalent universe, and for all $\cU$-small types $A$, all functions $\cU \to A$ are constant. Under this axiom the situation is different, at least for a large class of $(\infty,1)$-categories. For a locally $\cU$-small wild category $\cC$, the property ``$\cC$ factors orthogonally to $\cU$'' (a consequence of ``$\cC$ is univalent and complete'' by \cref{upa-implies-factor-orthogonally}) implies by \cref{awesome-wild-cat-coherence} that there's a unique way to compose sequences of $k$ composable morphisms, for any $k$, subject only to the condition that a sequence of $\id$ is sent to $\id$. An infinite amount of coherence data follows from this single assumption.
	
	Suppose one has, through some elaborate procedure, defined some potential functors $F,G : \cat{Ring} \times \cat{Ab}\infty\cat{Grp} \to \cat{Ab}\infty\cat{Grp}$ and transformation $\alpha : F \Rightarrow G$ in HoTT -- or at least we suspect they're functors and a transformation, but we haven't yet managed to prove functoriality and naturality. Then under UPA, it would be sufficient to just prove that $F(\id,\id) = \id$, $G(\id,\id) = \id$, and some easy calculations about limits in $\cat{Ring}$ and $\cat{Ab}\infty\cat{Grp}$: \cref{awesome-wild-cat-coherence} gives that $F,G$ are fully coherent functors, \cref{transformations-are-natural} gives that $\alpha$ is natural, and \cref{upa-implies-factor-orthogonally} implies the requisite hypotheses hold.
	
	The assumption that UPA holds for some universes $\cU$ is reasonable: \cref{reflective-subuniverses-give-upa-models} gives an abundance of models of UPA, and \cref{upa-models-in-grothendieck-topoi} tells us that, if we wished to model in a Grothendieck $\infty$-topos $\cE$, there is a Grothendieck topos $\cE'$ which contains `copies' of the standard universes of $\cE$ (in a precise sense) which are each contained in superuniverses satisfying UPA. This indirectness is necessary: UPA for a universe $\cU$ contradicts the (weak) law of excluded middle holding for propositions in $\cU$ by \cref{wlem-sad} and contradicts $\Prop_\cU$ being $\cU$-small (as $A \perp A$ iff $A \cong 1$), but there's generally nothing to stop a universe $\cU$ being contained in a larger universe $\cV$ which satisfies UPA.
	
	Of course, UPA is not so miraculous to be a cure-all to coherence-related troubles. Even in the complete univalent categories which it works well with, it seems to be unhelpful for showing that monoidal structures are coherent or that the associativity law for monads holds. It does, however, let us define the concepts of ``coherent functor'' and ``coherent transformation'' between sufficiently-complete univalent categories, so a decent amount of their basic theory could be set up.
	
\subsubsection{With an impredicative universe}
	
	A universe $\cU$ is \defword{impredicative} when it is closed under \emph{all} products, even when the indexing type is not $\cU$-small. Although this approach has some drawbacks (for instance, like IPA, it precludes the possibility that $\cU$ contains the type of $\cU$-small propositions $\Prop_\cU$), it is often quite useful. This is especially the case for semantics of programming languages, as it enables direct interpretation of the type-quantification seen in parametric polymorphism (like $\mathsf{concat} : \forall \alpha. \mathsf{list}(\alpha) \times \mathsf{list}(\alpha) \to \mathsf{list}(\alpha)$ in System F) and enables encodings tricks for types like $\mathsf{list}(A) \defeq \forall \beta. (1 + A \times \beta) \to \beta$. An impredicative universe $\cU$ also (mostly) avoids the need for a hierarchy of universes above $\cU$, and type operations of interest typically stay in $\cU$.\footnote{An exception to this is the powerset operation $\cP(A) = A \to \Prop_\cU$ (also used to model nondeterminism), as $\cP(1)$ is never in $\cU$. However the restricted powerset $\cP_{\mathsf{ctb}}(A) \subseteq \cP(A)$ of countable subsets of $A$ does, and I believe this is also sufficient to model nondeterminism.}
	
	Historically the main occurrence of parametricity results was in this impredicative setting; Reynolds' relational parametricity \cite{ReynoldsRelationalParametricity} allows one to show that for a wide variety of closed type-polymorphic expressions $e$ that $e$ satisfies a corresponding parametricity result. For example, consider the impredicative encoding $\polynat \defeq \forall \alpha. (\alpha \to \alpha) \to \alpha \to \alpha$ of the natural numbers. Each number $n$ has a corresponding encoded $\ul{n} \defeq \lambda \alpha fx. f^n x$, and relational parametricity allows one to show that if $\vdash e : \polynat$ then for some natural number $n$ that $\vdash e \equiv \ul{n}$. However, relational parametricity is insufficient to show the equation $e : \polynat \vdash e (\polynat) (\ul{1+}) (\ul{0}) = e$ (where $\ul{1+}(n) = \lambda \alpha f x. f(n~\alpha f x)$) even though this holds for all $\ul{n}$ --- and indeed, there are models \cite{PolynatInPER} where this doesn't hold.
	
	Fortunately, the parametricity axiom implies that large products indexed by the universe are very well-behaved by \cref{product-of-all-objects-is-initial}. For instance, for any functor $F : \cU \to \cU$ the type $\prod_{X :\cU} (F(X) \to X) \to X$ is the product of all $F$-algebras hence the initial $F$-algebra via this and \cref{ipa-implies-select-categories-factor-orthogonally}, and similarly the type $\bigexists_{X:\cU}(X \to FX) \times X$ is the terminal $F$-coalgebra by \cref{terminal-coalgebra-construction} and \cref{ipa-implies-select-categories-factor-orthogonally}. It also implies that the existential type $\bigexists_{i:I} A_i \defeq \prod_{X:\cU} (\prod_{i:I} A_I \to X) \to X$ has its recursor, which eliminates into $\cU$-small types only, satisfy its $\eta$ rule propositionally.
	
	A close relative of the category of assemblies given by an internal presheaf model (\cref{assemblies-presheaf-model}) gives a universe roughly equivalent to the universe of PERs which satisfies the parametricity axiom RPA (and Church's thesis), and the related cubical assemblies model has its universe of cubical PERs satisfying UPA.
	Unfortunately, impredicative universes don't necessarily satisfy a parametricity axiom: the standard model of an impredicative universe, the category of assemblies, doesn't have such realignment types and is shown to not satisfy the parametricity axiom in \cref{assemblies-fail-rpa}.
	However, if there are enough realignment types (or the universe is univalent) then the (realignment) parametricity axiom isn't false for an impredicative universe by \cref{rpa-almost-holds-impredicatively}, suggesting that this is a standard axiom to consider when studying impredicative universes.
	
\paragraph{Acknowledgements}
	I would like to thank Jon Sterling for helpful feedback on drafts of this paper, Sean Moss for help with a very early version of this paper, and both Jon Sterling and Anuj Dawar for their patience as the size of this paper slowly ballooned out of control. The author has not used any LLM/AI during production of this paper.

\section{Orthogonality} \label{section-A2}

	Here we review some basic theorems about the property ``all functions $C \to T$ are constant''.

	For types $A$, $T$, and $t:T$, let $\const^{A,T}_t$ denote the function $\lambda\_.t : A \to T$. $A$ and $T$ may be omitted if clear from context.
	
	For types $A$ and $T$, a function $f : A \to T$ is \defword{constant} when there is some specified $t : T$ with $p : f = \const_t$.
	
	$A$ is \defword{left-orthogonal} to $T$ (written $A \perp T$) when every function $f : A \to T$ is constant in a unique way i.e.\ there exists a unique pair of a $t:T$ with $p : f = \mathsf{const}_t$. (Note that $A \perp T$ is \emph{not} the same as $T \perp A$.)
	
	$A \perp T$ is a property of $A$ and $A$ (see below), but ``$f : A \to T$ is constant'' is generally structure. Note that if UIP fails and $T$ is not a homotopy-set or $A$ is not inhabited then it may be possible that $f$ is constant in multiple ways -- being constant is additional structure, not a property.\footnote{In particular, assuming univalence, note that if $G$ is a group then every function $f : 2 \to BG$ is merely constant, but $2 \perp G$ iff $G \cong 1$.}
	
\begin{lemma}
	$A$ is left-orthogonal to $T$ iff the function $\const^{A,T}_- : T \to (A \to T)$ is an equivalence.
\end{lemma}
\begin{proof}
	For any $\tau : A \to T$, the type``$\tau$ is constant'' is equivalent to the fibre of $f$ under $\const^{A,T}_-$, so ``$\tau$ is constant'' is always contractible iff $\const^{A,T}_-$ is an equivalence.
\end{proof}
	
\begin{lemma}\label{all-const-implies-orthogonal}
	If $A$ is inhabited and every function $\tau : A \to T$ is constant then $A$ is left-orthogonal to $T$.
\end{lemma}
\begin{proof}
	If every function $\tau : A \to T$ is constant then $\const A T$ has a section (with section given by witness of constancy). As there is some $a : A$, $t \mapsto t(a)$ is a retraction of $\const^{A,T}_-$. Hence $\const^{A,T}_-$ is an equivalence.
\end{proof}
	
	We briefly note that our setting is necessarily not classical. Let $\Prop$ be a type of propositions, satisfying $(\varphi \leftrightarrow \psi) \to \varphi = \psi$ (propositional extensionality). The \defword{weak law of excluded middle} (WLEM) states that for all propositions $\phi : \Prop$, $\neg \phi \lor \neg\neg \phi$. 

\begin{prop}\label{lem-sad}
	Assume LEM. For sets $A,B$, $A \perp B$ iff either $A \cong 1$, $B \cong 1$ or $A$ is non-empty and $B$ is empty.
\end{prop}
\begin{proof}
	Proceed by case analysis on the cardinality of $A \to B$. If $A \to B$ is empty, then $B$ must be empty and $A$ must be nonempty. If $A \to B$ has $1$ element, then $B$ has one element also (as $B \cong (A \to B)$, by $A \perp B$). If $A \to B$ has multiple elements then $B$ has multiple elements and $A$ has $1$ element (otherwise define a nonconstant function out of $A$ by case analysis).
\end{proof}

\begin{prop}\label{wlem-sad}
	WLEM is equivalent to the existence of a non-constant\footnote{here we take a function $f$ to be non-constant iff there are $a,b$ with $f(a) \neq f(b)$} function $f : \Prop \to \2$.	
	$\Prop \perp \2$ is equivalent to $\neg$WLEM.
\end{prop}
\begin{proof}
	Equality in $\2$ is $\neg\neg$-stable and any $p : \Prop$ is not not in $\bot,\top$, so $f : \Prop \to \2$ is constant iff $f(\top) = f(\bot)$. Constancy of $f$ is $\neg\neg$ stable, so $\Prop \perp \2$ iff no function $\Prop \to \2$ is non-constant.
	
	Suppose WLEM holds. We can define a non-constant function $f : \Prop \to \2$ by $f(\phi) = 0$ if $\neg \phi$ and $f(\phi) = 1$ if $\neg \neg \phi$.
	
	Let $f : \Prop \to \2$ be non-constant, so that $f(\top) \neq f(\bot)$; suppose without loss of generality that $f(\top) = 1$ and $f(\bot) = 0$. Then for any proposition $\phi$, $f(\phi) = 0$ or $f(\phi) = 1$, so $\phi \neq \top$ or $\phi \neq \bot$, so $\neg \phi \lor \neg \neg \phi$ and WLEM holds.
\end{proof}
	
	Hence in order to use our techniques, we are unable to globally assume the law of excluded middle and use classical mathematics. This is not a significant obstacle, even for the development of classical mathematics: we can have a classical universe $\cU$ contained in a larger universe $\cV$ in which the parametricity results are obtained. In particular, we may assert that $\cU$ supports classical mathematics, as seen in the presheaf model \cref{presheaves-model-rpa} and \cref{constant-universes-nice}.
	
\begin{prop}\label{right-orthogonality-closure}
	For any type $C$, the types $T$ with $C \perp T$ are closed under arbitrary products, dependent sum, and path/equality types.
\end{prop}
\begin{proof}
	Suppose $C \perp T_i$ for each $i:I$. Then the composite
\begin{align*}
	C \to \prod_{i:I} T_i
	&\cong \prod_{i:I} C \to T_i \\
	&\cong \prod_{i:I} T_i
\end{align*}
	is inverse to $\const^{C,\prod_{i:I} T_i}_-$, so $\const^{C,\prod_{i:I} T_i}_-$ is an equivalence.
	
	Suppose $C \perp T$ and for each $t:T$, $C \perp S_t$. Then the composite
\begin{align*}
	C \to \sum_{t:T} S_t
	&\cong \sum_{f : C \to T} \prod_{c:C} S_{f(c)} \\
	&\cong \sum_{t:T} \prod_{c:C} S_{t} \\
	&\cong \sum_{t:T} S_{t}
\end{align*}
	is inverse to $\const^{C,\sum_{t:T} S_t}$, so $\const^{C,\sum_{t:T} S_t}$ is an equivalence.
	
	Suppose $C \perp T$. Note $C \perp \sum_{a,b:T} a=b$. Let $h$ be the composite of the chain of equivalences
\begin{align*}
	\sum_{a,b:T} (a=b)
	&\cong C \to \sum_{a,b:T} a=b \\
	&\cong \sum_{f,g:C \to T} \prod_{c:C} f(c) = g(c) \\
	&\cong \sum_{a,b:T} C \to (a = b).
\end{align*}
	
	Then calculation reveals that $h(a,b,p) = (a,b,\lambda c.p)$, so $C \perp (a = b)$ for all $a,b : T$.
\end{proof}
	
\begin{constr}
	If $A \perp T$ and $f : A \to T$ and $a,b : A$, there is a path $\constpath fab : f(a) = f(b)$.
\end{constr}
\begin{proof}
	There is a unique pair $(t : T, p : f = \mathsf{const}_t)$ by $A \perp T$. Let $\constpath fab = \ap_{\lambda g.g a}(p) \cdot \ap_{\lambda g.g b}(p)^{-1}$.
\end{proof}
	
\begin{lemma}\label{constant-path-is-action-path-sometimes}
	Suppose that $A \perp T$, $f : A \to T$, $a,b : A$. If $p : a = b$, then $\constpath fab = \ap_f(p)$.
\end{lemma}
\begin{proof}
	Path induction on $p : a = b$ simplifies $\constpath fab = \ap_f(p)$ to $u \cdot u^{-1} = \refl$ for $u \equiv \ap_{\lambda g.g a}(\refl)$.
\end{proof}
	
\begin{lemma}\label{orthogonality-constant-path-is-refl-sometimes}
	Suppose that $(\sum_{a:A} B_a) \perp T$, $\tau : A \to T$, $a : A$ and $b_0, b_1 : B_a$. If $b_0 = b_1$ then $\constpath{\tau \after \pi_A}{(a,b_0)}{(a,b_1)} = \refl_{\tau(a)}$.
\end{lemma}	
\begin{proof}
	Immediate by induction on the provided path $b_0 = b_1$ and \cref{constant-path-is-action-path-sometimes}.
\end{proof}
	
	
\begin{corol}\label{prop-is-orthogonal-corollary}
	Suppose $\cU$ is univalent and that $a_0 \neq a_1 : A$ and $A$ is locally $\cU$-small. If $A \perp T$ then $\Prop_\cU \perp T$.
\end{corol}
\begin{proof}
	Define $f : A \times \Prop \to \Prop$ by $f(a,\varphi) = (a = a_1) \to \varphi$. Then $f(a_0,\varphi) = \top$ and $f(a_1,\varphi) = \varphi$ and $A \perp T$ so $\Prop_\cU \perp T$.
\end{proof}
	
	The types $C$ with $C \perp T$ unfortunately aren't generally closed under products. It is still useful to have a criterion for which the product of many types $C_i$ with $C_i \perp T$ satisfies $\left(\prod_i C_i\right) \perp T$.
	
\begin{prop}\label{connected-product-of-connected-types}
	Suppose that $\angles{C_i}_{i:I}$ is a family of types each with $c_i : C_i$ and $C_i \perp T$. Then the following are equivalent:
\begin{enumerate}
	\item For any type $B$ and function $j : B \to I$, the product $\prod_{b:B} C_{j(b)}$ is left-orthogonal to $T$
	\item The product $\prod_{i:I} C_i \to C_i$ is left-orthogonal to $T$
\end{enumerate}
\end{prop}
\begin{proof}
	Clearly (1) implies (2) by taking $B$ to be $\sum_{i:I} C_i$ and $j : B \to I$ to be projection.
	
	Suppose (2) and let $B$ and $j : B \to I$ be as above and $\tau : \left(\prod_{b:B} C_{j(b)}\right) \to T$.
	
	For each $d : \prod_{b:B} C_{j(b)}$ define $M_d : \left(\prod_{i:I} C_i \to C_i\right) \to T$ as $M_d(n) = \tau(b \mapsto n_{j(b)}(d_b))$. Then
	\[M_d(i \mapsto \id_{C_i}) = \tau(b \mapsto \id_{C_i}(d_b)) = \tau(d)\]
	and
	\[M(i \mapsto \const_{c_i}) = \tau(b \mapsto \const_{c_{j(b)}}(d_b)) = \tau(b \mapsto c_{j(b)})\]
	so as $M_d$ is constant,
	\[\tau(d) = M_d(i \mapsto \id_{C_i}) = M_d(i \mapsto \const_{c_i}) = \tau(b \mapsto c_{j(b)})\]
	so $\tau$ is constant with value $\tau(b \mapsto c_{j(b)})$.
\end{proof}

\begin{prop}\label{orthogonality-from-bridges}
	Suppose $B$ has elements $0,1 : B$, for each $i:I$ that $C_i$ is a type with $c_i:C_i$, and there are functions $f_i : B \times C_i \to C_i$ such that $f_i(0,d) = c_i$ and $f_i(1,d) = d$ hold for all $d : C_i$. Then if all functions $h : B \to T$ have $h(0) = h(1)$ (e.g.\ if $B \perp T$) then $\left(\prod_{i:I} C_i\right) \perp T$.
\end{prop}
\begin{proof}
	Given $\tau : \left(\prod_{i:I} C_i\right) \to T$ and $d : \prod_{i:I} C_i$, we show that $\tau(d) = \tau(i \mapsto c_i)$. By assumption $b \mapsto \tau(i \mapsto f_i(b,d)) : B \to T$ satisfies $\tau(i \mapsto f_i(0,d)) = \tau(i \mapsto f_i(1,d))$, so
	\[\tau(i \mapsto c_i) = \tau(i \mapsto f_i(0,d)) = \tau(i \mapsto f_i(1,d)) = \tau(i \mapsto d_i) = \tau(d)\]
	which is sufficient as $C$ is inhabited.
\end{proof}

\subsection{Modalities}
	
	Fix a universe $\cV$.
	
	The notion of modality has several equivalent presentations; for an introduction in the context of HoTT see \citetitle{Modalities} \cite{Modalities}.
	
\begin{defn}
	A \defword{modality} is an operation $\modal : \cV \to \cV$ on types which is equipped with:
\begin{itemize}
	\item for each $A : \cV$, a function $\eta_A : A \to \modal A$
	\item such that for every $A : \cV$, $B : \modal A \to \cV$, the map
	\[-\after\eta_A : \prod_{z : \modal A} \modal B(z) \to \prod_{a : A} \modal B(\eta_A a)\]
	is an equivalence.
\end{itemize}
\end{defn}
	
	The above definition of modality is equivalent to Definition 1.2 of \emph{op.\ cit}.
	
	For the remainder of the section, fix a modality $\modal$. A type $T$ is \defword{$\modal$-modal} if $\eta_T : T \to \modal T$ is an equivalence. A type $C$ is \defword{$\modal$-connected} if $\modal C$ is contractible.

\begin{prop}
	If $C$ is $\modal$-connected and $T$ is $\modal$-modal then $C \perp T$.
\end{prop}
\begin{proof}
	The function
	\[-\after\eta_C : \prod_{\_ : \modal C} \modal T \to \prod_{\_ : C} \modal T\]
	is an equivalence. Via that $\eta_T : T \cong \modal T$ and $\modal C \cong \1$ we get that $\const^{C,T}_-$ is the composite of the equivalences \[T \cong \modal T \cong (\modal T)^{\1} \cong (\modal T)^{\modal C} \cong (\modal T)^C \cong T^C~.\]
	\jankqedhere
\end{proof}
	
	Write $\cV^\modal$ for the subuniverse of $\cV$ on types which are $\modal$-modal.
\begin{prop}
	$\cV^\modal$ contains all types of the form $\modal A$ for $A : \cV$, contains $\1$ and closed under dependent sums, path types, and $A$-indexed products for any $A$ in $\cV$.
\end{prop}
\begin{proof}
	See Lemma 1.14 and Theorem 1.16 of \citetitle{Modalities} \cite{Modalities}.
\end{proof}
	
	In the presence of higher inductive types, it is easy to construct many modalities.
	
	Let $B$ be a family of types in $\cV$ indexed by a type $I : \cV$. A type $T$ is \defword{$B$-null} iff each $B_i$ is left-orthogonal to $T$.
	
\begin{thm}\label{modality-from-HITs}
	Suppose that $\cV$ is a universe which admits HITs (or is a universe of sets and admits QITs).
	
	There is a modality $\modal_B$ on $\cV$ such that $\cV^{\modal_B}$ consists of precisely the $B$-null types.
\end{thm}
\begin{proof}
	See Theorem 2.16 and Theorem 2.17 of \citetitle{Modalities} \cite{Modalities}. 
\end{proof}

\section{Parametricity theorems} \label{section-A3}

	The parametricity results we shall obtain will be statements formulated in terms of categories -- for example, that under certain hypotheses that all unnatural transformations between $F,G : \cC \to \cD$ are natural.
	This generally follows from that, informally, the collection of all objects of the category $\cC$ (and of its slices/coslices) is `connected' or `indiscrete', and the $\hom_\cD(d,d')$ are `discrete', so that all functions from the former to the latter are constant.
	
	Instead of just focusing on when this happens for particularly nice categories, like $\Set$, results are stated in (approximately) their full generality, which requires first defining some weakenings of `category', `natural transformation' etc.
	Our results are suitable both for ordinary $1$-categories and for some potentially-incoherent wild categories. In the interests of generality, results are stated for wild categories.
	
\begin{remark}
	The reader not interested in higher categories may safely refer to the equations
\begin{align*}
	\text{wild category} &= \text{category, minus associativity} \\
	\text{wild functor} &= \text{functor, minus preserving composition} \\
	\text{wild transformation} &= \text{natural transformation, minus naturality}
\end{align*}
	and then proceed to the next subsection.
\end{remark}
	
\begin{defn}
	A \defword{magmoid} $\cC$ consists of:
\begin{itemize}
	\item a type $\Ob_\cC$ of objects and for each $X,Y$ in $\Ob_\cC$, a type $\hom_\cC(X,Y)$ of arrows from $X$ to $Y$.
	\item for objects $X,Y,Z$ and arrows $X \mor{f} Y \mor{g} Z$ an arrow $X \mor{g \after f} Z$.
\end{itemize}
	A \defword{wild category} $\cC$ is a magmoid which further has:
\begin{itemize}
	\item for all objects $X$ an arrow $X \mor{\id_X} X$
	\item for all $X \mor{f} Y$ unitors $\sl_f : \id_Y \after f = f$ and $\sr_f : f \after \id_X = f$
	\item for all objects $X$ a coherence law $\sc_X : \sl_{\id_X} = \sr_{\id_X}$
\end{itemize}
	And lastly, a \defword{$1$-category} is (as usual) a wild category where each $\hom_\cC(X,Y)$ is a h-set and which is associative in that for any $X \mor{f} Y \mor{g} Z \mor{h} W$, $h \after (g \after f) = (h \after g) \after f$.
\end{defn}
	
	Whenever $\cC$ is a (wild) category, $\Hom(\cC)$ is the $\Ob_\cC \times \Ob_\cC$-indexed type family $\hom_\cC(-,-)$.
	
\begin{remark}
	The notion of wild category used here is unusual in that it lacks an associator and includes a unitor coherence homotopy. The associator is excluded as we usually don't need it, and as we would like to be able to derive associativity from appropriate coherence hypotheses anyway (see \cref{wild-category-associativity}).
	
	The unit coherence homotopy is useful to have, but also makes wild categories nicer in a precise sense: with it, the additional structure of a wild category atop a reflexive quiver actually exists uniquely in many cases of interest by \cref{unique-wild-cat-structure}.
\end{remark}
	
	There is a natural notion of wild category homomorphism --- a map on objects and morphisms with paths for preservation of composition, identity arrows, left unitors, right unitors, and unitor coherences --- which we won't have use for.
	
	Instead, a \defword{wild functor} $F : \cC \to \cD$ consists of a function $F : \Ob_\cC \to \Ob_\cD$, for objects $X,Y$ of $\cC$ a function $F : \hom_\cC(X,Y) \to \hom_\cD(FX,FY)$ and for any object $X$ of $\cC$ a path $F^=_X : F(\id_X) = \id_{FX}$. For wild functors $F,G : \cC \to \cD$, a \defword{wild transformation} $\alpha : F \to G$ consists of for each object $X$ of $\cC$ an arrow $FX \mor{\alpha_X} GX$.
	
\begin{prop}\label{magmoid-left-unit-right-unit}
	For $\cC$ a magmoid, the data of being a wild category is equivalent to giving every object $X$ a left identity $\idl_X$ with left unitor and a right identity $\idr_X$ with right unitor.\footnote{This data unfortunately is not a property of a magmoid -- consider the unique magmoid with two objects $0$,$1$ and with $\hom(0,0) = \{\id\}$, $\hom(1,1) = \{\id\}$, $\hom(1,0) = \emptyset$, $\hom(0,1) = S^1$.}
\end{prop}
\begin{proof}
	Fix $\cC$ a magmoid and suppose that each object $X$ has a left identity $\idl_X$ with left unitors $\sl_f : f = \idl \after f$ and a right identity $\idr_X$ with right unitors $\sr_f : f = f \after \idr$.
	
	Consider the following additional data extending this: paths $p_X : \idl_X = \idr_X$, (so that we can transfer over the unitors $\sr'_f : f = f \after \id$ as $\sr_f \cdot (f \after p_X)$) and paths $\sc_X : l_{\idl_X} =_{\idl_X \after \idl_X = \idl_X} ({\idl_X} \after p_X) \cdot \sr_{\idl_X}$. The total data of the left/right identity/unitors precisely furnishes $\cC$ with the structure of a wild category with identities $\idl_X$, unitors $\sl_f$ and $\sr'_f$ and coherences $\sc_X$.
	
	On the other hand, the additional data is contractible: via the equivalences
\begin{align*}
	& (\sl_{\idl_X}
	=_{\idl_X \after \idl_X = \idl_X}
	({\idl_X} \after p_X) \cdot \sr_{\idl_X}) \\
	\cong~ & (\sl_{\idl_X} \cdot \sr_{\idl_X}^{-1}
	=_{\idl_X \after \idl_X = \idl_X \after \idr_X}
	({\idl_X} \after p_X)) \\
	\cong~ & (({\idl_X} \after)^{-1}(\sl_{\idl_X} \cdot \sr_{\idl_X}^{-1})
	=_{\idl_X = \idr_X}
	p_X)
\end{align*}
	$\sc_X$ (which is a member of the first type in the chain of equivalences above) says precisely that $p_X$ is a specific path.
\end{proof}
	
\begin{corol}
	Given the data of a magmoid $\cM$ with identity morphisms $\id_-$, left unitors $\sl_-$ and right unitors $\sr_-$, we can make $\cM$ into a wild category with the same identity morphisms $\id_-$ and same left unitors (or, symmetrically, same right unitors $\sr_-$).
\end{corol}
\begin{proof}
	We can treat $\cM$ as having separate left identity $\idl_- \equiv \id_-$ and right identity $\idr_- \equiv \id_-$, and then apply \cref{magmoid-left-unit-right-unit}, noting the proof thereof doesn't change the identity morphisms $\id_-$ or left unitors $\sl_-$.
\end{proof}
	
\subsection{Obtaining parametricity results via factorisations}
	
	In general, we will obtain many theorems to the effect of that if $\cC$ ``factors orthogonally to'' $\Hom(\cD)$ (defined below), then constructions which send arrows of $\cC$ to arrows or arrow-identifications in $\cD$ will be parametric. This condition will often hold; \cref{section-A4} will provide many instances (such as \cref{ipa-implies-factor-orthogonally}) where $\cC$ factors orthogonally to $\el_\cU$, and hence to $\Hom(\cD)$ for any locally $\cU$-small $\cD$.
	
\begin{defn}\label{definition-factorisation}
	Let $\cC$ be a wild category and $A \mor{f} B$ be a morphism in $\cC$. Then a \defword{factorisation} of $f$ is a quadruple consisting of an object $X$, a morphism $A \mor{f_l} X$, a morphism $X \mor{f_r} B$ and an identification $f_i : f_r \after f_l = f$; this will be denoted $(f_i : f = A \mor{f_l} X \mor{f_r} B)$ or simply $(A \mor{f_l} X \mor{f_r} B)$ when $f_i$ and $f$ are clear from context (or when the choice of $f_i$ isn't relevant).
	
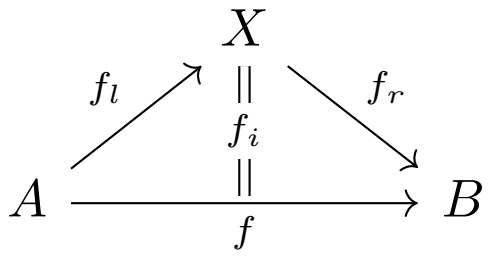
\[\begin{tikzcd}
	& X \\
	A & {} & B
	\arrow["{f_r}", from=1-2, to=2-3]
	\arrow["{f_l}", from=2-1, to=1-2]
	\arrow[""{name=0, anchor=center, inner sep=0}, "f"', from=2-1, to=2-3]
	\arrow["{f_i}"{description}, equals, from=1-2, to=2-2]
\end{tikzcd}\]
	
	Note that if the $\hom(X,Y)$ are all sets, it doesn't matter which $f_i$ is used as they're all equal.
	
	The collection of all factorisations of $f$ is denoted $\fact f$.
	For any morphism $A \mor{f} B$, we in particular have the \defword{trivial left factorisation} $\factl f = (\sl_f : f = A \mor{f} B \mor{\id_B} B)$ (see below left) and \defword{trivial right factorisation} $\factr f = (\sr_f : f = A \mor{\id_A} A \mor{f} B)$ (see below right).
	
\[\begin{tikzcd}
	& B &&&& A \\
	A & {} & B && A & {} & B
	\arrow["{\sl_f}"{description}, equals, from=1-2, to=2-2]
	\arrow["{\id_B}", from=1-2, to=2-3]
	\arrow["{\sr_f}"{description}, equals, from=1-6, to=2-6]
	\arrow["f", from=1-6, to=2-7]
	\arrow["f", from=2-1, to=1-2]
	\arrow["f"', from=2-1, to=2-3]
	\arrow["{\id_A}", from=2-5, to=1-6]
	\arrow["f"', from=2-5, to=2-7]
\end{tikzcd}\]
	
	Lastly, there is a path $\facteq A : \factl{\id_A} = \factr{\id_A}$ provided by the unit coherence $\sc_A : \sl_{\id_A} = \sr_{\id_A}$ (which is reflexivity on objects and morphisms).
\end{defn}

	When the wild category $\cC$ is an actual $1$-category and $A \mor{f} B$, $\fact f$ can be identified with the type of objects of the slice-coslice category $({}_{A/}\cC)_{/f} \cong {}_{f/}(\cC_{/B})$ and $\factl f$ and $\factr f$ with with the terminal and initial objects respectively.
	
	We can now state the key concept needed for the parametricity theorems.
\begin{defn}\label{definition-factors-orthogonally}
	Let $\cC$ be a wild category and $\angles{T_i}_{i:I}$ be a type family. $\cC$ \defword{factors orthogonally to} $\angles{T_i}_{i:I}$ iff for every morphism $f$ of $\cC$ and each $i:I$, $\fact f \perp T_i$.
\end{defn}

	The most important case is when $\cC$ factors orthogonally to the family $\Hom(\cD) \defeq \angles{\hom_\cD(d,d')}_{d,d':\cD}$ of hom-types in some `target' wild category $\cD$ (often $\cC$ itself). Note that when $\cC$ is locally small, this will follow from $\cC$ factoring orthogonally to the family $\el_\cU$ of all $\cU$-small types; as a rule of thumb, the parametricity axiom implies that most complete categories $\cC$ factor orthogonally to $\el_\cU$ (see \cref{ipa-implies-factor-orthogonally} for a more precise statement).
	
	If we're willing to assume hypotheses like `$\cC$ factors orthogonally to $\Hom(\cD)$', then we can start obtaining parametricity results! Let's start with naturality.
	
\begin{prop}\label{transformations-are-natural}
	Let $\cC,\cD$ be wild categories such that $\cC$ factors orthogonally to $\Hom(\cD)$. Let $F,G : \cC \to \cD$ be wild functors and $\alpha : F \to G$ be a wild transformation.
	Then $\alpha$ is natural: for any $A \mor{f} B$ in $\cC$ the diagram
\[\begin{tikzcd}
	FA & FB \\
	GA & GB
	\arrow["{\alpha_A}"', from=1-1, to=2-1]
	\arrow["{\alpha_B}", from=1-2, to=2-2]
	\arrow["Gf"', from=2-1, to=2-2]
	\arrow["Ff", from=1-1, to=1-2]
\end{tikzcd}\]
	commutes.
\end{prop}
\begin{proof}
	For a morphism $A \mor{f} B$ of $\cC$, let \[A \mor{f_l} X \mor{f_r} B\] be a factorisation of $f$. We define a composite morphism $(G f_r \after \alpha_X) \after F f_l$:
\[\begin{tikzcd}
	FA & FX & FB \\
	GA & GX & GB
	\arrow["{\alpha_A}"', dotted, from=1-1, to=2-1]
	\arrow["{\alpha_B}", dotted, from=1-3, to=2-3]
	\arrow["{Gf_l}"', dotted, from=2-1, to=2-2]
	\arrow["{Ff_l}", from=1-1, to=1-2]
	\arrow["{\alpha_X}"{description}, from=1-2, to=2-2]
	\arrow["{F f_r}", dotted, from=1-2, to=1-3]
	\arrow["{G f_r}"', from=2-2, to=2-3]
\end{tikzcd}\]
	so as to get a function $N : \fact f \to \hom_\cD(FA, GB)$.
	
	As $\cC$ factors orthogonally to $\Hom(\cD)$, $\fact f \perp \hom_\cD(FA, GB)$ so $N$ is constant.
	
	In particular, $N(A \mor{f} B \mor{\id_B} B) = N(A \mor{\id_A} A \mor{f} B)$, which corresponds to the two composite morphisms below coinciding:
\[\begin{tikzcd}
	FA & FA & FB && FA & FB & FB \\
	GA & GA & GB && GA & GB & GB
	\arrow["{F\id_A}", from=1-1, to=1-2]
	\arrow["{\alpha_A}"', dotted, from=1-1, to=2-1]
	\arrow["Ff", dotted, from=1-2, to=1-3]
	\arrow["{\alpha_A}"{description}, from=1-2, to=2-2]
	\arrow["{\alpha_B}", dotted, from=1-3, to=2-3]
	\arrow["Ff", from=1-5, to=1-6]
	\arrow["{\alpha_A}"', dotted, from=1-5, to=2-5]
	\arrow["{F\id_B}", dotted, from=1-6, to=1-7]
	\arrow["{\alpha_B}"{description}, from=1-6, to=2-6]
	\arrow["{\alpha_B}", dotted, from=1-7, to=2-7]
	\arrow["{G\id_A}"', dotted, from=2-1, to=2-2]
	\arrow["Gf"', from=2-2, to=2-3]
	\arrow["Gf"', dotted, from=2-5, to=2-6]
	\arrow["{G\id_B}"', from=2-6, to=2-7]
\end{tikzcd}\]
	
	We can compute that
\begin{align*}
	N(A \mor{f} B \mor{\id_B} B)
	&\equiv (G(\id_B) \after \alpha_B) \after F f \\
	&= (\id_{GB} \after \alpha_B) \after F f \\
	&= \alpha_B \after F f
\end{align*}
	and similarly
\begin{align*}
	N(A \mor{\id_A} A \mor{f} B)
	&\equiv (G f \after \alpha_B) \after F(\id_A) \\
	&= (G f \after \alpha_B) \after \id_{FA} \\
	&= G f \after \alpha_B
\end{align*}
	so that in total
\begin{align*}
	G f \after \alpha_B
	&= N(A \mor{\id_A} A \mor{f} B) \\
	&= N(A \mor{f} B \mor{\id_B} B) \\
	&= \alpha_B \after F f
\end{align*}
	as required.
\end{proof}
	
	We can also obtain a coherence condition that says that the naturality square at $\id$ is the one arising from that functors preserve $\id$: 
	
\begin{lemma}
	In the above naturality square for $f = \id_A$, the obtained path $\alpha_A \after F(\id_A) = G(\id_A) \after \alpha_A$ is the composite $(\alpha_A \after F^=_A) \cdot \sr_{\alpha_A} \cdot \sl_{\alpha_A} \cdot ((G^=_A)^{-1} \after \alpha_A)$ in
	\[\alpha_A \after F(\id_A)
	= \alpha_A \after \id_{FA}
	= \alpha_A
	= \id_{GA} \after \alpha_A
	= G(\id_A) \after \alpha_A~.\]
\end{lemma}
	This is, of course, trivially true assuming UIP.
\begin{proof}
	The path constructed in \cref{transformations-are-natural} is the composite
	
\begin{center}
\begin{tikzpicture}[scale=1.0,baseline={(current bounding box.center)}]
	\node(0) at (0,0) {$\alpha_A \after F(\id_A)$};
	\node(1) at (0,1) {$(\id_{GA} \after \alpha_A) \after F(\id_A)$};
	\node(2) at (0,2) {$(G(\id_A) \after \alpha_A) \after F(\id_A)$};
	\node(3) at (4,2) {$(G(\id_A) \after \alpha_A) \after F(\id_A)$};
	\node(4) at (4,1) {$(G(\id_A) \after \alpha_A) \after \id_{FA}$};
	\node(5) at (4,0) {$G(\id_A) \after \alpha_A$};

	\draw [<-] (0) -- (1) node[midway,left]   {$\sl_{\alpha_A} \after F(\id_A)$};
	\draw [<-] (1) -- (2) node[midway,left]   {$(G^=_A \after \alpha_A) \after F(\id_A)$};
	\draw [->] (2) -- (3) node[midway,below]  {$p$};
	\draw [->] (3) -- (4) node[midway,right]  {$(G(\id_A) \after \alpha_A) \after F^=_A$};
	\draw [->] (4) -- (5) node[midway,right]  {$\sr_{G(\id_A) \after \alpha_A}$};
\end{tikzpicture}
\end{center}

	wherein $p$ is the path induced by constancy of $N$, and is equal to $\refl$ by \cref{orthogonality-constant-path-is-refl-sometimes} by using $\facteq A : \factl{\id_A} = \factr{\id_A}$. The remainder is standard path manipulation (path induction on $F^=_A$ and $G^=_A$ and that the two ways to use $\sl$ and $\sr$ each once to go from $(\id_{GA} \after \alpha_A) \after \id_{FA}$ to $\alpha_A$ are equal).
\end{proof}
	
	We get that `wild' functors actually preserve composition.
	
\begin{prop}\label{functor-preserves-composition}
	Let $\cC,\cD$ be wild categories, $\cC$ factor orthogonally to $\Hom(\cD)$ and $F : \cC \to \cD$ be a wild functor. Then $F$ preserves composition: for any $A \mor{f} B \mor{g} C$ in $\cC$ the diagram
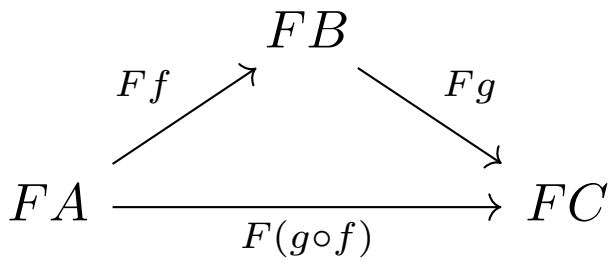
\[\begin{tikzcd}
	& FB \\
	FA && FC
	\arrow["Ff", from=2-1, to=1-2]
	\arrow["Fg", from=1-2, to=2-3]
	\arrow["{F(g \after f)}"', from=2-1, to=2-3]
\end{tikzcd}\]
	always commutes.
\end{prop}
\begin{proof}
	Let $A \mor{f} B \mor{g} C$ be morphisms in $\cC$. For any factorisation $A \mor{f'} X \mor{g'} C$ of $g \after f$, there is a morphism $N(A \mor{f'} X \mor{g'} C) \defeq F(g) \after F(f)$ defining a function $N : \fact{g \after f} \to \hom_{\cD}(FA,FC)$.
	
	$N$ is constant, so in particular $N(\factr{g\after f}) = N(A \mor{f} B \mor{g} C)$.
	
\begin{align*}
	F(g \after f)
	&= F(g \after f) \after \id_{FA} \\
	&= F(g \after f) \after F(\id_A) \\
	&\equiv N(\factr{g \after f}) \\
	&= N(A \mor{f} B \mor{g} C) \\
	&\equiv F(g) \after F(f)
\end{align*}
	as required.
\end{proof}
	
	We get that `wild' categories actually have associative composition.
	
\begin{prop}\label{wild-category-associativity}
	Let $\cC$ be a wild category and $\cC$ factor orthogonally to $\Hom(\cC)$. (Or, more weakly, that for any morphism $f$ and $N : \fact f \to \hom(A,D)$ that $N(\factl f) = N(\factr f)$.)
	Then $\cC$ is associative: for any $A \mor{f} B \mor{g} C \mor{h} D$, $h \after (g \after f) = (h \after g) \after f$.
\end{prop}
\begin{proof}
	Fix morphisms $A \mor{f} B \mor{g} C \mor{h} D$ in $\cC$. For each factorisation $B \mor{g_l} X \mor{g_r} C$ of $g$, define a morphism $N(B \mor{g_l} X \mor{g_r} C) : \hom_\cC(A,D)$ as $(h \after g_r) \after (g_l \after f)$.
	
	This function $N : \fact g \to \hom_\cC(A,D)$ is constant, so $N(\factl g) = N(\factr g)$. Hence:
\begin{align*}
	h \circ (g \circ f)
	&= (h \circ \id_C) \circ (g \circ f) \\
	&\equiv N(\factl g) \\
	&= N(\factr g) \\
	&\equiv (h \circ g) \circ (\id_B \circ f) \\
	&= (h \circ g) \circ f
\end{align*}
	as required.
\end{proof}
	
	Surprisingly, the abuse of notation which results from talking about a functor just in terms of its action on objects has a justification.
	
\begin{prop}\label{functors-determined-by-object-actions}
	Let $\cC,\cD$ be wild categories and $\cC$ factor orthogonally to $\Hom(\cD)$. Let $F,G : \cC \to \cD$ be wild functors and suppose that for all objects $A$, $F(A) = G(A)$. Then $F = G$.
\end{prop}
\begin{proof}
	The object-functions $F|_\Ob ,G|_\Ob : \Ob_\cC \to \Ob_\cD$ are equal via some path $P : F|_\Ob = G|_\Ob$, so assume by path induction that $G|_\Ob\equiv F|_\Ob$ and $P \equiv \refl_{F|_\Ob}$. Hence for $A \mor{f} B$, we may write $Gf : \hom(FA,FB)$.
	
	For a morphism $f : A \to B$ in $\cC$, taking a factorisation
	\[A \mor{f_l} X \mor{f_r} B\]
	of $f$ to the composite $FA \mor{F f_l} FX \mor{G f_r} FB$ defines a function $N : \fact f \to \hom_\cD(FA, FB)$. $N$ is constant as $\fact f \perp \hom_\cD(FA, FB)$. Hence
	
\begin{align*}
	F(f)
	&= \id_{FA} \after F(f) \\
	&= G(\id_A) \after F(f) \\
	&\equiv N(\factl f) \\
	&= N(\factr f) \\
	&\equiv G(f) \after F(\id_B) \\
	&= G(f) \after \id_{FB} \\
	&= G(f)
\end{align*}
	
	This is sufficient in presence of UIP. Otherwise, we must show that the paths for ``$F$/$G$ preserves $\id$'' coincide.
	
	Denoting the coherences $F^=_X : F(\id_X) = \id_{FX}$ and $G^=_X : G(\id_X) = \id_{FX}$, we still need to show that $F^=_X \cdot (G^=_X)^{-1}$ coincides with the path constructed above when $f \equiv \id_A$.
	
	In this case, the provided path $N(\factl{\id_{FX}}) = N(\factr{\id_{FX}})$ equals $\ap_N(\facteq X)$ which (as $N$ doesn't depend on the composition path) equals $\refl_{G(\id_X) \after F(\id_X)}$.
	
	Hence we just need to ensure commutativity of the diagram
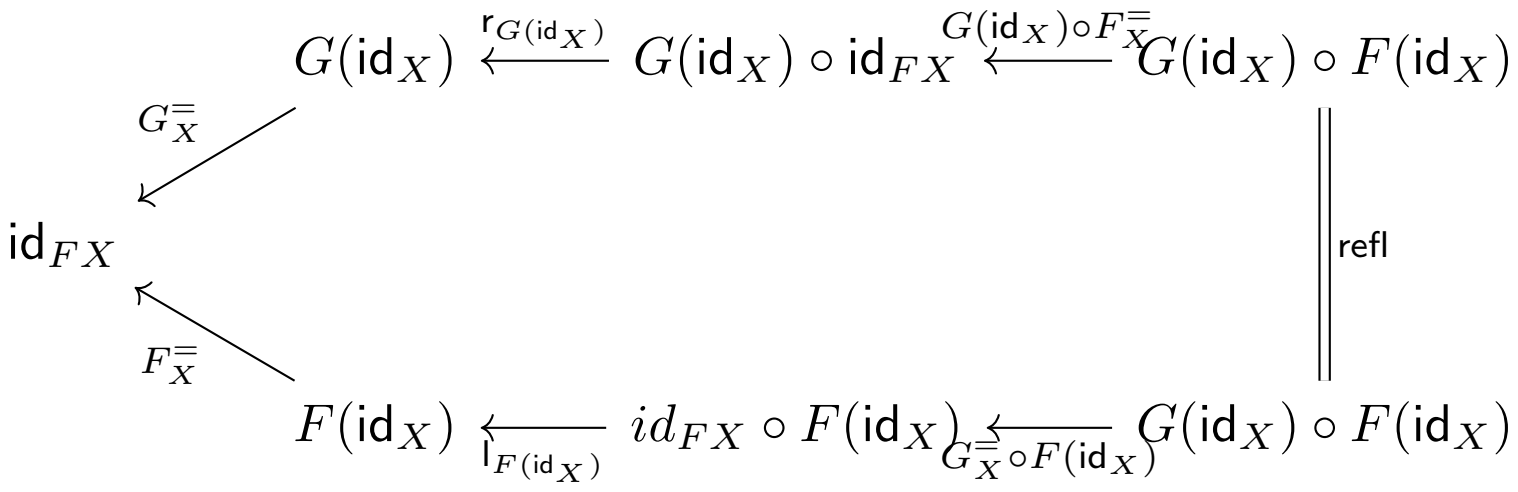
\[\begin{tikzcd}
	& {G(\id_X)} & {G(\id_X) \circ \id_{FX}} & {G(\id_X) \circ F(\id_X)} \\
	{\id_{FX}} \\
	& {F(\id_X)} & {id_{FX} \circ F(\id_X)} & {G(\id_X) \circ F(\id_X)}
	\arrow["{\sr_{G(\id_X)}}"', from=1-3, to=1-2]
	\arrow["{G(\id_X) \circ F^=_X}"', from=1-4, to=1-3]
	\arrow["{G^=_X}"', from=1-2, to=2-1]
	\arrow["{F^=_X}", from=3-2, to=2-1]
	\arrow["{\sl_{F(\id_X)}}", from=3-3, to=3-2]
	\arrow["{G^=_X \circ F(\id_X)}", from=3-4, to=3-3]
	\arrow["\refl"', equals, from=3-4, to=1-4]
\end{tikzcd}\] 
	which, after using path induction on $F^=_X$ and $G^=_X$ (and simplifying any composition with $\refl$), becomes $\sl_{\id_X} = \sr_{\id_X}$ which is witnessed by the wild category coherence $\sc_X$.
\end{proof}
	
	Similarly to naturality squares commuting automatically, extranaturality squares commute automatically also. The wild category $\cC^\op$ is defined in the usual way as having the same objects as $\cC$, $\hom_{\cC^\op}(C,C') = \hom_\cC(C',C)$, reversed composition and with $\sr$ and $\sl$ swapped.
	
\begin{prop}
	Let $\cC$, $\cD$, $\cE$ be wild categories and $\cC$, $\cD$ both factor orthogonally to $\Hom(\cE)$. Let $F : \cC \times \cC^\op \to \cE$ and $G : \cD \times \cD^\op \to \cE$ be wild functors. Suppose that for each object $C$ of $\cC$ and $D$ of $\cD$ there's a morphism $F(C,C) \mor{\alpha_{C,D}} G(D,D)$. Then the $\alpha_{C,D}$ are extranatural:
	
	For all $C \mor{g} C'$ in $\cC$ and $D \mor{h} D'$ in $\cD$, the squares below commute
\[\begin{tikzcd}
	{F(C,C')} & {F(C,C)} & {F(C,C)} & {G(D,D)} \\
	{F(C',C')} & {G(D,D)} & {G(D',D')} & {G(D',D)}
	\arrow["{F(\id,g)}", from=1-1, to=1-2]
	\arrow["{F(g,\id)}"', from=1-1, to=2-1]
	\arrow["{\alpha_{C,D}}", from=1-2, to=2-2]
	\arrow["{\alpha_{C,D}}", from=1-3, to=1-4]
	\arrow["{\alpha_{C,D'}}"', from=1-3, to=2-3]
	\arrow["{G(h,\id)}", from=1-4, to=2-4]
	\arrow["{\alpha_{C',D}}"', from=2-1, to=2-2]
	\arrow["{G(\id,h)}"', from=2-3, to=2-4]
\end{tikzcd}\]
\end{prop}
\begin{proof}
	We prove this for the right extranaturality square; the left square is dual.
	
	Let $D \mor{h_l} X \mor{h_r} D'$ be a factorisation of $D \mor{h} D'$, and consider the morphism $G(h_l, h_r) \after \alpha_{C,X}$ from $F(C,C)$ to $G(D',D)$. When $(D \mor{h_l} X \mor{h_r} D') = \factl{h}$ this is the upper-right composite of the square, and when $(D \mor{h_l} X \mor{h_r} D') = \factl{h}$ this is the lower-left composite. Hence, as $\cD$ factors orthogonally to $\hom_\cE(F(C,C),G(D',D))$, these composites are equal.
\end{proof}
	
\begin{corol}\label{extranaturality-into-set}
	Let $\cD$ be a wild category which factors orthogonally to $\el_\cU$, and $F : \cD \times \cD^\op \to \cU$ be a functor and for all $X:\cD$, $\alpha_X : F(X,X)$.
	Then for any morphism $X \mor{g} Y$ of $\cC$, $F(g,\id_X)(\alpha_X) =_{F(Y,X)} F(\id_Y,g)(\alpha_Y)$.
\end{corol}
\begin{proof}
	In the above proposition, take $\cE$ to be $\cU$, $\cC$ to be $\1$ and $F(c,c') = \1$
\end{proof}
	
	A weaker version of `factoring orthogonally' which only cares about sending $\factl{f}$ and $\factr{f}$ to the same value is often sufficient for arguments, and is equivalent under mild hypotheses:	
\begin{lemma}\label{often-endpoint-agreement-sufficient}
	Let $\cC$ be a wild category and $\angles{T_i}_{i:I}$ be a type family. Suppose that for any $f$,$i$ and $M : \fact f \to T_i$ we have $M_=^f : M(\factl f) = M(\factr f)$.
	If either
\begin{enumerate}
	\item $\cC$ is associative and the associator $\alpha_{f,g,h} : h \after (g \after f) = (h \after g) \after f$ satisfies coherence equations $\alpha_{f,\id,h} = (h \after \sl_f) \cdot (\sr_h \after f)^{-1}$ and $\alpha_{\id,g,h} = (h \after \sr_g) \cdot (\sr_{h \after g})^{-1}$
	\item $\angles{T_i}_{i:I}$ includes both $\Hom(\cC)$ and $\angles{f=g}_{f,g : \hom(c,c'), c,c' : \Ob_\cC}$, and for any object $X$ and $M : \fact{\id_X} \to T_i$ as above (for $T_i$ either $\hom(c,c')$ or $f =_{\hom(c,c')} g$), $M_=^{\id_X} = \ap_M(\facteq X)$
\end{enumerate}
	then $\cC$ factors orthogonally to $\angles{T_i}_{i:I}$.
\end{lemma}
	
	Note that if the $\hom(c,c')$ are all sets then the extra hypotheses reduce to just ``$\cC$ is associative'' and ``$\angles{T_i}_{i:I}$ includes $\Hom(\cC)$'' respectively.
	
\begin{proof}
	Suppose that (1), and let $g : \fact f \to T_i$. Let $(f_= : f = A \mor{f_l} X \mor{f_r} B)$ be a factorisation of $f$. It is now sufficient to establish constancy of $g$ with $g(A \mor{f_l} X \mor{f_r} B) = g(\factr{f})$.
	
	Define $M : \fact{f_l} \to T_i$ as
	\[M(f_{l=} : f_l = A \mor{f_{ll}} Y \mor{f_{lr}} X)
	\defeq g(p : f = A \mor{f_{ll}} Y \mor{f_r \after f_{lr}} B)\]
	wherein $p$ is the composite path $\alpha_{f_{ll},f_{lr},f_r}^{-1} \cdot (f_r \after f_{l=}) \cdot f_=$:
\[\begin{tikzcd}
	{(f_r \after f_{lr}) \after f_{ll}} & {f_r \after (f_{lr} \after f_{ll})} & {f_r \after f_l} & f
	\arrow["{\alpha_{f_{ll},f_{lr},f_r}^{-1}}", from=1-1, to=1-2]
	\arrow["{f_r \after f_{l=}}", from=1-2, to=1-3]
	\arrow["{f_=}", from=1-3, to=1-4]
\end{tikzcd}\]
	Then
\begin{align*}
	&g(f_= : f = A \mor{f_l} X \mor{f_r} B) \\
	=& g((\sr_{f_r} \after f_l) \cdot f_= : f = A \mor{f_l} X \mor{f_r \after \id_X} B) \\
	=& g(\alpha_{f_l,\id_X,f_r}^{-1} \cdot (f_r \after \sl_{f_l}) \cdot f_= : f = A \mor{f_l} X \mor{f_r \after \id_X} B) \\
	\equiv& M(\sl_{f_l} : f_l = A \mor{f_l} X \mor{\id_X} X) \\
	=& M(\sr_{f_l} : f_l = A \mor{\id_A} A \mor{f_l} X) \\
	\equiv& g(\alpha_{\id_A,f_l,f_r}^{-1} \cdot (f_r \after \sr_{f_l}) \cdot f_= : f = A \mor{\id_A} A \mor{f_r \after f_l} B) \\
	=& g(\sr_{f_r \after f_l} \cdot f_= : f = A \mor{\id_A} A \mor{f_r \after f_l} B) \\
	=& g(\factr{f})
\end{align*}
	where the second and second-to-last equalities follow directly from the additional coherences required of the associator.
	
	Supposing (2), \cref{wild-category-associativity} provides an associator $\alpha$; this is sufficient to obtain (1) in the presence of UIP. Otherwise the coherence equations in (1) must be proven still. Recall from that proposition that for $A \mor{f} B \mor{g} C \mor{h} D$ that $N : \fact g \to \hom_\cC(A,D)$ is defined as $N(B \mor{g_l} M \mor{g_r} C) = (h \after g_r) \after (g_l \after f)$, and that $\alpha_{f,g,h} = (\sr_h \after (g \after f))^{-1} \cdot N^g_= \cdot ((h \after g) \after \sl_f)$.
	
	The first coherence equation (for $\alpha_{f,\id,h}$) corresponds to commutativity of the diagram
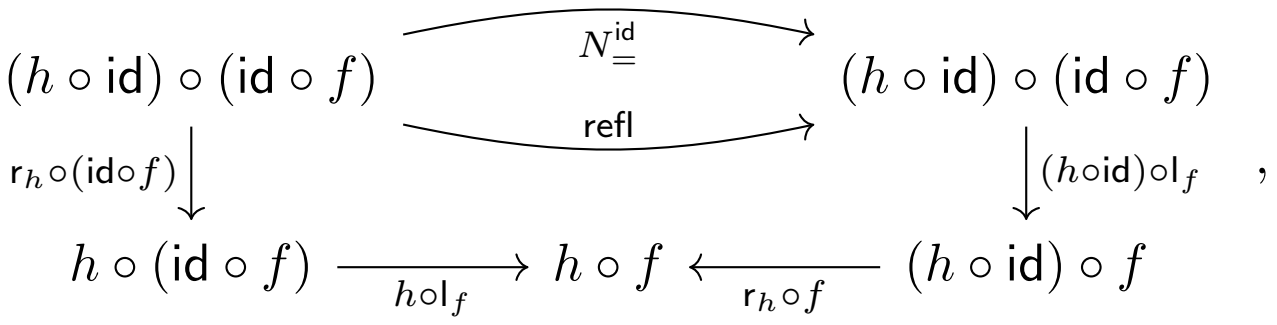
\[\begin{tikzcd}
	{(h \after \id) \after (\id \after f)} && {(h \after \id) \after (\id \after f)} \\
	{h \after (\id \after f)} & {h \after f} & {(h \after \id) \after f}
	\arrow["{\refl}", bend right = 12, from=1-1, to=1-3]
	\arrow["{N^{\id}_=}"', bend left = 12, from=1-1, to=1-3]
	\arrow["{\sr_h \after (\id \after f)}"', from=1-1, to=2-1]
	\arrow["{(h \after \id) \after \sl_f}", from=1-3, to=2-3]
	\arrow["{h \after \sl_f}"', from=2-1, to=2-2]
	\arrow["{\sr_h \after f}", from=2-3, to=2-2]
\end{tikzcd}~,\]
	the upper digon commutes as $\ap_N(\facteq X)$ is $\refl$ and the rectangle commutes by typical path algebra.
	
	The second equation (for $\alpha_{\id,g,h}$) corresponds to commutativity of the diagram
\[\begin{tikzcd}
	{(h \after \id) \after (g \after \id)} && {(h \after g) \after (\id \after \id)} \\
	{h \after (g \after \id)} & {h \after g} & {(h \after g) \after \id}
	\arrow["{N^g_=}", from=1-1, to=1-3]
	\arrow["{\sr_h \after (g \after \id)}"', from=1-1, to=2-1]
	\arrow["{(h \after g) \after \sl_\id}", from=1-3, to=2-3]
	\arrow["{h \after \sr_g}"', from=2-1, to=2-2]
	\arrow["{\sr_{h \after g}}", from=2-3, to=2-2]
\end{tikzcd}~.\]
	Abbreviate the composite path from $(h \after \id) \after (g \after \id)$ to $(h \after g) \after (\id \after \id)$ as $\beta_{g,h} : d_{g,h} = c_{g,h}$ so that the goal is that $N^g_= = \beta_{g,h}$.
	
	Consider the function $M : \fact{g} \to \sum_{m,n : \hom(B,D)} (m=n) \times (m=n)$ given by $M(B \mor{g_l} Y \mor{g_r} C) = (d_{g_r,h} \after g_l, c_{g_r,h} \after g_l, N^{g_r}_= \after g_l, \beta_{g_r,h} \after g_l)$. $T$ may as well be closed under dependent sums; one obtains a $M^g_= : M(B \mor{g} C \mor{\id} C) = M(B \mor{\id} B \mor{g} C)$. This describes that the outer boundary of the cylinder below commutes	
\[\begin{tikzcd}
	{d_{\id,h} \after g} & {c_{\id,h} \after g} \\
	\\
	{d_{g,h} \after \id} & {c_{g,h} \after \id}
	\arrow["{N^\id_= \after g}", bend left = 12, from=1-1, to=1-2]
	\arrow["{\beta_{\id,h} \after g}"', bend right = 12, from=1-1, to=1-2]
	\arrow["{M^g_=}"', from=1-1, to=3-1]
	\arrow["{M^g_=}", from=1-2, to=3-2]
	\arrow["{N^g_= \after \id}", bend left = 12, from=3-1, to=3-2]
	\arrow["{\beta_{g,h} \after \id}"', bend right = 12, from=3-1, to=3-2]
\end{tikzcd}\]
	and the top face of the cylinder commutes (for the same reason as the first coherence equation's rectangle commuting) so the bottom face of the cylinder must also commute, as required.
\end{proof}

\begin{remark}
	The hypotheses cannot be weakened further. Let the set $L$ contain points $0_L \neq 1_L$ and let $L \perp \2$. Consider the (set-truncated) wild category freely generated by arrows $a \mor{g} b \mor{h} c$ and an operation $n : \prod_f L \to \fact f$ which has $n_f(0_L) = (\id,f)$ and $n_f(1_L) = (f,\id)$. Then one can see that the factorisations of $h \after g$ are only the $1+L$ factorisations $(g,h)$ and $n_{h \after g}(t)$, and there is a nonconstant function $1+L \to \2$.
\end{remark}

\subsubsection{Parametricity with equality?}\label{parametricity-with-equality}
	
	Let's return to the problem of defining functions $\prod_{A :\cU} A^\3 \to A$ from the introduction. One family of functions that you might want to define is the following:
	
	\[\alpha_A(a_0,a_1,a_2) =
	\begin{cases}
		a_2 & \text{if }a_0 = a_1 \\
		a_1 & \text{if }a_0 \neq a_1
	\end{cases}
	\]
	
	But this ``function'' would contradict \cref{transformations-are-natural} (assuming that $\Set$ factors orthogonally to $\Hom(\Set)$, which it does under IPA by \cref{ipa-implies-factor-orthogonally}): for any set $B$ and any function $f : \3 \to B$, that proposition tells us that the square
\[\begin{tikzcd}
	\3^\3 & B^\3 \\
	\3 & B
	\arrow["{\alpha_\3}"', from=1-1, to=2-1]
	\arrow["{\alpha_B}", from=1-2, to=2-2]
	\arrow["f"', from=2-1, to=2-2]
	\arrow["f^\3", from=1-1, to=1-2]
\end{tikzcd}\]
	commutes, i.e.\ $\alpha_B \after f^\3 = f \after \alpha_3$, and in particular (by plugging in $\id_\3$) that $\alpha_B(f) = f(\alpha_3(\id)) = f(1)$ --- but $\alpha_B$ doesn't necessarily pick its middle argument.
	
	The reason this isn't valid is that $\alpha_A$ isn't generally a total function as $A$ might not have decidable equality: the property that for all $a,a' : A$ either $a = a'$ or $a \neq a'$. Without the law of excluded middle, not all sets will have decidable equality. (For a computational intuition as to why that happens, note that if two functions $f,g : \bbN \to \bbN$ agree on all inputs then $f = g$ -- but checking whether two functions $f,g : \bbN \to \bbN$ agree on all inputs requires checking infinitely much data .)
	
	So, what do we do if we want to obtain parametricity results for something that might use case analysis on equality?
	
\paragraph{Naturality for injective functions}
	We could consider $\alpha$ in $\prod_{A :\Set_{\text{deceq}}} A^\3 \to A$ for $\Set_{\text{deceq}}$ the collection of sets with decidable equality. We can make $\Set_{\text{deceq}}$ into a category by taking morphisms $f : A \to B$ to be injective functions $A \to B$. Now the $\alpha$ we've defined is total, and $A \mapsto A^\3$ and $A \mapsto A$ are functors $\Set_{\text{deceq}} \to \Set$. Importantly, IPA implies $\Set_{\text{deceq}}$ factors orthogonally to $\Hom(\Set)$; this can be deduced from \cref{bridges-imply-factoring-orthogonally}, that $\isos{(\Set_{\text{deceq}})^\op}A = \isos\cU A$ and applying \cref{pullbacks-imply-bridges-wildly} to the category $(\Set_{\text{deceq}})^\op$, noting that $\Set_{\text{deceq}}$ has these filtered colimits as given by unions.
	
	This is sufficient to apply \cref{transformations-are-natural} to get that $\alpha$ is natural (with respect to all $\Set_{\text{deceq}}$-morphisms i.e.\ injections).
	
\paragraph{Generalise the domain of definition}
	Alternatively, instead of considering families of functions $A^\3 \to A$, we could generalise the input data to additionally have a decidable binary predicate, intended to represent equality, and consider $\alpha$ in
	$\prod_{A :\cU} A^\3 \times (A \times A \to \2) \to A$.
	
	Then we can use \cref{extranaturality-into-set}: define the functor $F : \Set \times \Set^\op \to \cU$ as $F(Y,X) = X^\3 \times (Y \times Y \to \2) \to Y$ on objects, and let $\alpha : \prod_{A :\Set} A^\3 \times (A \times A \to \2) \to A$. Then for any function $f : A \to B$, any $\vec a : A^\3$ and any $R : B \times B \to \2$, the extranaturality equation
	\[F(f,\id_B)(\alpha_B)(\vec a, R) = F(\id_A,f)(\alpha_A)(\vec a, R)\]
	holds. Expanding each side out, this becomes
	\[\alpha_B(f \after \vec a, R) = f(\alpha_A(\vec a, R \after (f \times f)))~.\]
	
	There are two special cases of interest. First, if $A \equiv \3$ and $\vec a \equiv \id_\3$, then extranaturality becomes
	\[\alpha_B(f, R) = f(\alpha_\3(\id_\3, R \after (f \times f)))\]
	so that $\alpha_B$ can be computed on arbitrary inputs in terms of $\alpha_\3(\id_\3,-) : (\3 \times \3 \to \2) \to \3$.
	
	Second, if $f : A \hookrightarrow B$ is injective and $B$ has decidable equality so that $R$ can be the equality relation $=_B : B \times B \to \2$, then extranaturality becomes
	\[\alpha_B(f \after \vec a, =_B) = f(\alpha_A(\vec a, =_A))\]
	so in particular, $\angles{\alpha_A(-,=_A)}_A$ is natural with respect to injections between sets with decidable equality.

\subsection{Large (co)limits for impredicative encodings}\label{section-impredicative-encodings}
	
	An impredicative universe is a universe $\cU$ where the product of any family of objects of $\cU$ is still in $\cU$, even if the indexing family isn't $\cU$-small. Often in this case it is possible to do ``impredicative encodings'': for example, let the type $\polynat \defeq \prod_{A : \cU} (A \to A) \to (A \to A)$ of \defword{church numerals} `encode' the natural numbers via $\ul{n}_A(f) \defeq f^n$ corresponding to $n$-times iterated composition. (The successor function $\polysuc$ on church numerals is defined as $\polysuc(n)_A(f) = f \after n_A(f)$ which as expected obeys $\polysuc(\ul{n}) = \ul{n+1}$.)
	
	Although we can't generally prove that $(n \mapsto \ul{n}) : \bbN \to \polynat$ is an isomorphism without additional assumptions, relational parametricity lets one prove that the only closed terms of $\polynat$ are of the form $\ul{n}$, which is often good enough.
	
	However, we can use additional `factors orthogonally' assumptions to conclude that this operation $(n \mapsto \ul{n})$ \emph{is} an isomorphism, and that other impredicative encodings also behave well.
	
\subsubsection{Large products}
	
	The notion of ``product'' $P$ of objects $\angles{A_i}_i$ is well-defined in any wild category: an object $P$ equipped with a family of morphisms $\rho_i : P \to A_i$ is a product iff for all objects $B$, the map $f \mapsto (\rho_{(-)} \after f) : \hom(B,P) \to \prod_{i:I} \hom(B,A_i)$ is an equivalence.
	
\begin{prop}\label{product-of-all-objects-is-initial}
	Suppose that $\cC$ is a wild category which factors orthogonally to $\Hom(\cC)$, and $I$ is an object of $\cC$.
	Then $I$ is a product of all objects of $\cC$ iff $I$ is initial.
\end{prop}

\begin{proof} 
	
	Let $B$ be an object and let $\beta : \prod_{C : \cC} \hom(B,C)$. Then $\beta$ is an unnatural transformation from $\const_B : \cC \to \cC$ to $\id_\cC$. Hence $\beta$ is natural, and for all morphisms $C \mor{f} D$, $\beta_D = f \after \beta_C$.
	
	If $(P,\rho_-)$ is a product of all objects of $\cC$, then the function $\hom(P,P) \to \prod_{C:\cC} \hom(P,C)$ defined by $f \mapsto (C \mapsto \rho_C \after f)$ is an equivalence. For all objects $C$,
	\[\rho_C \after \id_P = \rho_C = \rho_C \after \rho_P\]
	by naturality of $\rho$ at $\rho_C$, so $\id_P = \rho_P$. Hence, by naturality of $\rho$ at $f : P \to C$,
	\[\rho_C = f \after \rho_P = f \after \id_P = f~,\]
	so $P$ is initial.
	
	Conversely, if $P$ is initial we want to show the family of projections $!_C : P \to C$ make $P$ a product. We show that $\pi_P : \prod_{C:\cC} \hom(B,C) \to \hom(B,P)$ is inverse to $f \mapsto (!_{(-)} \after f) : \hom(B,P) \to \prod_{C : \cC} \hom(B,C)$. To show $\pi_P$ is left inverse, for $f : \hom(B,P)$,
	\[\pi_P (!_- \after f) =~!_P \after f = \id_P \after f = f~.\]
	To show $\pi_P$ is right inverse, for $\beta : \prod_{C : \cC} \hom(B,C)$,
	\[(f \mapsto~!_- \after f) (\pi_P(\beta)) = (f \mapsto~!_- \after f)(\beta_P) =~!_- \after \beta_P = \beta_- \after \id_B = \beta_-\]
	with the second-to-last equality by naturality of $\beta : \const_B \Rightarrow \id_\cC$.
\end{proof}
	
	Now, form the wild category $\cat{DDS}$ with objects consisting of triples $|A| : \cU$, $r_A : |A| \to |A|$ and $p_A : |A|$ (``discrete dynamical systems''), and morphisms $A \to B$ as functions $m : |A| \to |B|$ such that $m \after r_A = r_B \after m$ and $m(p_A) = p_B$.
	
\begin{corol}\label{polynat-is-nat}
	If $\cat{DDS}$ factors orthogonally to $\el_\cU$ and $\polynat$ is in $\cU$, then:
\begin{itemize}
	\item $(\polynat,\polysuc,\ul{0})$ is initial in $\cat{DDS}$
	\item $\polynat$ has the property of being a natural numbers object in $\cU$,
	\item the ``$\eta$-rule'', $n = n_\polynat~\polysuc~\ul{0}$ holds for all $n : \polynat$,
	\item If $\bbN$ is in $\cU$, then $(n \mapsto \ul{n})$ is an isomorphism.
\end{itemize}
\end{corol}
\begin{proof}
	$\prod_{X : \cU} (X \to X) \to (X \to X) \cong \prod_{(|A|,r_A,p_A) : \cat{DDS}} |A|$ and products in $\cat{DDS}$ are computed as in $\cat{\cU}$ so $\polynat$ is the initial DDS, which is always an NNO. $\id$ and $n \mapsto n_\polynat~\polysuc~\ul{0}$ are both morphisms from $\polynat$ to itself so are equal by initiality. $(\bbN,0,+1)$ is also the initial DDS (if in $\cU$).
\end{proof}
	
	Of course, this works just as well for obtaining the initial algebra of any endofunctor on $\cU$; nothing special about $X \mapsto X+1$ was used here.
	
\begin{lemma}\label{product-functor-is-eval-on-initial-object}
	Let $\cC$ factor orthogonally to $\Hom(\cD)$ and $0$ be initial in $\cC$. Then for any functor $F : \cC \to \cD$, $\prod_{c:\cC} F(c)$ exists and is given by $F(0)$ and projection maps $F(!_C) : F(0) \to F(C)$.
\end{lemma}
\begin{proof}
	We want to show that for any object $D$ of $\cD$, that
	\[f \mapsto F(!_-) \after f : \hom(D,F(0)) \to \prod_{C:\cC} \hom(D,F(C))\]
	is an equivalence, by showing $\pi_0$ is its inverse. For one direction observe
	\[\pi_0 (F(!_-) \after f) = F(!_0) \after f = F(\id_{F(0)}) \after f = \id \after f = f~.\]
	
	Conversely, for $\beta : \prod_{C : \cC} \hom(D,F(C))$,
	\[(f \mapsto F(!_-) \after f)(\pi_0(\beta))
	= (f \mapsto F(!_-) \after f)(\beta_0)
	= F(!_-) \after \beta_0
	= \beta_- \after \id_D
	= \beta_-\]
	with the second-to-last equality following from naturality of $\beta : \const_D \Rightarrow F$.
\end{proof}
	
\subsubsection{Reflection}\label{impredicative-reflection-definition}

	\textbf{Assume} for this subsubsection that $\cU$ is an impredicative universe and $\cU$ factors orthogonally to $\el_\cU$.
	
	For a type $A$ (not necessarily in $\cU$), let $\modal A$ be the type defined by $\prod_{X : \cU} (A \to X) \to X$. Write $\eta_A : A \to \modal A$ for the evaluation function $\eta_A(a)_X(g) = g(a)$.
	
	If $f : L \to A$ is a function for $A : \cU$, define $\delta(f) : \modal L \to A$ as $\delta(f)(l) = l_A(f)$. $f$ factors as the composite $L \mor{\eta_L} \modal L \mor{\delta(f)} A$.

\begin{lemma}
	If $\alpha : \modal L$, then $\alpha$ is natural: for any $f : X \to Y$ and $g : L \to X$, $f(\alpha_X(g)) = \alpha_Y(f \after g)$.
\end{lemma}
\begin{proof}
	$\alpha$ defines a transformation between the functor $X \mapsto X^L$ and $X \mapsto X$ on $\cU \to \cU$. By \cref{transformations-are-natural}, $\alpha$ is natural.
\end{proof}
	
\begin{thm}\label{impredicatively-small-types-are-reflective}
	The universe $\cU$ of small types is reflective in the collection of all types, with reflector $\eta_L : L \to \modal L$.
\end{thm}
	This means that the function $\after \eta_L : (\modal L \to A) \to (L \to A)$ is an isomorphism for any $L$ and any $A : \cU$, and that $\eta_A$ is an isomorphism for any $A : \cU$.
\begin{proof}
	We shall show that $\delta : (L \to A) \to (\modal L \to A)$ is inverse to $\after \eta_L : (\modal L \to A) \to (L \to A)$.
	
	First let $g : L \to A$. Then
	\[((\after \eta_L) \circ \delta)(g)
	\equiv \delta(g) \after \eta_L 
	\equiv (l \mapsto \delta(g)(\eta_L(l)))
	\equiv (l \mapsto \eta_L(l)(g))
	\equiv (l \mapsto g(l))
	\equiv g\]
	
	Conversely, let $f : \modal L \to A$. Then
\begin{align*}
	\delta((\after \eta_L)(f))
	&\equiv \delta(f \after \eta_L) \\
	&\equiv \alpha \mapsto \alpha_A(f \after \eta_L) \\
	&= \alpha \mapsto f(\alpha_{\modal L}(\eta_L))
\end{align*}
	with the last equality by naturality of $\alpha$, so it suffices to show that $\alpha = \alpha_{\modal L}(\eta_L)$ always.
	
	Let $X : \cU$ and $g : L \to X$. By naturality of $\alpha$, \[\alpha_X(\delta(g) \after \eta_L) = \delta(g)(\alpha_{\modal L}(\eta_L)) \equiv \alpha_{\modal L}(\eta_L)_X(g)\] but also $\delta(g) \after \eta_L \equiv g$ so $\alpha = \alpha_{\modal L}(\eta_L)$.
	
	Lastly, to show $\eta_A \after \delta(\id_A) = \id_{\modal A}$ for all $A : \cU$, note for any $\alpha : \modal A$, $X : \cU$ and $f : A \to X$ that
\begin{align*}
	(\eta_A \after \delta(\id_A))(\alpha)_X(f)
	&\equiv \eta_A (\delta(\id_A)(\alpha))_X(f) \\
	&\equiv \eta_A (\alpha_A(\id_A))_X(f) \\
	&\equiv f(\alpha_A(\id_A)) \\
	&= \alpha_X(f)
\end{align*}
	 with the last equality by naturality of $\alpha$.
\end{proof}
	
	For a family of types $A : I \to \cU$ (usually with $I$ large), the existential type is defined via the impredicative encoding $\bigexists_{i:I} A_i \defeq \prod_{X :\cU} (\prod_{i:I} A_i \to X) \to X$. The constructor $\angles{i : I, a : A_i} : \bigexists_{i:I} A_i$ is defined by $\angles{i : I, a : A_i} = \lambda Z. \lambda g. g_i(a)$. The eliminator $\exists\mathsf{rec}_C : (\prod_{i:I} A_i \to C) \to (\bigexists_{i:I} A_i) \to C$ is defined as $\exists\mathsf{rec}_C~f~u = u~C~f$. Note $\exists\mathsf{rec}_C~f~\angles{i,a} \equiv f_i(a)$.
	
\begin{corol}\label{existential-type-construction}
	For $B : \cU$, $\exists\mathsf{rec}_B : \prod_{i:I} A_i \to B \cong (\bigexists_{i:I}. A_i) \to B$ forms a natural isomorphism in $B$. $(\bigexists_{i:I}  A_i)$ is the $I$-indexed coproduct \emph{in $\cU$} of the $A_i$.
\end{corol}
\begin{proof}
	$\bigexists_{i:I} A_i \cong \modal(\sum_{i:I} A_i)$
\end{proof}
	
	Similarly to the treatment of the impredicative encoding of the natural numbers, we can also form impredicative encodings of terminal coalgebras.
	
	Let $F : \cU \to \cU$ be a functor. There is a category $F$-$\mathsf{CoAlg}$ of $F$-coalgebras which has objects as pairs $(A : \cU, a : A \to FA)$ and morphisms $(A,a) \to (B,b)$ as pairs $(f : A \to B, f_= : b \after f = Ff \after a)$; identity morphisms and composition are defined in the usual way (see \cref{wild-category-of-algebras} for a full definition).
	
\begin{lemma}
	For $(A_i,a_i)$ a family of $F$-coalgebras, their coproduct has underlying object $\bigexists_{i:I} A_i$ and structure map $\exists\mathsf{rec}_{F(\exists_i A_i)}(\lambda i. F(\angles{i,-}) \after a_i) : \bigexists_{i:I} A_i \to F(\bigexists_{i:I} A_i)$.
\end{lemma}
	This is a special case of that the forgetful functor $F\text{-}\mathsf{CoAlg} \to \cU$ creates colimits.
\begin{proof}
	For any $F$-coalgebra $(B,b)$, the following sequence of isomorphisms holds naturally in $(B,b)$:
	
\begin{align*}
	& \hom_{F\text{-}\mathsf{CoAlg}}((\bigexists_{i:I} A_i,\exists\mathsf{rec}_{F(\exists_i A_i)}(\lambda i. F(\angles{i,-}) \after a_i)),(B,b)) \\
	\equiv& \sum_{f : (\bigexists_{i:I} A_i) \to B} b \after f = F(f) \after (\exists\mathsf{rec}_{F(\exists_i A_i)}(\lambda i. F(\angles{i,-}) \after a_i)) \\
	\cong& \sum_{f : (\bigexists_{i:I} A_i) \to B} \prod_{j:I} b \after f \after \angles{j,-} = F(f) \after (\exists\mathsf{rec}_{F(\exists_i A_i)}(\lambda i. F(\angles{i,-}) \after a_i)) \after \angles{j,-} \\
	\equiv& \sum_{f : (\bigexists_{i:I} A_i) \to B} \prod_{j:I} b \after f \after \angles{j,-} = F(f) \after F(\angles{j,-}) \after a_j \\
	\cong& \sum_{f : (\bigexists_{i:I} A_i) \to B} \prod_{j:I} b \after (f \after \angles{j,-}) = F(f \after \angles{j,-}) \after a_j \\
	\cong& \sum_{f : \prod_{j:I} A_j \to B} \prod_{j:I} b \after f_j = F(f_j) \after a_j \\
	\cong& \prod_{j:I} \sum_{f : A_j \to B} b \after f_j = F(f_j) \after a_j \\
	\equiv& \prod_{j:I} \hom_{F\text{-}\mathsf{CoAlg}}((A_i,a_i),(B,b))
\end{align*}\jankqedhere
\end{proof}
	
	The impredicative encoding $(\nu F, \mathsf{next}_F)$ of the terminal coalgebra is defined as $\nu F \defeq \bigexists_{X : \cU} (X \to F X) \times X$ and $\mathsf{next}_F \defeq \exists\mathsf{rec}_{F(\nu F)}~ \lambda X. \lambda (f, x).~F(\angles{X,(f,-)}) (fx)$. 
	
\begin{corol}\label{terminal-coalgebra-construction}
	If $F$-$\mathsf{CoAlg}$ factors orthogonally to $\el_\cU$ then $(\nu F, \mathsf{next}_F)$ is terminal in $F$-$\mathsf{CoAlg}$.
\end{corol}
\begin{proof}
	$(\nu F, \mathsf{next}_F)$ is (strictly) isomorphic to the coalgebra given by object $\bigexists_{(X,f) : \sum_{X : \cU}(X \to F X)} X$ and map $\exists\mathsf{rec}_{F(\bigexists_{(X,f)} X)}~ \lambda (X,f).F(\angles{(X,f),-)}) \after f$ via sending $\angles{X,(f,x)}$ to $\angles{(X,f),x}$. This latter coalgebra is the coproduct of all objects of $F$-$\mathsf{CoAlg}$. By \cref{product-of-all-objects-is-initial}, it is terminal.
\end{proof}
	
	We will later see in \cref{ipa-implies-select-categories-factor-orthogonally}
	that the parametricity axiom IPA implies that $F$-$\mathsf{CoAlg}$ factors orthogonally to $\el_\cU$.

\subsection{Homotopical coherence via \texorpdfstring{$k$}{k}-ary composition operations}\label{section-full-coherence}
	
	The results from \S3.1 are enough to derive most parametricity results about $1$-categories one could ask for. Incredibly, it is also possible to prove an infinite amount of coherence for wild ($\infty$-)categories.
	
	Let $\cC$ be a wild category. For $k \geq 0$, a \defword{$k$-chain} is a sequence of morphisms
	\[Z_0 \mor{z_0} Z_1 \mor{z_1} \cdots \mor{z_{k-1}} Z_k~;\]
	also, the $k$-chain consisting only of $X$s and $\id_X$ is denoted $X^{[k]}$.
	
	For $\cC,\cD$ wild categories and $|F| : |\cC| \to |\cD|$,
	a \defword{$k$-ary composition operation over $F$} is an operation which to each $k$-chain $Z$ in $\cC$ assigns a morphism $a(Z) : \hom_\cD(|F|(Z_0),|F|(Z_k))$ such that for each object $X$ of $\cC$, there is a $a_=(X) : a(X^{[k]}) = \id_{|F|(X)}$. A \defword{$k$-ary composition operation for $\cC$} is a $k$-ary composition operation over $\id_\cC$.
	
	For $\cC = \cD$ and $|F| = \id$ this will be used to show that there's often a unique way of composing morphisms in $\cC$. For general $|F|$, this will be used to show that, if $|F|$ can be extended to act on morphisms, then $F$ is coherently a functor.
	
	In order to show this,  we shall exhibit the type of $k+1$-ary composition operations as a retract of the type of $k$-ary composition operations. Two constructions of composition operations will be defined to exhibit this retract.
	
	For a morphism $f : \hom(FX,FY)$, write $\mathsf{L}^F_f$ for the path $(F^=_Y \after f) \cdot \sl_f : F(\id_Y) \after f = f$.
	
	Given a $k$-ary composition operation $(l,l_=)$ over $|F|$, define a $k+1$-ary composition operation $(l^+,l^+_=)$ over $|F|$ by taking $l^+(X_0 \mor{x_0} \cdots X_k \mor{x_k} X_{k+1}) \defeq F(x_k) \after l(X_0 \mor{x_0} \cdots X_k)$ and $l^+_=(X)$ to be the composite of paths
	\[F(\id_X) \after l(X^{[k]}) \mor{\mathsf{L}^F_{l(X^{[k]})}}
	l(X^{[k]}) \mor{l_=(X)}
	\id_{FX} ~.	\]
	
	Given a $k+1$-ary composition operation $(l,l_=)$ over $|F|$, define a $k$-ary composition operation $(l^-,l^-_=)$ over $|F|$ by taking $l^-(X_0 \mor{x_0} \cdots X_k \mor{x_k} X_{k+1}) \defeq l(X_0 \mor{x_0} \cdots X_k \mor{\id} X_k)$ and $l^-_=(X) \defeq l_=(X)$.
	
\begin{lemma}\label{awesome-wild-cat-lemma}
	Suppose $\cC,\cD$ are wild categories, $F : \cC \to \cD$ is a wild functor, and $\cC$ factors orthogonally to $\Hom(\cD)$. For any $k+1$-ary composition operation $u$ over $|F|$, $u = (u^-)^+$.
\end{lemma}
	
\begin{thm}\label{awesome-wild-cat-coherence}
	If $\cC,\cD$ are wild categories, $F : \cC \to \cD$ is a wild functor, and $\cC$ factors orthogonally to $\Hom(\cD)$, then for each $k$ there's a unique $k$-ary composition operation over $|F|$.
\end{thm}
\begin{proof}
	Proceed by induction on $k$. For $k = 0$, there is a unique $0$-ary composition operation $l^0$ over $|F|$ given by $l^0(X) = \id_{FX}$ and $l^0_=(X) = \refl_{\id_{FX}}$.
	
	Assume there is a unique $k$-ary composition operation. By \cref{awesome-wild-cat-lemma}, $u = (u^-)^+$, so the type of $k+1$-ary composition operations is a retract of the type of $k$-ary composition operations, so is contractible also.
\end{proof}

\begin{proof}[Proof of \cref{awesome-wild-cat-lemma}]
	Note the characterisation of the path type of $k$-ary composition operations over $|F|$: $(u,u_=) = (v,v_=)$ is equivalent to the type of pairs $p : \prod_{\vec X : k\text{-chain}} u(\vec X) = v(\vec X)$ and $p_= : \prod_{X :\Ob \cC} u_=(X) = p(X^{[k]}) \cdot v_=(X)$.
	
	Let $X_0 \mor{x_0} \cdots \mor{x_{k-1}} X_k \mor{x_k} X_{k+1}$ be a $k+1$-chain. Define $u' : \fact{x_k} \to \hom(F X_0, F X_{k+1})$ by \[u'(y_p : x_k = X_k \mor{y_l} Y \mor{y_r} X_{k+1}) \defeq F(y_r) \after u(X_0 \mor{x_0} \cdots \mor{x_{k-1}} X_k \mor{y_l} Y)~.\]
	
	For the left factorisation $\factl{x_k}$, one obtains
	\begin{align*}
		u'(\factl{x_k})
		&\equiv F(\id_{X_{k+1}}) \after u(X_0 \mor{x_0} \cdots \mor{x_{k-1}} X_k \mor{x_k} X_{k+1}) \\
		&= u(X_0 \mor{x_0} \cdots \mor{x_k} X_{k+1})~.
	\end{align*}
	
	For the right factorisation $\factr{x_k}$, one obtains
	\begin{align*}
		u'(\factr{x_k})
		&\equiv F(x_k) \after u(X_0 \mor{x_0} \cdots \mor{x_{k-1}} X_k \mor{\id} X_k) \\
		&\equiv F(x_k) \after u^-(X_0 \mor{x_0} \cdots \mor{x_{k-1}} X_k) \\
		&\equiv u^{-+}(X_0 \mor{x_0} \cdots \mor{x_k} X_{k+1}) ~.
	\end{align*}
	
	As $u'$ is a function from $\fact{x_k}$ to $\hom_\cD(F X_0, F X_{k+1})$ and $\cC$ factors orthogonally to $\Hom(\cD)$, $\constpath{u'}{\factl{x_k}}{\factr{x_k}} : u'(\factl{x_k}) = u'(\factr{x_k})$, so we obtain a composite path \[p(X_0 \mor{x_0} \cdots \mor{x_k} X_{k+1}) : u(X_0 \mor{x_0} \cdots \mor{x_k} X_{k+1}) = u^{-+}(X_0 \mor{x_0} \cdots \mor{x_k} X_{k+1})\]
	defined as
	\[p(X_0 \mor{x_0} \cdots \mor{x_k} X_{k+1}) \defeq (\mathsf{L}^F_{u(X_0 \to \cdots \to X_{k+1})})^{-1} \cdot \constpath{u'}{\factl{x_k}}{\factr{x_k}}~.\]
	
	It remains to show that for each object $X$ that there is a path $p_=(X) : u_=(X) = p(X^{[k+1]}) \cdot u^{-+}(X)$.
	
	Given already $p : u = u^{-+}$, we hence need to show that for each object $X$, the zig-zagged triangle of paths in the diagram below commutes:
	
	
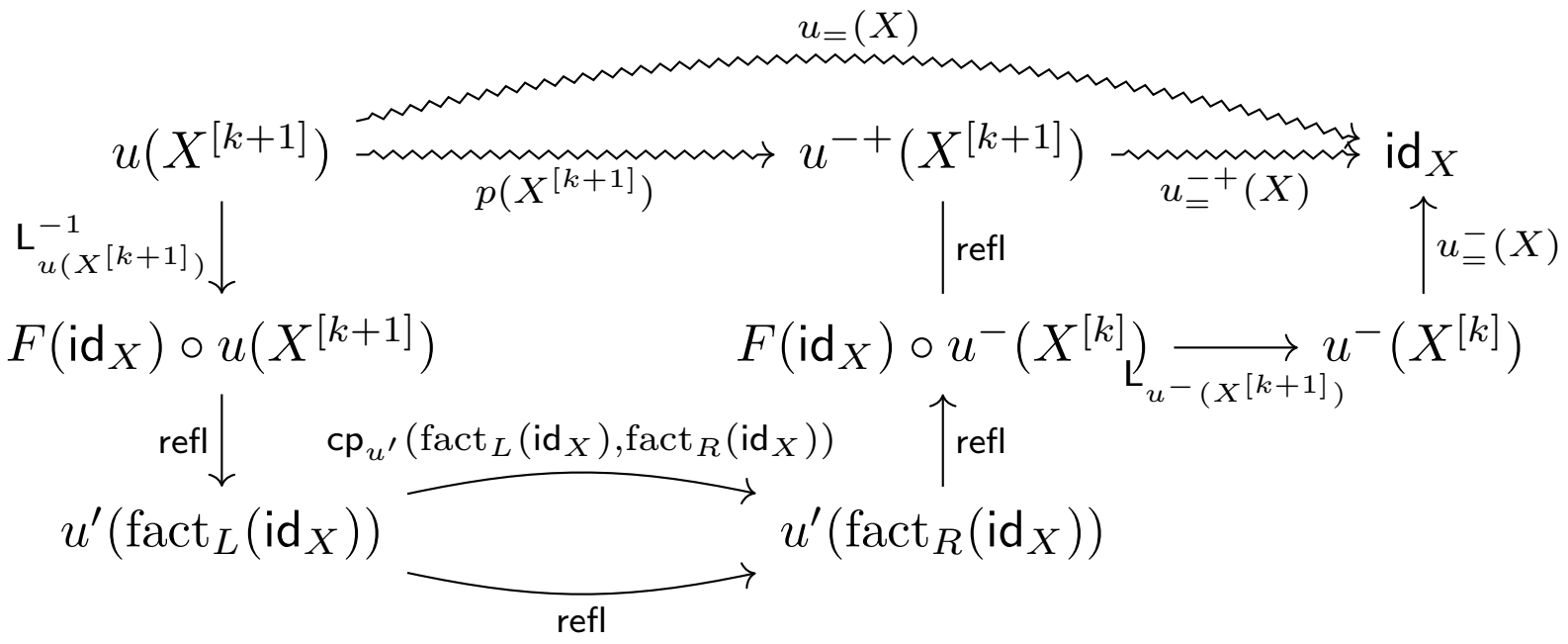
\[\begin{tikzcd}
		{u(X^{[k+1]})} && {u^{-+}(X^{[k+1]})} & {\id_X} \\
		{F(\id_{X}) \after u(X^{[k+1]})} && {F(\id_X) \after u^-(X^{[k]})} & {u^-(X^{[k]})} \\
		{u'(\factl{\id_X})} && {u'(\factr{\id_X})}
		\arrow["{p(X^{[k+1]})}"', squiggly, from=1-1, to=1-3]
		\arrow["{u_=(X)}", bend left=14, squiggly, from=1-1, to=1-4]
		\arrow["{\mathsf{L}_{u(X^{[k+1]})}^{-1}}"', from=1-1, to=2-1]
		\arrow["{u^{-+}_=(X)}"', squiggly, from=1-3, to=1-4]
		\arrow["\refl"', from=2-1, to=3-1]
		\arrow["\refl"', no head, from=2-3, to=1-3]
		\arrow["{\mathsf{L}_{u^-(X^{[k+1]})}}"', from=2-3, to=2-4]
		\arrow["{u^-_=(X)}"', from=2-4, to=1-4]
		\arrow["{\constpath{u'}{\factl{\id_X}}{\factr{\id_X}}}", bend left=12, from=3-1, to=3-3]
		\arrow["\refl"', bend right=12, from=3-1, to=3-3]
		\arrow["\refl"', from=3-3, to=2-3]
	\end{tikzcd}\]
	
	To show that the zig-zagged triangle commutes, we show that all other 2-cells  of the diagram and the exterior of the diagram commute. The left rectangle commutes by definition of $p(X^{[k+1]})$. The right square commutes by definition of $u^{-+}_=(X)$. The bottom lozenge commutes by \cref{orthogonality-constant-path-is-refl-sometimes} applied to $\facteq{X}$. The exterior of the diagram commutes as $u(X^{[k+1]}) \equiv u^-(X^{[k]})$ and $u_=(X) \equiv u^-_=(X)$, and $(\mathsf{L}^F_{u(X^{[k+1]})})^{-1} \cdot \mathsf{L}^F_{u(X^{[k+1]})} = \refl$. Pasting together these four cells gives a filler $p_=(X)$ for the zig-zagged triangle, as required.
\end{proof}

\begin{corol}
	If $\cC$ is a wild category and $\cC$ factors orthogonally to $\Hom(\cC)$, then for each $k$ there is a \emph{unique} $k$-ary composition operation. It takes a sequence of $k$ composable morphisms
	\[C_0 \mor{f_0} C_1 \mor{f_1} \cdots \mor{f_{k-1}} C_k\]
	to a morphism in $\hom_\cC(C_0, C_k)$ subject to sending $(\id_X, \cdots \id_X)$ to $\id_X$.
\end{corol}
	
	Below $gf$ is written as shorthand for $g \after f$ for composable morphisms $g,f$.
	
\begin{corol}
	If $\cC$ is a wild category and $\cC$ factors orthogonally to $\Hom(\cC)$, then there is an associator $\alpha_{f,g,h} : (hg)f = h(gf)$ for $\cC$ which both has a filler for the pentagon equation 
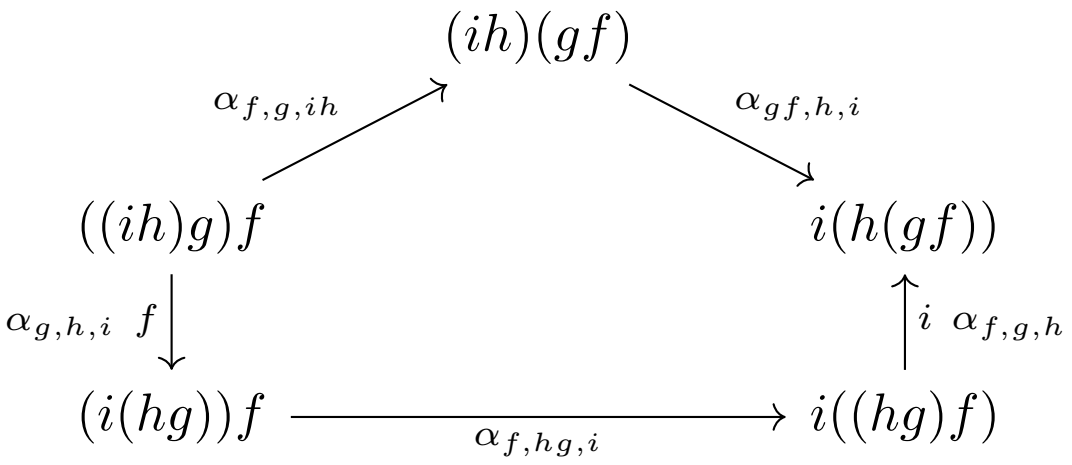
\[\begin{tikzcd}
	& {(ih)(gf)} & \\
	{((ih)g)f} && {i(h(gf))} \\
	{(i(hg))f} && {i((hg)f)}
	\arrow["{\alpha_{gf,h,i}}", from=1-2, to=2-3]
	\arrow["{\alpha_{f,g,ih}}", from=2-1, to=1-2]
	\arrow["{\alpha_{g,h,i}~f}"', from=2-1, to=3-1]
	\arrow["{\alpha_{f,hg,i}}"', from=3-1, to=3-3]
	\arrow["{i~\alpha_{f,g,h}}"', from=3-3, to=2-3]
\end{tikzcd}\]
	and a filler for the $K_5$-associahedron
{\tiny 
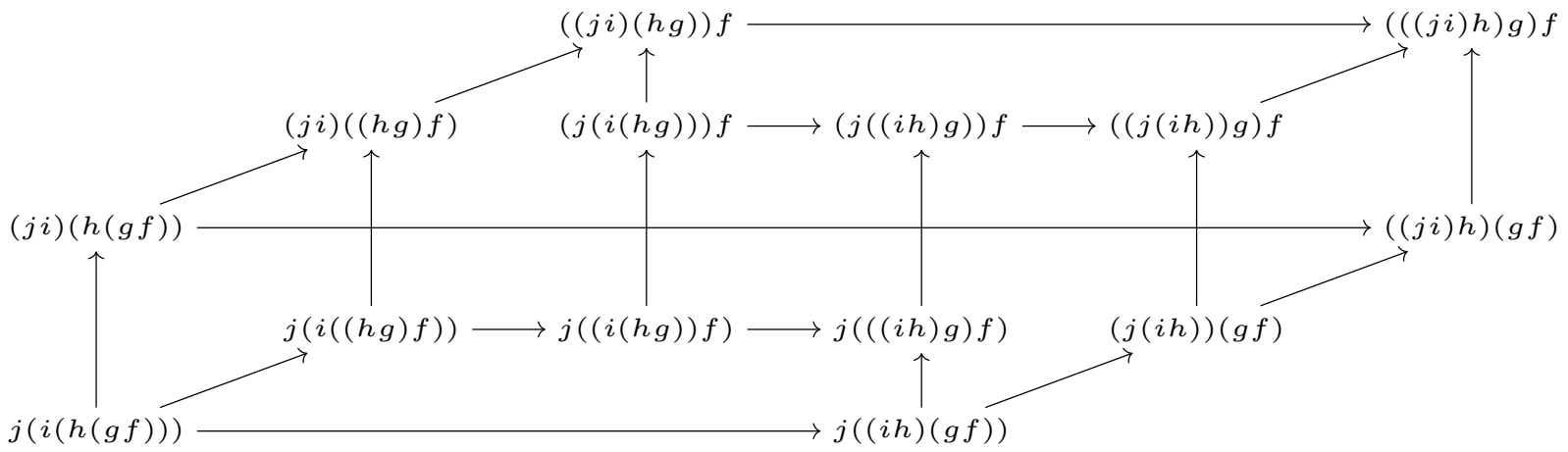
\[\begin{tikzcd}
	&& {((ji)(hg))f} &&& {(((ji)h)g)f} \\
	& {(ji)((hg)f)} & {(j(i(hg)))f} & {(j((ih)g))f} & {((j(ih))g)f} \\
	{(ji)(h(gf))} &&&&& {((ji)h)(gf)} \\
	& {j(i((hg)f))} & {j((i(hg))f)} & {j(((ih)g)f)} & {(j(ih))(gf)} \\
	{j(i(h(gf)))} &&& {j((ih)(gf))}
	\arrow[from=1-3, to=1-6]
	\arrow[from=2-2, to=1-3]
	\arrow[from=2-3, to=1-3]
	\arrow[from=2-3, to=2-4]
	\arrow[from=2-4, to=2-5]
	\arrow[from=2-5, to=1-6]
	\arrow[from=3-1, to=2-2]
	\arrow[from=3-1, to=3-6]
	\arrow[from=3-6, to=1-6]
	\arrow[from=4-2, to=2-2]
	\arrow[from=4-2, to=4-3]
	\arrow[from=4-3, to=2-3]
	\arrow[from=4-3, to=4-4]
	\arrow[from=4-4, to=2-4]
	\arrow[from=4-5, to=2-5]
	\arrow[from=4-5, to=3-6]
	\arrow[from=5-1, to=3-1]
	\arrow[from=5-1, to=4-2]
	\arrow[from=5-1, to=5-4]
	\arrow[from=5-4, to=4-4]
	\arrow[from=5-4, to=4-5]
\end{tikzcd}\]}
\end{corol}
\begin{proof}
	$(f,g,h) \mapsto (hg)f$ and $(f,g,h) \mapsto h(gf)$ are both (function components of) $3$-ary composition operations. As there is a unique $3$-ary composition operation, these are equal. This gives the associator $\alpha_{f,g,h} : (hg)f = h(gf)$.
	
	The two $4$-ary operations which take $f,g,h,i$ to $((ih)g)f$ and $i(h(gf))$ are equal by paths $\alpha_{f,g,ih} \cdot \alpha_{gf,h,i}$ and $\alpha_{g,h,i}f \cdot \alpha_{f,hg,i} \cdot i\alpha_{f,g,h}$; these paths are equal as they are between members of a contractible type.
	
	Similarly, the associator and pentagon define $S^2$-many $5$-ary operations as depicted above, and these are all equal, which corresponds to a filler for the $K_5$ associahedron existing.
\end{proof}
	
\subsubsection{Detecting some coherent \texorpdfstring{$(\infty,1)$}{(∞,1)}-categories}
	
	Defining the notion of fully coherent $(\infty,1)$-category is an open problem in HoTT, but it's still possible to identify examples. \cref{awesome-wild-cat-coherence} gives a large swath of examples of such identifiably fully coherent $(\infty,1)$-categories (although the hypotheses of the theorem typically need a parametricity axiom to be satisfiable). This can be turned into a definition of a class of $(\infty,1)$-categories.
	
	A \defword{reflexive quiver} $\cC$ consists of a type $\Ob(\cC)$ of objects, for each $X,Y : \Ob(\cC)$ a type $\hom_\cC(X,Y)$ of arrows from $X$ to $Y$, and for each $X : \Ob(\cC)$ an arrow $\id_X : \hom_\cC(X,X)$.
	
\begin{prop}\label{unique-wild-cat-structure}
	Let $\cC$ be a reflexive quiver, and suppose that for $k = 1,2$ there is a unique $k$-ary composition operation for $\cC$. Then there is a unique way to extend the reflexive quiver structure of $\cC$ to a wild category structure.
\end{prop}
\begin{proof}
	The type of extensions of $\cC$ to a wild category structure needs be shown contractible; this is the type of quadruples
\begin{align*}
	c :& \prod_{X \mor{f} Y \mor{g} Z : \cC} \hom(X,Z) \\
	l :& \prod_{X \mor{f} Y : \cC} c(X \mor{f} Y \mor{\id} Y) = f \\
	r :& \prod_{X \mor{f} Y : \cC} c(X \mor{\id} X \mor{f} Y) = f \\
	p :& \prod_{X : \cC} l(X \mor{\id} X) = r(X \mor{\id} X)
\end{align*}
	and this is evidently equivalent to the type of sextuples
\begin{align*}
	c   :& \prod_{X \mor{f} Y \mor{g} Z : \cC} \hom(X,Z) &
	c_= :& \prod_{X : \cC} c(X \mor{\id} X \mor{\id} X) = \id_X \\
	l   :& \prod_{X \mor{f} Y : \cC} c(X \mor{f} Y \mor{\id} Y) = f &
	l_= :& \prod_{X : \cC} c_=(X) = l(X \mor{\id} X) \\
	r   :& \prod_{X \mor{f} Y : \cC} c(X \mor{\id} X \mor{f} Y) = f &
	r_= :& \prod_{X : \cC} c_=(X) = r(X \mor{\id} X)
\end{align*}
	by replacing $p$ with $(c_=, l_=, r_=)$ using the equivalence \[l(X \mor{\id} X) = r(X \mor{\id} X) \cong \sum_{c_= : c(X \mor{\id} X \mor{\id} X) = \id_X} l(X \mor{\id} X) = c_= \times c_= = r(X \mor{\id} X)~.\]
	
	The type of pairs $(c,c_=)$ as in the first row of this sextuple is precisely the type of a $2$-ary composition operation, which there is a unique instance of.
	
	Note the characterisation of the path type of $1$-ary composition operations $(u,u_=) = (v,v_=)$ as equivalent to the type of pairs $q : \prod_{X_0 \mor{x} X_1 : \cC} u(X_0 \mor{x} X_1) = v(X_0 \mor{x} X_1)$ and $q_= : \prod_{X : \Ob \cC} u_=(X) = q(X \mor{\id} X) \cdot v_=(X)$.
	
	The type of pairs $(l,l_=)$ as in the second row is, by this characterisation, equivalent to the path type $((X \mor{f} Y) \mapsto c(X \mor{f} Y \mor{\id} Y), X \mapsto c_=(X)) = (f \mapsto f, X \mapsto \refl_{\id_X})$ of $1$-ary composition operations. As there is a unique $1$-ary composition operation, this type is contractible.
	
	The type of pairs $(r,r_=)$ as in the third row is equivalent to the path type $((X \mor{f} Y) \mapsto c(X \mor{\id} X \mor{f} Y), X \mapsto c_=(X)) = (f \mapsto f, X \mapsto \refl_{\id_X})$ so this type is contractible.
	
	Hence the type of sextuples $(c,c_=,l,l_=,r,r_=)$ is equivalently a dependent sum of contractible types, so is contractible.
\end{proof}
	
\begin{corol}
	For a reflexive quiver $\cC$, ``$\cC$ has a wild category structure for which $\cC$ factors orthogonally to $\Hom(\cC)$'' is a (homotopy-)proposition.
\end{corol}
	
	This implies that many $(\infty,1)$-categories can be identified from their underlying reflexive quivers.
	
\begin{defn}
	A \defword{parametrically coherent locally $\cU$-small $\infty$-category} is a reflexive quiver $\cC$ with $\hom_\cC$ landing in $\cU$-small types for which there exists a (necessarily unique) wild category structure on $\cC$ for which $\cC$ factors orthogonally to $\el_\cU$. A \defword{parametrically coherent functor} $\cC \to \cD$ is a reflexive quiver homomorphism (i.e.\ wild functor).
\end{defn}
	
\subsubsection{Constructing arrow wild categories}\label{arrow-wild-categories}
	
	Let $\cC$ be a wild category which factors orthogonally to $\Hom(\cC)$. We want to construct the arrow category $\cC^\to$ of $\cC$. It ought to be possible to repeat this infinitely. This would require also showing that $\cC^\to$ factors orthogonally to $\Hom(\cC^\to)$, and in order to make the path algebra bearable, this additional property is only shown for $\cC$ with pullbacks.
	
	The wild category $\cC^\to$ is defined as follows:
\begin{itemize}
	\item Objects of $\cC^\to$ are triples $(A_0, A_1, A_\to)$ for $A_0,A_1$ objects of $\cC$ and $A_\to : \hom_{\cC}(A_0,A_1)$.
	
	\item Morphisms $A \to B$ of $\cC^\to$ are triples $(f_0, f_1, f_\to)$ for $A_0 \mor{f_0} B_0$, $A_1 \mor{f_1} B_1$ and $f_\to : f_1 \after A_\to = B_\to \after f_0$:
	
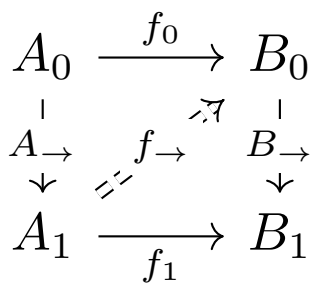
\[\begin{tikzcd}
		{A_0} & {B_0} \\
		{A_1} & {B_1}
		\arrow["{f_0}", from=1-1, to=1-2]
		\arrow["{A_\to}"{description}, from=1-1, to=2-1]
		\arrow["{B_\to}"{description}, from=1-2, to=2-2]
		\arrow["{f_\to}"{description}, Rightarrow, dashed, from=2-1, to=1-2]
		\arrow["{f_1}"', from=2-1, to=2-2]
	\end{tikzcd}\]
	
	\item The identity morphism $A \mor{\id_A} A$ of $\cC$ is given by $(\id_{A_0}, \id_{A_1}, \sl_{A_\to} \cdot \sr_{A_\to}^{-1})$.
	
	\item The composite of morphisms $A \mor{f} B \mor{g} C$ as in
	
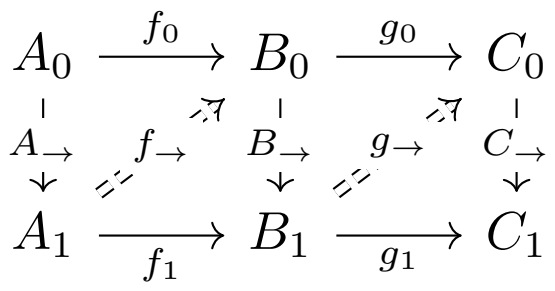
\[\begin{tikzcd}
		{A_0} & {B_0} & {C_0} \\
		{A_1} & {B_1} & {C_1}
		\arrow["{f_0}", from=1-1, to=1-2]
		\arrow["{A_\to}"{description}, from=1-1, to=2-1]
		\arrow["{g_0}", from=1-2, to=1-3]
		\arrow["{B_\to}"{description}, from=1-2, to=2-2]
		\arrow["{C_\to}"{description}, from=1-3, to=2-3]
		\arrow["{f_\to}"{description}, Rightarrow, dashed, from=2-1, to=1-2]
		\arrow["{f_1}"', from=2-1, to=2-2]
		\arrow["{g_\to}"{description}, Rightarrow, dashed, from=2-2, to=1-3]
		\arrow["{g_1}"', from=2-2, to=2-3]
	\end{tikzcd}\]
	is given by $(g_0 \after f_0, g_1 \after f_1, p)$ where $p$ is the path composite of
	\begin{align*}
		(g_1 \after f_1) \after A_\to & \overset{\alpha^{-1}}=
		g_1 \after (f_1 \after A_\to) \\\overset{g_1 \after f_\to}=
		g_1 \after (B_\to \after f_0) & \overset{\alpha}=
		(g_1 \after B_\to) \after f_0 \\\overset{g_\to \after f_0}=
		(C_\to \after g_0) \after f_0 & \overset{\alpha^{-1}}=
		C_\to \after (g_0 \after f_0)
	\end{align*}
	
	\item The left unitor requires showing that the composite of the diagram below-left is the diagram below-right
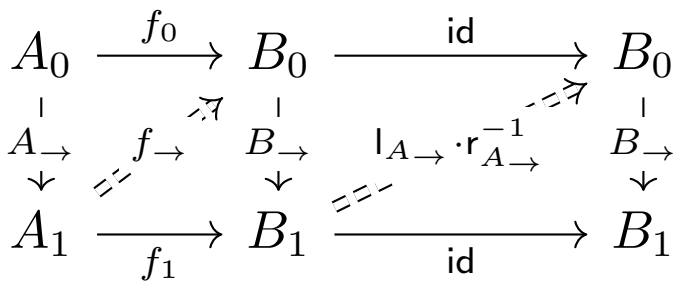
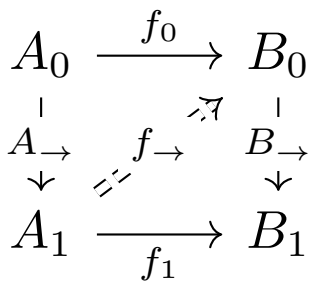
\[\begin{tikzcd}
	{A_0} & {B_0} && {B_0} && {A_0} & {B_0} \\
	{A_1} & {B_1} && {B_1} && {A_1} & {B_1}
	\arrow["{f_0}", from=1-1, to=1-2]
	\arrow["{A_\to}"{description}, from=1-1, to=2-1]
	\arrow["\id", from=1-2, to=1-4]
	\arrow["{B_\to}"{description}, from=1-2, to=2-2]
	\arrow["{B_\to}"{description}, from=1-4, to=2-4]
	\arrow["{f_0}", from=1-6, to=1-7]
	\arrow["{A_\to}"{description}, from=1-6, to=2-6]
	\arrow["{B_\to}"{description}, from=1-7, to=2-7]
	\arrow["{f_\to}"{description}, Rightarrow, dashed, from=2-1, to=1-2]
	\arrow["{f_1}"', from=2-1, to=2-2]
	\arrow["{\sl_{A_\to} \cdot \sr_{A_\to}^{-1}}"{description}, Rightarrow, dashed, from=2-2, to=1-4]
	\arrow["\id"', from=2-2, to=2-4]
	\arrow["{f_\to}"{description}, Rightarrow, dashed, from=2-6, to=1-7]
	\arrow["{f_1}"', from=2-6, to=2-7]
\end{tikzcd}\]
	
	Using the obvious paths $\sl_{f_0} : \id_{B_0} \after f_0 = f_0$ and $\sl_{f_1} : \id_{B_1} \after f_1 = f_1$, this reduces to showing that the five squares of paths below commute:
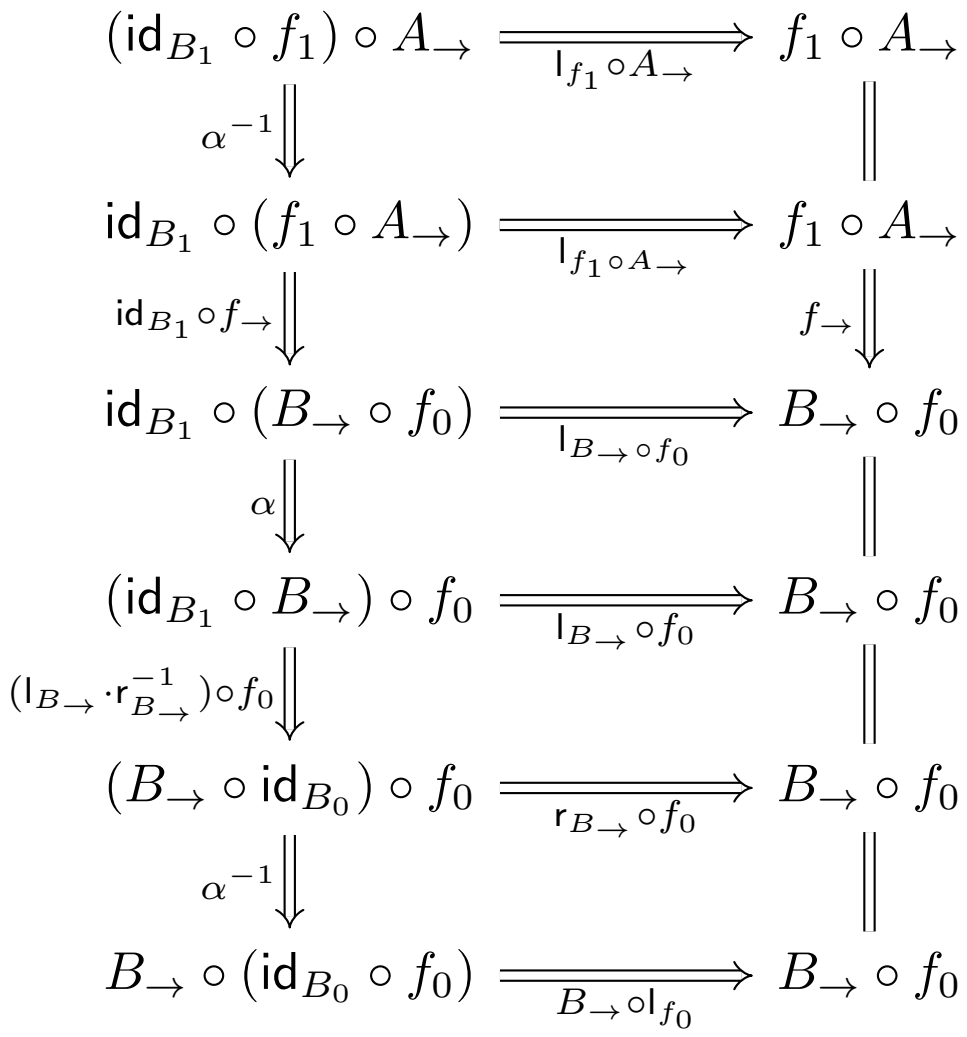
\[\begin{tikzcd}
	{(\id_{B_1} \after f_1) \after A_\to} && {f_1 \after A_\to} \\
	{\id_{B_1} \after (f_1 \after A_\to)} && {f_1 \after A_\to} \\
	{\id_{B_1} \after (B_\to \after f_0)} && {B_\to \after f_0} \\
	{(\id_{B_1} \after B_\to) \after f_0} && {B_\to \after f_0} \\
	{(B_\to \after \id_{B_0}) \after f_0} && {B_\to \after f_0} \\
	{B_\to \after (\id_{B_0} \after f_0)} && {B_\to \after f_0}
	\arrow["{\sl_{f_1} \after A_\to}"', Rightarrow, from=1-1, to=1-3]
	\arrow["{\alpha^{-1}}"', Rightarrow, from=1-1, to=2-1]
	\arrow[equals, from=1-3, to=2-3]
	\arrow["{\sl_{f_1 \after A_\to}}"', Rightarrow, from=2-1, to=2-3]
	\arrow["{\id_{B_1} \after f_\to}"', Rightarrow, from=2-1, to=3-1]
	\arrow["{f_\to}"', Rightarrow, from=2-3, to=3-3]
	\arrow["{\sl_{B_\to \after f_0}}"', Rightarrow, from=3-1, to=3-3]
	\arrow["\alpha"', Rightarrow, from=3-1, to=4-1]
	\arrow[equals, from=3-3, to=4-3]
	\arrow["{\sl_{B_\to} \after f_0}"', Rightarrow, from=4-1, to=4-3]
	\arrow["{(\sl_{B_\to} \cdot \sr_{B_\to}^{-1}) \after f_0}"', Rightarrow, from=4-1, to=5-1]
	\arrow[equals, from=4-3, to=5-3]
	\arrow["{\sr_{B_\to} \after f_0}"', Rightarrow, from=5-1, to=5-3]
	\arrow["{\alpha^{-1}}"', Rightarrow, from=5-1, to=6-1]
	\arrow[equals, from=5-3, to=6-3]
	\arrow["{B_\to \after \sl_{f_0}}"', Rightarrow, from=6-1, to=6-3]
\end{tikzcd}\] 
	
	The second and fourth of these squares commute for general path-algebra reasons. The first, third and fifth are all triangle equations for associativity, which are immediate consequences of that there's a unique $3$-ary composition operation.
	
	\item The right unitor is constructed symmetrically to the left unitor.
	
	\item The unit coherence, instead of being constructed directly, is constructed by appeal to \cref{magmoid-left-unit-right-unit}; this may result in replacing the right unitor (analogously to adjusting the data of an equivalence of categories to be an adjoint equivalence).
\end{itemize}
	
	This is enough to construct the wild category $\cC^\to$, but it remains to show that $\cC^\to$ factors orthogonally to $\Hom(\cC^\to)$. We show that when $\cC$ factors orthogonally to $T$ (and $\Hom(\cC)$), then $\cC^\to$ does also (which is sufficient as the types $T$ that $\cC^\to$ factors orthogonally to are closed under dependent sum and path types by \cref{right-orthogonality-closure}, and the hom-types of $\cC^\to$ are constructed from those of $\cC$ in this way).
	
	Given a morphism $f : A \to B$ in $\cC^\to$, a factorisation of $f$ consists of both a factorisation of $f_1$
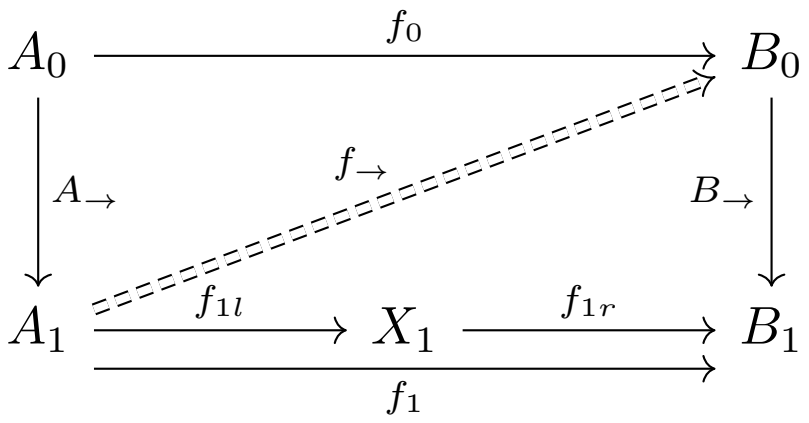
\[\begin{tikzcd}
	{A_0} &&&& {B_0} \\
	\\
	{A_1} && {X_1} && {B_1}
	\arrow["{f_0}", from=1-1, to=1-5]
	\arrow["{A_\to}", from=1-1, to=3-1]
	\arrow["{B_\to}"', from=1-5, to=3-5]
	\arrow["{f_\to}", Rightarrow, dashed, from=3-1, to=1-5]
	\arrow["{f_{1l}}", from=3-1, to=3-3]
	\arrow[""{name=0, anchor=center, inner sep=0}, "{f_1}"', shift right=3, from=3-1, to=3-5]
	\arrow["{f_{1r}}", from=3-3, to=3-5]
\end{tikzcd}\]
	and an 8-tuple consisting of $X_0$, $g_0$, $g_1$, $g_2$, three commutative squares/triangles, and a path witnessing the composite of those squares/triangles is the path $f_\to$:
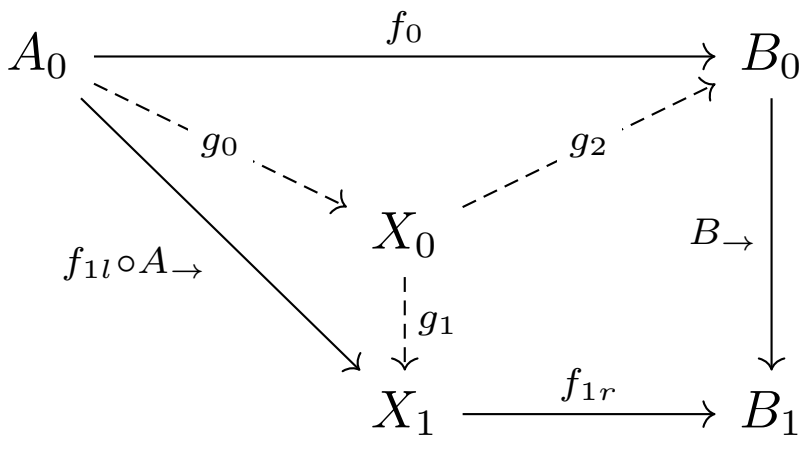
\[\begin{tikzcd}
	{A_0} &&&& {B_0} \\
	&& {X_0} \\
	&& {X_1} && {B_1}
	\arrow["{f_0}", from=1-1, to=1-5]
	\arrow["{g_0}"{description}, dashed, from=1-1, to=2-3]
	\arrow["{f_{1l} \after A_\to}"', from=1-1, to=3-3]
	\arrow["{B_\to}"', from=1-5, to=3-5]
	\arrow["{g_2}"{description}, dashed, from=2-3, to=1-5]
	\arrow["{g_1}", dashed, from=2-3, to=3-3]
	\arrow["{f_{1r}}", from=3-3, to=3-5]
\end{tikzcd}\]
	
	The type of factorisations of $f_1$ is left-orthogonal to $T$, and types left-orthogonal to $T$ are closed under dependent sums, so it only remains to show that the type of 8-tuples above is left-orthogonal to $T$.
	
	Although in principle it's possible to show this directly, we instead prove it only in the special case that $\cC$ has pullbacks:
	
\begin{lemma}
	If $\cC$ is a wild category which factors orthogonally to $\Hom(\cC)$ and $T$, and $\cC$ has pullbacks, then $\cC^\to$ factors orthogonally to $T$.
\end{lemma}
	A pullback of $A \to C \leftarrow B$ is defined as in the usual way as a representation of $\hom(-,A) \times_{\hom(-,C)} \hom(-,B)$.
\begin{proof}
	The type of 8-tuples as described above is equivalent to an object $X_0$, a morphism from $X_0$ to $X_1 \times_{B_1} B_0$, a morphism from $A_0$ to $X_0$, and a path witnessing this composite $A_0 \to X_1 \times_{B_1} B_0$ corresponds to the commutative square $f_\to$. This is just the data of a factorisation of the morphism $u : A_0 \to X_1 \times_{B_1} B_0$ corresponding to $(f_{1l \after A_\to}, f_0, f_\to)$, so this type of 8-tuples is equivalent to the type of factorisations of $u$, which is known to factor orthogonally to $T$.
\end{proof}
	
\begin{remark}\label{weaker-orthogonality-condition-insufficient}
	For deriving many parametricity results the notion `$\cC$ factors orthogonally to $\angles{T_i}_{i:I}$' can be replaced by the weaker `for any objects $A,C$ of $\cC$ and any $i:I$, composing with the composition map $c : \left(\sum_B \hom(A,B) \times \hom(B,C)\right) \to \hom(A,C)$ induces an equivalence $(T_i)^c : T_i^{\hom(A,C)} \to T_i^{\sum_B \hom(A,B) \times \hom(B,C)}$'. To my knowledge, we cannot do this weakening here: although $\cC^\to$ will still be a wild category (and we can lift associativity etc.\ from that of $\cC$) there is in general no way to conclude that $\cC^\to$ factors orthogonally in this weak sense to $T$ from that $\cC$ does.
\end{remark}

\section{Orthogonality hypotheses from parametricity axioms} \label{section-A4}

	\emph{[References only section \S2, subsection \S3.0, \cref{definition-factorisation} and \cref{definition-factors-orthogonally}]}
	
	In the previous section it was established that many parametricity results follow from hypotheses of the form `$\cC$ factors orthogonally to $T$'. We consider how to obtain such hypotheses, and how they follow from some parametricity axioms.
	
	Most categories of interest $\cC$ are locally small, so for locally $\cU$-small $\cC$, for $\cC$ to factor orthogonally to $\Hom(\cC)$ it is sufficient that $\fact{f} \perp A$ for any $A : \cU$ and any morphism $f$ of $\cC$.
	
\begin{defn}
	A (typically large) type $C$ is ($\cU$-)\defword{superconnected} iff for every $T : \cU$, $C \perp T$. (``Maps into small types are constant.'')
\end{defn}
	
\begin{example}
	If $\modal$ is a modality, every $\modal$-connected type is $\cU^\modal$-superconnected.
\end{example}
	
	In general, to see that a type $D$ is $\cU$-superconnected it often suffices to find a single $\cU$-superconnected type $I$ and show that there are lots of functions from $I$ to $D$.
	
\begin{lemma}\label{superconencted-from-bridges}
	Suppose $\bbI$ is superconnected with elements $0,1 : \bbI$, $C$ is a type with $c:C$, and there's a function $f : \bbI \times C \to C$ such that $f(0,d) = c$ and $f(1,d) = d$ always hold. Then $C$ is superconnected also.
\end{lemma}
\begin{proof}
	Immediate from \cref{orthogonality-from-bridges}.
\end{proof}
	
	Following on from this idea, the parametricity axioms will involve saying that some type $I$ is $\cU$-superconnected, and that there are `enough' functions from $I$ to $\cU$.
	
\subsection{Isomorphs and realignment}
	
	In order to state all of the axioms, the following notions are needed for the universe of types $\cU$. However as they are more generally useful, they are stated in the general case with any wild category $\cC$ in place of $\cU$.
	
\begin{defn}\label{define-realignment}
	For a wild category $\cC$, an \defword{isomorphism} is a morphism $A \mor{e} B$ such that for all objects $X$, the induced functions $e \after : \hom(X,A) \to \hom(X,B)$ and $\after e : \hom(B,X) \to \hom(A,X)$ are equivalences. $A \cong B$ denotes the type of morphisms which are isomorphisms. (When $\cC$ is $\cU$ this is just the same as $e$ having a left-inverse and a right-inverse by \cref{isomorphism-equivalent-criteria}.)
	
	For an object $A$ of $\cC$, an \defword{isomorph} of $A$ is an object $B$ equipped with an isomorphism $e : A \cong B$; the type of isomorphs of $A$ is denoted $\isos \cC A$.
	
	For a type $\varphi$, a wild category $\cC$ has \defword{$\varphi$-realignment} iff for every object $A$ of $\cC$, there is a specified section $s_{A}^{\varphi}$ of the diagonal map $\isos \cC A \to (\varphi \to \isos \cC A)$.
	
	Lastly, a \defword{realigning $\cU$-family} for $\cC$ is a family $(\varphi_p)_{p : \bbP}$ of $\cU$-small types for which $\cC$ has specified $\varphi_p$-realignment for all $p$ and there are specified $0_\bbP,1_\bbP : \bbP$ with $\varphi_{1_\bbP} \cong \1$, $\varphi_{0_\bbP} \cong \0_\cU$ and $(\0_\cU \to \Ob(\cC)) \cong \1$.\footnote{This final condition is of course automatic if $\0_\cU \cong \0$, which is almost always the case.}
\end{defn}
	
	If $\cC$ is univalent (for any objects $A,B$ the function $(A = B) \to (A \cong B)$ sending $\refl_A$ to $\id_A$ is an equivalence) then the $\isos \cC A$ all have a unique element, so $\cC$ has $\varphi$-realignment for all $\varphi$ and the entire notion trivialises.
	
	If $\cU$ is a universe of sets and $\bbP$ a family of propositions, a realigning $\bbP$-family for $\cU$ is precisely the same data as $\bbP$ satisfying axiom $\mathtt{ax}_9$ of the Orton-Pitts axioms for modelling cubical type theory \cite{OrtonPittsAxioms} (taking $\mathtt{Cof} = \bbP$).
	
	Note that all wild categories $\cC$ (with $(\0_\cU \to \Ob(\cC)) \cong \1$) have $\0_\cU$-realignment, via the constant function $\_ \mapsto (A,\id) : (\0_\cU \to \isos \cC A) \to \isos \cC A$; all wild categories $\cC$ uniquely have $\1$-realignment via evaluation at $():\1$. A wild category $\cC$ has $\2$-realignment iff $\cC$ is univalent, so usually we care about $\varphi$-realignment only for propositions $\varphi$.
	
	For a (wild or $1$-) category $\cC$, the type $\isos \cC A$ and the property `$\cC$ has $\varphi$-realignment' are \emph{not} in general invariant under equivalence of categories with $\cC$. For example, for any set $A$ with $a:A$, the indiscrete category with $A$ objects and a unique morphism between any two objects has $\isos{\mathsf{Indisc}(A)}a \cong A$, and $\mathsf{Indisc}(2)$ has $\varphi$-realignment iff $\neg\varphi \lor \neg\neg\varphi$. In \cref{essential-image-yoneda-has-realignment} it's noted that if $\Set$ has $\varphi$-realignment and $\cC$ is a locally small category then the essential image of the Yoneda embedding $\yon : \cC \to [\cC^\op,\Set]$ also has $\varphi$-realignment.

\begin{lemma}\label{realigning-family-transfers-orthogonality}
	Suppose that $(\varphi_p)_{p : \bbP}$ is a realigning $\cU$-family for $\cC$.
	Then for all types $T$ and all objects $A$ of $\cC$, $\bbP \perp T$ implies $\isos\cC A \perp T$.
\end{lemma}
\begin{proof}
	Assume $\bbP \perp T$, let $A$ be an object of $\cC$, and let $\tau : \isos\cC A \to T$. Let $s_{A}^{\varphi_p} : (\varphi \to \isos \cC A) \to \isos \cC A$ denote the section of the diagonal map provided by $\varphi_p$-realignment.
	Consider any $B : \isos\cC A$. Then	
	\[\tau(B)
	= \tau(s_{A}^{1_\bbP}(\lambda\_.B))
	= \tau(s_{A}^{0_\bbP}(\lambda\_.B))
	= \tau(s_{A}^{0_\bbP}(!_{\0_\cU \to \isos\cC{A}}))\]
	where $!_{\0_\cU \to \isos\cU{A_i}}$ is the unique function of that type, the second equality is by $s_{A}^{1_\bbP}$ necessarily being evaluation, and the third equality is by $\varphi \mapsto \tau(s_{A}^{\varphi}(\lambda\_.B)) : \bbP \to T$ being constant.
\end{proof}
	
	In particular if $\bbP$ is $\cU$-superconnected then so are the $\isos\cC A$.
	
	We will see in \S4.3 that $\isos\cC -$ landing in $\cU$-superconnected types is one of the main ingredients for showing that $\cC$ factors orthogonally to $\el_\cU$. This leads us to compute the types $\isos\cC-$ for various categories $\cC$.
	
\begin{lemma}\label{isomorphism-equivalent-criteria}
	If $\cC$ is a wild category and has an associator $\alpha_{f,g,h} : (h \after g) \after f = h \after (g \after f)$ for all composable triples of morphisms $f,g,h$, then the following are equivalent for a morphism $A \mor{e} B$:
\begin{enumerate}
	\item $e$ is an isomorphism
	\item For all objects $X$, the function $\after e : \hom(B,X) \to \hom(A,X)$ is an equivalence
	\item For all objects $Y$, the function $e \after : \hom(Y,A) \to \hom(Y,B)$ is an equivalence
	\item There are morphisms $B \mor{l} A$ and $B \mor{r} A$ such that $l \after e = \id_A$ and $e \after r = \id_B$
\end{enumerate}
\end{lemma}
\begin{proof}
	By definition, (1) holds iff both (2) and (3) hold. We show that (2) and (4) are equivalent; that (3) and (4) are equivalent then follows from applying the same argument in the opposite category.
	
	Assume (2). Define $B \mor{e'} A$ as $e' \defeq (\after e)^{-1}(\id_A)$. Then by construction $e' \after e = (\after e)^{-1}(\id_A) \after e = \id_A$, so $e'$ is left-inverse to $e$. Hence for any morphism $A \mor{x} X$, $(x \after e') \after e = x \after (e' \after e) = x \after \id_A = x$ so $\after e'$ is inverse to $\after e$. In particular, $e \after e' = (\id_B \after e) \after e' = \id_B$, so $e'$ is also a right-inverse to $e$. Hence (4).
	
	Assume (4), with left-inverse $l$ and right-inverse $r$ to $e$. For any morphism $A \mor{x} X$, $x = x \after \id_A = x \after (e \after r) = (x \after e) \after r$, so $\after r$ is left-inverse to $\after e$. Similarly for any morphism $B \mor{x} X$, $x = x \after \id_B = x \after (l \after e) = (x \after l) \after e$, so $\after l$ is right-inverse to $\after e$. Hence $\after e$ is an equivalence, so (2).
	
	Lastly, (1), (2) and (3) are all clearly homotopy-propositions; we show (4) is also. If $e$ is an isomorphism, the data of a left inverse $(l : \hom(B,A), l_= : l \after e = \id_A)$ is equivalent to the data $(l : \hom(B,A), l_= : l = (\after e)^{-1}\id_A)$, which is contractible. Similarly for right inverses.
\end{proof}
	
\begin{corol}\label{assoc-implies-opposite-equivalences}
	If $\cC$ is a wild category and has an associator $\alpha_{f,g,h} : (h \after g) \after f = h \after (g \after f)$ for all composable triples of morphisms $f,g,h$, then for any object $X$, $\isos\cC X \cong \isos{\cC^\op} X$.
\end{corol}
\begin{proof}
	Isomorphisms $X \mor{e} Y$ out of $X$ are in bijection with isomorphisms $X \xleftarrow{e^{-1}} Y$ into $X$.
\end{proof}
	
	
	
	Behaviour of $\isos\cC-$ is not necessarily well-behaved under products. For a category $\cC$ and type $A$, and $X : A \to \Ob(\cC)$ the type $\isos{\cC^A}X$ is easily seen to be equivalent to $\prod_{a:A} \isos\cC{X(a)}$, but we don't know much about this type. In particular, having $\isos\cC{X(a)} \perp T$ for each $a : A$ is in general insufficient to ensure that $\prod_{a:A} \isos\cC{X(a)} \perp T$.

	Fortunately, this is not the case with $\varphi$-realignment.
\begin{prop}\label{realignment-on-product-categories}
	Let $\varphi : \cU$, and suppose that for each $i:I$ that $\cC_i$ is a wild category with (a specified) $\varphi$-realignment. Then $\prod_{i:I} \cC_i$ has a $\varphi$-realignment.
\end{prop}
\begin{proof}
	For any object $X$ of $\prod_i \cC_i$, note that $\isos{\prod_{i:I} \cC_i}X \cong \prod_{i:I} \isos{\cC_i}{X_i}$. Then the sections $(\varphi \to \isos{\cC_i}{X_i}) \to \isos{\cC_i}{X_i}$ combine to give a section $(\varphi \to \prod_{i:I} \isos{\cC_i}{X_i}) \to \prod_{i:I} \isos{\cC_i}{X_i}$.
\end{proof}
	
\subsubsection{Amnestic isofibrations}
	
	As we are interested in identifying the types $\isos\cC X$ for various (wild) categories $\cC$, it is useful to be able to relate $\isos\cC X$ and $\isos\cD {F(X)}$ for a functor $F : \cC \to \cD$. Amnestic isofibrations give a condition on functors $F$ which induce an equivalence $\isos\cC X \cong \isos\cD {F(X)}$; most ``forgetful'' functors are amnestic isofibrations.
	
\begin{defn}
	Let $p : \cE \to \cC$ be a wild functor. $p$ is an \defword{amnestic isofibration} iff $p$ preserves isomorphisms and for every object $E$ of $\cE$ and isomorphism $f : pE \to C$ in $\cC$, there is a unique object $\hat C$ and isomorphism $\hat f : E \to \hat C$ which are sent to $C$ and $f$ by $p$:
\[\begin{tikzcd}
	E & {\exists! \hat C} & {\in \cE} \\
	pE & C & {\in \cC}
	\arrow["{\exists! \hat f}", dotted, from=1-1, to=1-2]
	\arrow[maps to, from=1-1, to=2-1]
	\arrow[shift left=10, maps to, from=1-1, to=2-1]
	\arrow[maps to, from=1-2, to=2-2]
	\arrow["p", from=1-3, to=2-3]
	\arrow["f"', from=2-1, to=2-2]
\end{tikzcd}\]
\end{defn}
	
\begin{lemma}\label{amnestic-isofibration-isomorph-equivalence}
	Let $p : \cE \to \cC$ be an amnestic isofibration. For any object $E$ of $\cE$, $\isos\cE E \cong \isos\cC {pE}$.
\end{lemma}
\begin{proof}
	The equivalence is given by sending $E \mor{f} C$ to $pE \mor{pf} pC$; this is a function as $p$ preserves isomorphisms. As $p$ is an amnestic isofibration, the fibres of $p : \isos\cE E \to \isos\cC {pE}$ are contractible, so this is an equivalence.
\end{proof}
	
\begin{corol}\label{amnestic-isofibration-lift-realigning-family}
	Let $p : \cE \to \cC$ be an amnestic isofibration. If $(\varphi_p)_{p : \bbP}$ is a realigning $\cU$-family for $\cC$ (and $(\0_\cU \to \Ob(\cE)) \cong \1$) then $(\varphi_p)_{p : \bbP}$ is also a realigning $\cU$-family for $\cE$.
\end{corol}
	
	Typically, when $\cC$ is some category, $\cE$ is some category whose objects are objects of $\cC$ with some extra structure and morphisms are morphisms of $\cC$ preserving this extra structure, then the forgetful functor $p : \cE \to \cC$ will typically be an amnestic isofibration. For example:
	
\begin{prop}\label{amnestic-isofibrations-big-list}
	The following functors between $1$-categories are all amnestic isofibrations:
\begin{itemize}
	\item The forgetful functor $T\mathsf{Alg} \to \cC$ associated to any endofunctor or monad $T$ on a $1$-category $\cC$
	\item The functor $\cC^\cD \to \cC^{\Ob \cD}$ given by composition with the inclusion $\Ob \cD \hookrightarrow \cD$ for any $1$-categories $\cC$, $\cD$
	\item The forgetful functors $\cat{Pos} \to \Set$, $\cat{Top} \to \Set$ and $\cat{Met} \to \Set$ from the categories of posets, topological spaces, and metric spaces (with distance-nonincreasing maps).
	\item For any functor $F : \cC^\op \to \Set$, the projection $\operatorname{elts}(F) \to \cC$ from the category of elements of $F$ is an amnestic isofibration
\end{itemize}
	As are the following wild functors between wild categories:
\begin{itemize}
	\item Any replete subcategory inclusion $\cC \hookrightarrow \cD$ ($\cC$ is a replete subcategory of $\cD$ iff whenever $f : c \cong c'$ in $\cD$ and $c \in \cC$ then $c',f \in \cC$ also)
	\item If $G$ and $F$ are both amnestic isofibrations, then so is the composite $\cE \mor{G} \cD \mor{F} \cC$
	\item If the wild functor $\cD \mor{F} \cC$ is an amnestic isofibration and the wild categories $\cD$ and $\cC$ have associators then $\cD^\op \mor{F^\op} \cC^\op$ is an amnestic isofibration
\end{itemize}
\end{prop}
\begin{proof}
	Each of these are immediate from direct calculation, using \cref{assoc-implies-opposite-equivalences} for the final bullet.
\end{proof}
	
\begin{corol}\label{essential-image-yoneda-has-realignment}
	Suppose $\Set$ has $\varphi$-realignment. For any locally small $1$-category $\cC$, the essential image of the Yoneda embedding $\yon_\cC : \cC \to [\cC^\op,\Set]$ also has $\varphi$-realignment.
\end{corol}
\begin{proof}
	As $\Set$ has $\varphi$-realignment, so does $\Set^{\Ob_\cC}$ by \cref{realignment-on-product-categories}. Then $\operatorname{essimg}(\yon_\cC) \hookrightarrow [\cC^\op,\Set]$ and $[\cC^\op,\Set] \to \Set^{\Ob_\cC}$ are amnestic isofibrations by \cref{amnestic-isofibrations-big-list}, so as $\Set^{\Ob_\cC}$ has $\varphi$-realignment so do $[\cC^\op,\Set]$ and $\operatorname{essimg}(\yon_\cC)$.
\end{proof}
	
	Lastly, we consider an example of a nontrivial amnestic isofibration between wild categories.
	
\begin{prop}\label{wild-category-of-algebras}
	Let $\cC$ be a wild category which factors orthogonally to $\Hom(\cC)$, and let $F : \cC \to \cC$ be a wild functor. Then the wild category $F\mathsf{Alg}$ of $F$-algebras exists, and the forgetful functor $F\mathsf{Alg} \to \cC$ is an amnestic isofibration.
\end{prop}
\begin{proof}
	The construction of $F\mathsf{Alg}$ is similar to the construction of $\cC^\to$ from \cref{arrow-wild-categories}.
\begin{itemize}
	\item Objects of $F\mathsf{Alg}$ are pairs of an object and a morphism $(A : \Ob_\cC,\allowbreak a :\nobreak \hom(FA, A))$.
	\item Morphisms $(A,a) \to (B,b)$ are quadruples $(f : \hom(A,B), f' : \hom(FA,FB),\allowbreak f_= : f \after a = b \after f', f'_= : f' = Ff)$. The data of the second and fourth components is contractible, but stating in this way allows easier definitions of composition and unitors.
	\item The identity morphism on $(A,a)$ is given by $(\id_A, \id_{FA}, \sl_a \cdot \sr_a^{-1}, (i^F_A)^{-1})$.
	\item The composite of morphisms $(A,a) \mor{(f,f',f_=,f'_=)} (B,b) \mor{(g,g',g_=,g'_=)} (C,c)$ has its first, second and third components respectively given by the second, first and third components of the $\cC^\to$-composition of the morphisms $(FA,A,a) \mor{(f',f,f_=)} (FB,B,b) \mor{(g',g,g_=)} (FC,C,c)$, and fourth component, lying in $g' \after f' = F(g \after f)$, given after path induction on $f'_=$ and $g'_=$ as the path in $Fg \after Ff = F(g \after f)$ from both being the unique $2$-ary composition map over $F$ from \cref{awesome-wild-cat-coherence}.
	\item Similarly, the left unitor, right unitor, and unit coherence for $F\mathsf{Alg}$ each have the first/second/third components of the path defined as the second/first/third components of the corresponding path in $\cC^\to$, and have their fourth components given by (if necessary) path induction on the $f'_=$ and then uniqueness of the $1$-ary or $0$-ary composition map over $F$.
\end{itemize}
	It isn't necessary to have explicit descriptions for the unitors or unit coherence, although one could in principle construct them explicitly by using \cref{awesome-wild-cat-coherence} to get many coherence laws for composition in $\cC$ and for $F$, and working it out by hand.
	
	It is easy to see that the forgetful functor $U$ from $F\mathsf{Alg}$ to $\cC$ which selects the first components of objects and morphisms is a wild functor. Also if morphism $e$ in $F\mathsf{Alg}$ has a left and right inverse, then this is preserved by $U$, so by \cref{isomorphism-equivalent-criteria} $U$ preserves isomorphisms.
	
	Now let $A \mor{f} B$ be an isomorphism in $\cC$, and $(A,a)$ be a $F$-algebra. We would like to show that this data has a unique lift to a morphism $\hat f$ with $U \hat f = f$ i.e.\ that the type of quadruples
	\[(b : \hom(FB,B), f' : \hom(FA,FB), f_= : f \after a = b \after f', f'_= : f' = Ff)\]
	is contractible. Path induction on $f'_= : f' = Ff$ shows this is equivalent to the type of pairs
	\[(b : \hom(FB,B), f_= : f \after a = b \after Ff)~.\] As $F$ preserves composition, $F$ preserves having a left/right inverse, so preserves isomorphisms. Hence $\after Ff$ is an equivalence, and this type is equivalent in turn to the type of pairs
	\[(b : \hom(FB,B), f_= : (\after Ff)^{-1}(f \after a) = b)\]
	which is evidently contractible. Hence $U$ is an amnestic isofibration.
\end{proof}

\subsection{The parametricity axioms}
	
	There are three parametricity axioms we're interested in, which we will discuss in decreasing order of strength (and can each be stated independently):
	
	Recall that an inhabited type $A$ is $\cU$-superconnected if all functions from $A$ to any $\cU$-small type are constant, and that $\isos\cU{A}$ is the type of pairs $(B,e)$ with $B : \cU$ and $e : A \cong B$ an isomorphism (bijection) from $A$ to $B$.
	
\begin{defn}[Univalent Parametricity Axiom]\label{axiom-upa}
	The universe $\cU$ satisfies the univalent parametricity axiom (UPA) iff $\cU$ is $\cU$-superconnected and univalent.
\end{defn}
	
\begin{defn}[Realignment Parametricity Axiom]\label{axiom-rpa}
	The universe $\cU$ satisfies the realignment parametricity axiom (RPA) iff there is a specified realigning $\cU$-family $(\varphi_p)_{p : \bbP}$ for $\cU$ for which $\bbP$ is $\cU$-superconnected.
\end{defn}
	
\begin{defn}[Isomorph Parametricity Axiom]\label{axiom-ipa}
	The universe $\cU$ satisfies the isomorph parametricity axiom (IPA) iff $\cU$ and $\prod_{i:I} \isos\cU{A_i}$ are $\cU$-superconnected for any family of types $A_- : I \to \cU$ (with $I$ possibly large).
\end{defn}
	In light of \cref{connected-product-of-connected-types}, this is equivalent to:
\begin{itemize}
	\item[--] $\cU$ and $\prod_{A : \cU} \isos\cU{A} \to \isos\cU{A}$ are $\cU$-superconnected
\end{itemize}
	which in particular doesn't depend on the universe the large type $I$ belongs to. 
	
	When the ``parametricity axiom'' is referred to unqualified, it refers to the isomorph parametricity axiom.
	
	These axioms are in descending order of strength. UPA and IPA are properties of the universe, but RPA includes additional realignment structure. RPA and IPA are very similar: almost all parametricity results following from RPA also follow from IPA, and all models of IPA constructed in \cref{section-A5} are models of RPA.
	
\begin{prop}\label{rpa-plus-univalence-equals-upa}
	The universe $\cU$ satisfies UPA iff it is univalent and satisfies RPA.
\end{prop}
\begin{proof}
	If $\cU$ satisfies UPA, taking $\bbP = \cU$ shows $\cU$ satisfies RPA also: as the $\isos\cU A$ are contractible, $P$-realignment holds for all types $P$.
	
	Conversely suppose $\cU$ is univalent and satisfies RPA via the type family $|-| : \bbP \to \cU$. Then for any $T : \cU$, $\tau : \cU \to T$ and $B : \cU$,
	\[\tau(B) = \tau(B^{\1}) = \tau(B^{|1_\bbP|}) = \tau(B^{|0_\bbP|}) = \tau(B^{\0_\cU}) = \tau(\1)\]
	where the middle equality holds via constancy of $\tau(B^{|-|}) : \bbP \to T$, so $\tau$ is constant.
\end{proof}
	
\begin{prop}\label{rpa-implies-ipa}
	If the universe $\cU$ satisfies RPA, then it satisfies IPA.
\end{prop}
\begin{proof}
	For each $\varphi : \bbP$, let $s_A^\varphi : (|\varphi| \to \isos \cU A) \to \isos \cU A$ be the section provided by $|\varphi|$-realignment.
	
	To show $\cU$ is $\cU$-superconnected, let $T : \cU$ and $\tau : \cU \to T$. For any $B : \cU$,
	\[\tau(B) = \tau(B^{\1}) = \tau(B^{|1_\bbP|}) = \tau(B^{|0_\bbP|}) = \tau(B^{\0_\cU}) = \tau(\1)\]
	where the first equality holds by constancy of $(B',e:B \cong B') \mapsto \tau(B') : \isos\cU B \to T$, the middle equality holds by constancy of $\tau(B^{|-|}) : \bbP \to T$, and the last equality holds by constancy of $(B',e:\1 \cong B') \mapsto \tau(B') : \isos\cU \1 \to T$, so $\tau$ is constant.
	
	To show $\prod_{A : \cU} \isos\cU{A} \to \isos\cU{A}$ is $\cU$-superconnected it suffices by \cref{orthogonality-from-bridges} to, for each $A : \cU$ and $a : \isos\cU A$, exhibit a function $f_{A,a} : \bbP \times \isos\cU A \to \isos\cU A$ with $f_{A,a}(0,-)$ constant and $f_{A,a}(1,-) = \id_{\isos\cU A}$. Such $f_{A,a}$ are given by $f_{A,a}(\varphi,e) = s_A^\varphi(\lambda\_.e)$; $f_{A,a}(0,-)$ is constant with value $s_A^0(!_{\0_{\cU} \to \isos\cU A})$ for $!_{\0_{\cU} \to \isos\cU A}$ the unique inhabitant of $\0_{\cU} \to \isos\cU A$.
\end{proof}
	
	The isomorph parametricity axiom doesn't state that powers $\cU^I$ are $\cU$-superconnected (unlike the $\isos\cU{A}^I$), as this is unnecessary:
	
\begin{lemma}
	If $\cU$ satisfies IPA and $I$ is any type, then $\cU^I$ is $\cU$-superconnected.
\end{lemma}
\begin{proof}
	Let $\tau : \cU^I \to A$ for $A : \cU$. For any $B$ in $\cU^I$,
	\[\tau(i \mapsto B(i)) = \tau(i \mapsto B(i)^\1) = \tau(i \mapsto B(i)^\0) = \tau(i \mapsto \1)\]
	Where the first equality holds by $i \mapsto B(i)$ and $i \mapsto B(i)^\1$ factoring through the projection $\prod_{i:I} \isos\cU{B(i)} \to \prod_{i:I} \cU$ using $\prod_{i:I} \isos\cU{B(i)} \perp A$, the second equality holds by $i \mapsto B(i)^\1$ and $i \mapsto B(i)^\0$ factoring through the function $X \mapsto (i \mapsto B(i)^X) : \cU \to \prod_{i:I} \cU$ using $\cU \perp A$, and the third equality holds by $i \mapsto B(i)^\1$ and $i \mapsto \1$ factoring through the projection $\prod_{i:I} \isos\cU{\1} \to \prod_{i:I} \cU$ using $\prod_{i:I} \isos\cU{\1} \perp A$.
\end{proof}
	
\paragraph{A road not taken}
	There are several different possible formulations of the parametricity axiom, and it's not obvious how to find one with the ``right'' strength.
	
	In a different direction, most models that we will consider arise from a stronger version of RPA, where $\cU$ is the subuniverse of some larger universe $\cV$ consisting of the $\modal$-modal types. This could be stated as an axiom e.g.\ ``the universe $\cV$ has a sufficiently well-behaved and nontrivial modality $\modal$ and a $\cV^\modal$-realigning family for $\cV^\modal$'' and state all of the results about $\cV^\modal$ instead of for $\cU$. Although mathematically sound and sufficient, this excludes some models of interest (such as realisability models that come with one impredicative universe only, or if the type theory lacks the HITs/QITs to construct $\modal$) and shifts some of the focus from $\cU$, the universe we care about, to $\cV$, which is more of a tool for our purposes.

\subsection{Bridges}
	
	We now move on to a notion of when a wild category $\cC$ is ``bridgeable'' which will be used to help show that $\cC$ factors orthogonally to $\el_\cU$. The idea is that for a $\cU$-superconnected type $\bbI$, if there are enough functions from $\bbI$ to $\fact f$, then $\fact f$ should be $\cU$-superconnected too.
	
	We could have a general notion of bridge given by maps out of a bipointed $\bbI$, similar to the bridge types of prior works \cite{InternalParaCubical,ParametricQuantifiers} which both have $\bbI$ behave substructurally (analogously to the interval of cubical type theory), but this won't be useful to our development.
	
\begin{defn}
	Let $(\bbI,0_\bbI,1_\bbI)$ be a bipointed type. A wild category $\cC$ is \defword{$\bbI$-bridgeable} iff every $i : \bbI$ and morphism $C \mor{f} D$ is equipped with a factorisation $B_i(f) : \fact{f}$ of $f$, subject to the requirements that the left factor of $B_i(f)$ is an isomorphism if $i=0$ or $f = \id$, and the right factor of $B_i(f)$ is an isomorphism if $i=1$ or $f = \id$.
\end{defn}
	
	Each $B_i$ will provide a section of the object component of the composition functor $\cC^{\bullet \to \bullet \to \bullet} \to \cC^{\bullet \to \bullet}$. No requirement that this section acts on morphisms or is functorial is imposed (although this can be useful and occurs in most examples). Of these functorial factorisations of $\cC$, $B_0$ is initial and $B_1$ is terminal.
	
\begin{example}
	For a prototypical example, we can see that $\Set$ is $(\cU,\1,\0)$-bridgeable. Let $f : C \to D$ be a function, $\varphi$ be a type and consider the set $X_\varphi$ of pairs of a $d : D$ and a function $p : \varphi \to f^{-1}\{d\}$ selecting $\varphi$ members of $C$ that map to $D$. There's a function $C \to X_\varphi$ that takes $c$ to $(f(c), \lambda\_.c)$ and a function $X_\varphi \to C$ that takes $(d,\_)$ to $d$. It's not hard to check that these functions compose to $f$ and are isomorphisms when required to be. This example is generalised in \cref{pullbacks-imply-bridges}.
\end{example}

	Diagrammatically, this situation looks like a method of interpolating between the right and left factorisations of $f$, as below:
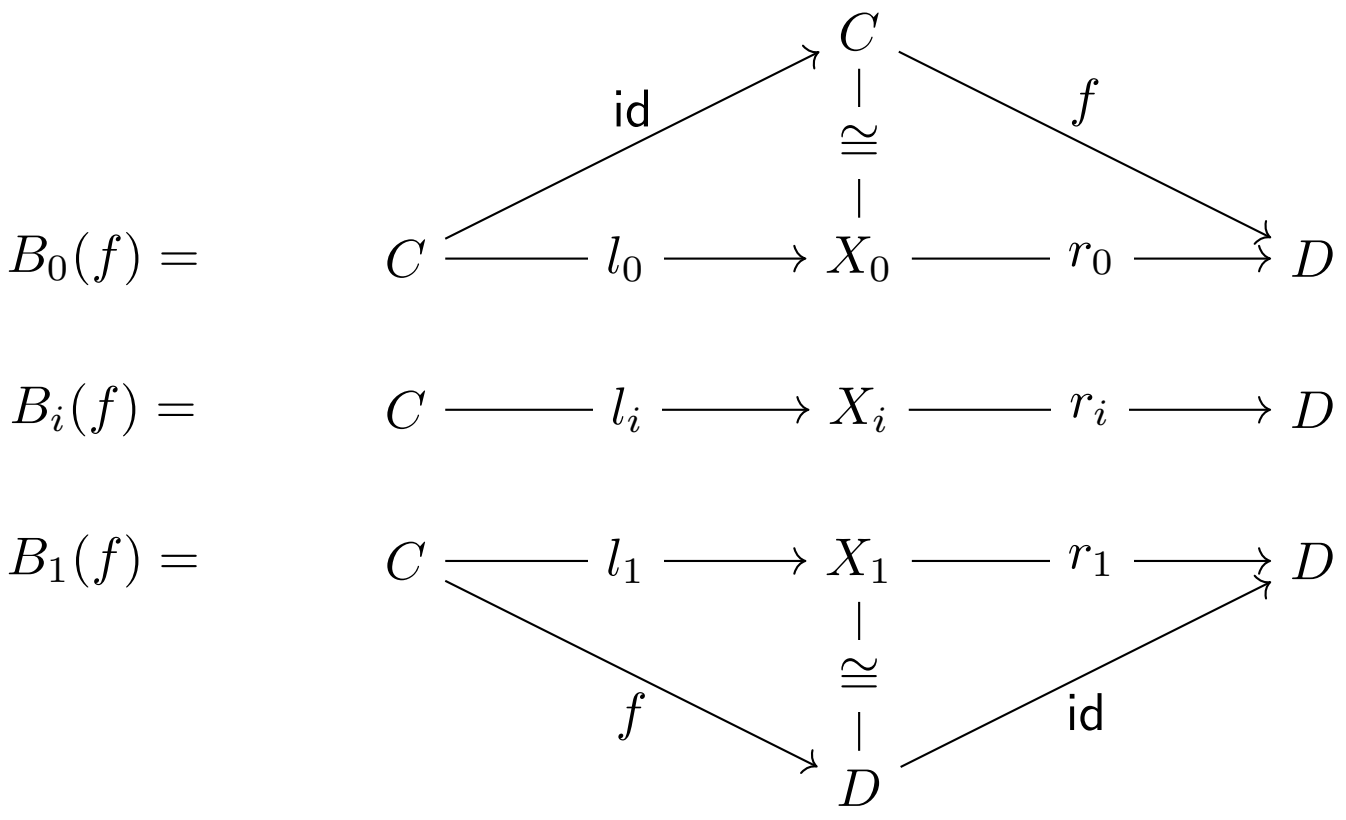
\begin{center}	
\begin{tikzpicture}
	\node(f0) at (-2,1)  {$B_0(f)=$};
	\node(fs) at (-2,0)  {$B_i(f)=$};
	\node(f1) at (-2,-1) {$B_1(f)=$};
	\node(x0) at (0,1)   {$C$};
	\node(xs) at (0,0)   {$C$};
	\node(x1) at (0,-1)  {$C$};
	\node(m0) at (3,1)   {$X_0$};
	\node(ms) at (3,0)   {$X_i$};
	\node(m1) at (3,-1)  {$X_1$};
	\node(y0) at (6,1)   {$D$};
	\node(ys) at (6,0)   {$D$};
	\node(y1) at (6,-1)  {$D$};
	\node(iy) at (3,2.5) {$C$};
	\node(ix) at (3,-2.5){$D$};
	
	\draw [->] (x0) -- (m0) node[midway,fill=white]  {$l_0$};
	\draw [->] (m0) -- (y0) node[midway,fill=white]  {$r_0$};
	\draw [->] (xs) -- (ms) node[midway,fill=white]  {$l_i$};
	\draw [->] (ms) -- (ys) node[midway,fill=white]  {$r_i$};
	\draw [->] (x1) -- (m1) node[midway,fill=white]  {$l_1$};
	\draw [->] (m1) -- (y1) node[midway,fill=white]  {$r_1$};
	\draw [->] (x0) -- (iy) node[midway,above]  {$\id$};
	\draw [->] (iy) -- (y0) node[midway,above]  {$f$};
	\draw [->] (x1) -- (ix) node[midway,below]  {$f$};
	\draw [->] (ix) -- (y1) node[midway,below]  {$\id$};
	\draw      (iy) -- (m0) node[midway,fill=white]  {$\cong$};
	\draw      (ix) -- (m1) node[midway,fill=white]  {$\cong$};
\end{tikzpicture}
\end{center}	
	
	Bridgeability is primarily useful for showing that a category $\cC$ factors orthogonally to a type family, as shown below.  
	
\begin{thm}\label{bridges-imply-factoring-orthogonally}
	Let $\cC$ be a wild category which is $(\bbI,0_\bbI,1_\bbI)$-bridgeable, and $\angles{T_j}_{j:J}$ a type family that includes $\Hom(\cC)$. If for all $j:J$, $\bbI \perp T_j$ and for all objects $A$ of $\cC$, $\isos\cC A \perp T_j$ and $\isos{\cC^\op} A \perp T_j$, then $\cC$ factors orthogonally to $\angles{T_j}_{j:J}$.
\end{thm}
\begin{proof}
	The theorem will follow by verifying the hypotheses for \cref{often-endpoint-agreement-sufficient}. Note that by \cref{right-orthogonality-closure}, we may assume that $\angles{T_j}_{j:J}$ includes the type family $\angles{f=g}_{f,g : \hom(c,c'), c,c' : \Ob_\cC}$. First, for any
	
	Let $C \mor{f} E$ be a morphism of $\cC$ and $B : \bbI \to \fact{f}$ witness $\bbI$-bridgeability. Write $B_i(f) \equiv (p_i : f = C \mor{l_i} X_i \mor{r_i} E)$. Fix $\tau : \fact f \to T_j$.
	
	Firstly, the following three equalities shall be established in turn
	\[\tau(\factl f) = \tau B_1(f) = \tau B_0(f) = \tau(\factr f)~.\]
	
	To show $\tau(\factl f) = \tau B_1(f)$, define $M_L : \isos{\cC^\op}E \to \fact f$ by
	\[M_L(A,e:A \cong E) = (\mathsf{invpath}_{((\after e)^{-1}f) \after e = f} : f = C \mor{(\after e)^{-1}f} A \mor{e} E)\]
	and note that $\tau \after M_L : \isos{\cC^\op} E \to T_j$ is constant and that there are paths $p_1 : M_L(E,\id_E) = \factl f$ and $p_2 : M_L(B_1(f)_{middle, right}) = B_1(f)$, hence $\tau(\factl f) = \tau(B_1(f))$.
	
	To show $\tau B_1(f) = \tau B_0(f)$, note that $i \mapsto \tau B_i(f) : \bbI \to T_j$ is constant, and apply this to $1_\bbI,0_\bbI$.
	
	To show $\tau B_0(f) = \tau(\factr f)$, define $M_R : \isos{\cC}C \to \fact f$ by
	\[M_R(A,e:C \cong A) = (\mathsf{invpath}_{e \after ((e \after)^{-1}f) = f} : f = C \mor{e} A \mor{(e \after)^{-1}f} E)\]
	and note that $\tau \after M_R : \isos{\cC} C \to T_j$ is constant and that $p_3 : M_R(B_0(f)_{middle, left}) = B_0(f)$ and $p_4 : M_R(C,\id_C) = \factr f$, hence $\tau(B_0(f)) = \tau(\factr f)$.
	
	This creates a path $\tau^= : \tau(\factl f) = \tau(\factr f)$ as this composite:
\begin{align*}
	&~ \tau(\factl f) \\
	\cdots \mor{\ap_\tau(p_1^{-1})} &~ \tau M_L(E,\id_E) \\
	\cdots \mor{\constpath{\tau M_L}{\_}{\_}} &~ \tau M_L(B_1(f)_{middle, right}) \\
	\cdots \mor{\ap_\tau(p_2)} &~ \tau(B_1(f)) \\
	\cdots \mor{\constpath{\tau B_-(f)}{\_}{\_}} &~ \tau(B_0(f)) \\
	\cdots \mor{\ap_\tau(p_3^{-1})} &~ \tau M_R(B_0(f)_{middle, left}) \\
	\cdots \mor{\constpath{\tau M_R}{\_}{\_}} &~ \tau M_R(C,\id_C) \\
	\cdots \mor{\ap_\tau(p_4)} &~ \tau(\factr f)
\end{align*}
	
	In order to apply \cref{often-endpoint-agreement-sufficient} and deduce the theorem, it remains to prove that when $f$ is $\id_C$ that $\tau^=$ is $\ap_\tau(\facteq C)$. Note that this is automatic when $\angles{T_j}_j$ only contains sets.
	
	Let $\operatorname{isofact}(C)$ be the type of factorisations of $\id_C$ for which both the left morphism and right morphism are isomorphisms. Define $\tau' : \operatorname{isofact}(C) \to T_j$ as the restriction of $\tau$. As being an isomorphism is a property, this is a subtype of $\fact{\id_C}$. By \cref{wild-category-associativity}, composition is associative, so when $s,r$ are morphisms with $r \after s = \id$, $s$ is an isomorphism iff $r$ is (by the usual proof), and $s$, $r$ uniquely determine each other.
	
	In particular, this means that $M_L$, $B_-(\id_C)$ and $M_R$ all factor through the inclusion of $\operatorname{isofact}(C)$ into $\fact{\id_C}$. Denote these restricted functions by $M_L^r$, $B_-(\id_C)^r$ and $M_R^r$. Additionally $M_R^r : \isos\cC C \to \operatorname{isofact}(C)$ is an equivalence, so $\operatorname{isofact}(C) \perp T_j$.
	
	This lets us show that the previous diagram is equal to the one below, wherein $\angles{q,\_}$ is the path sent to $q$ by the inclusion $\operatorname{isofact}(C) \hookrightarrow \fact{\id_C}$.
\begin{align*}
	&~ \tau'(\factl {\id_C},\_) \\
	\cdots \mor{\ap_{\tau'}\angles{p_1,\_}^{-1}} &~ \tau'(M_L^{r}(E,\id_E)) \\
	\cdots \mor{\constpath{\tau' M_L}{\_}{\_}} &~ \tau'M_L^{r}(B_1({\id_C})_{middle, right}) \\
	\cdots \mor{\ap_{\tau'}\angles{p_2,\_}} &~ \tau'(B_1({\id_C})^{r}) \\
	\cdots \mor{\constpath{\tau' B_-({\id_C})^{r}}{\_}{\_}} &~ \tau'(B_0({\id_C})^{r}) \\
	\cdots \mor{\ap_{\tau'}\angles{p_3,\_}^{-1}} &~ \tau'M_R^{r}(B_0({\id_C})_{middle, left}) \\
	\cdots \mor{\constpath{\tau' M_R^{r}}{\_}{\_}} &~ \tau'M_R^{r}(C,\id_C) \\
	\cdots \mor{\ap_{\tau'}\angles{p_4,\_}} &~ \tau'(\factr {\id_C},\_)
\end{align*}
	
	Additionally, $\ap_\tau(\facteq C) = \ap_{\tau'}\angles{\facteq C,\_}$, so it's sufficient to show the composite path above equals $\ap_{\tau'}\angles{\facteq C,\_}$. As $\operatorname{isofact}(C) \perp T_j$, $\tau'$ is constant, so there is a path $q : \tau' = \lambda \_.t$ for some $t : T_j$. Induction on $q$ reduces this to proving $\refl_t \cdot \constpath{\lambda\_.t}\_\_ \cdot \refl_t \cdot \constpath{\lambda\_.t}\_\_ \cdot \refl_t \cdot \constpath{\lambda\_.t}\_\_ \cdot \refl_t = \refl_t$, which holds as the $\constpath{\lambda\_.t}\_\_$ are each $\ap_{\lambda g.t}(p) \cdot \ap_{\lambda g.t}(p)^{-1}$ for some (irrelevant) paths $p$.
\end{proof}
	
	Typically, showing that a wild category $\cC$ factors orthogonally to $T$ has been reduced into two parts: showing that $\isos\cC A \perp T$, which has been covered previously for many wild categories $\cC$; and showing that $T$ is $\bbI$-bridgeable for some appropriate $\bbI$.
		
\subsubsection{Obtaining bridgeable 1-categories}

	Let $A$ be a set. An \defword{$A$-ary pullback} is a limit of a diagram whose shape $\Delta A * 1$ has $A$ objects together with a terminal object $\top$ and only identity morphisms and morphisms into $\top$. For example, here are the diagram shapes for $0$, $1$, $2$ and $3$-ary pullbacks:
\[\begin{tikzpicture}
	\node(t0)  at (-1,1)  {$\top$};
	\node(t1)  at (2,1)   {$\top$};
	\node(t2)  at (5,1)   {$\top$};
	\node(t3)  at (8,1)   {$\top$};
	\node(b11) at (2,0)   {$\bullet$};
	\node(b21) at (4.5,0) {$\bullet$};
	\node(b22) at (5.5,0) {$\bullet$};
	\node(b31) at (7,0)   {$\bullet$};
	\node(b32) at (8,0)   {$\bullet$};
	\node(b33) at (9,0)   {$\bullet$};
	
	\draw [->] (b11) -- (t1);
	\draw [->] (b21) -- (t2);
	\draw [->] (b22) -- (t2);
	\draw [->] (b31) -- (t3);
	\draw [->] (b32) -- (t3);
	\draw [->] (b33) -- (t3);
\end{tikzpicture}\]

\begin{lemma}\label{pullbacks-imply-bridges}
	Let $(\bbI,0_\bbI,1_\bbI)$ be a strictly bipointed set and $\cC$ be a $1$-category which for all $i : \bbI$ has all $(i = 1_\bbI)$-ary pullbacks. Then $\cC$ is $(\bbI,1_\bbI,0_\bbI)$-bridgeable.
\end{lemma}
\begin{proof}
	Let $C \mor{f} D$ be a morphism of $\cC$. For each $i : \bbI$, let $\varphi$ be the proposition $i = 1_\bbI$. Let $J_\varphi : (\varphi * \1) \to \cC$ be the diagram for a $\varphi$-ary pullback where we take the $\varphi$ non-terminal objects to $C$, the terminal object to $D$, and the non-identity morphisms to $f$. Note there is a cone from $C$ to $J_p$ which takes the morphisms $C \to C$ to be $\id_C$ and the morphisms $C \to D$ to be $f$.
	
	$J_\varphi$ has a limit $\lim J_\varphi$. The cone from $C$ to $J_\varphi$ gives a morphism $C \mor{c_\varphi} \lim J_\varphi$ by the universal property of limits. The projection map at the terminal object of the diagram $J_\varphi$ gives a morphism $\lim J_\varphi \mor{\pi_\varphi} D$. The composite of these two morphisms is $f$, so this defines a factorisation of $f$ for each $\varphi$. In particular, this defines a function $i \mapsto (C \mor{l_i} X_i \mor{r_i} D) : \bbI \to \fact{f}$ by $(C \mor{l_i} X_i \mor{r_i} D) = (C \mor{c_{i = 1_\bbI}} \lim J_{i = 1_\bbI} \mor{\pi_{i = 1_\bbI}} D)$. 
	
	In case $i$ is $1_\bbI$, the factorisation $C \mor{l_1} X_1 \mor{r_1} D$ has that $l_1$ is an isomorphism (as $1$-ary pullbacks select the source). In case $i$ is $0_\bbI$, the factorisation $C \mor{l_0} X_0 \mor{r_0} D$ has that $r_0$ is an isomorphism (as $0$-ary pullbacks select the target).
\end{proof}

\subsubsection{Obtaining bridgeable wild categories}
	
	The basic idea for obtaining bridgeable wild categories $\cC$ is the same as for 1-categories: if enough subfinite wide pullbacks exist then $\cC$ is bridgeable. To do this, the wild category under consideration is taken to be associative, and extra care is taken when defining limits.
	
	\emph{For this subsubsection}, fix a wild category $\cC$ and an associator $\alpha_{f,g,h} : (h \after g) \after f = h \after (g \after f)$ for all composable triples of morphisms $\bullet \mor{f} \bullet \mor{g} \bullet \mor{h} \bullet$ in $\cC$.
	
	Let $I$ be a set, $T$ be an object of $\cC$, and $D_i \mor{d_i} T$ be a morphism for each $i : I$.
	For an object $X$ of $\cC$, a \defword{cone} with tip $X$ over this data consists of a morphism $\pi_\top : \hom(X,T)$ and for each $i : I$ both a morphism $\pi_i : \hom(X,D_i)$ and a path $\pi_i^= : d_i \after \pi_i = \pi_\top$. Denote the collection of cones with tip $X$ as $\mathsf{Cone}_{T,D,d}(X)$, or $\mathsf{Cone}(X)$ when unambiguous.
	For a morphism $f : Y \to X$ and a cone $(\pi_\top, \pi_-, \pi_-^=)$ with tip $X$, there is a cone $(f^*\pi_\top, f^*\pi_-, f^*\pi_-^=)$ with tip $Y$ which is defined by $f^*\pi_\top \defeq \pi_\top \after f$, $f^*\pi_i \defeq \pi_i \after f$ and $f\pi_i^= \defeq \alpha_{f, \pi_i, d_i}^{-1} \cdot (\pi_-^= \after f) : d_i \after (\pi_i \after f) = \pi_\top \after f$.
	A \defword{$I$-ary pullback} of this data consists of an object $P$ and a cone $\pi$ with tip $P$ such that for all objects $X$ the function $f \mapsto f^*\pi : \hom(X,P) \to \mathsf{Cone}(X)$ is an equivalence.
	
\begin{prop}\label{pullbacks-imply-bridges-wildly}
	If for all $A : \cU$, $\cC$ has all $A \to \0_\cU$-ary pullbacks, then $\cC$ is $(\cU,\0_\cU,\1)$-bridgeable.
\end{prop}
\begin{proof}
	Let $C \mor{f} D$ be a morphism of $\cC$. For any $A : \cU$, let $\varphi$ be the proposition $A \to \0_\cU$.
	
	Consider cones over the diagram with $\varphi$ morphisms into $D$, each given by $C \mor{f} D$. This has a limit $(P, p)$. Note there is a cone with tip $C$ given by $c \defeq (f, (\id_C)_{\_:\varphi}, (\sr_f)_{\_:\varphi})$.
	
	As $(P, p)$ is a limit, there is a unique morphism $l : \hom(C,P)$ with $w : l^*(p) = c$. Write the components of $w$ as $w_\top : p_\top \after l = f$, and for $u : \varphi$, $w_u : p_u \after l = \id_C$ and $w_u^= : \alpha_{l, p_u, f}^{-1} \cdot (p_u^= \after l) = \sr_f$.
	Then $(w_\top : f = C \mor{l} P \mor{p_\top} D)$ is a factorisation of $f$, parametrised by $A : \cU$.
	
	It is straightforward to observe that if $f = \id$ then $l$ and $p_\top$ are both isomorphisms.
	
	To deduce $\cC$ is $\bbI$-bridgeable, it remains to show that if $A = \0_\cU$ then $l$ is an isomorphism and if $A = \1$ then $p_\top$ is an isomorphism.
	
	Suppose that $A = \1$ so $\varphi \cong \0_\cU$. Then the composite of the equivalences
	\[\hom(X,P) \mor{f \mapsto f^*(p)} \mathsf{Cone}(X) \mor{-_\top} \hom(X,D)\]
	(using that $\varphi$ is empty in the second case) is $\after p_\top$, so the functions $\after p_\top$ are all equivalences, and by \cref{isomorphism-equivalent-criteria} $p_\top$ is an isomorphism.
	
	Suppose that $A = \0_\cU$ so $\varphi \cong \1$. Then there is a unique $u : \varphi$. $w_u$ witnesses that $l$ has a left inverse $p_u$, so (by associativity) $\after p_u$ is one-sided inverse to $\after l$, and $l$ is an isomorphism if $p$ is.
	The function $(c_\top,c_u,c_u^=) \mapsto c_u : \mathsf{Cone}(X) \to \hom(X,C)$ is an equivalence, by forgetting $(c_\top, c_u^=)$ in the singleton type of $\id_C \after c_u$.
	Then the composite of equivalences
	\[\hom(X,P) \mor{f \mapsto f^*(p)} \mathsf{Cone}(X) \mor{-_u} \hom(X,D)\]
	is $\after p_u$, so the functions $\after p_u$ are all equivalences, and by \cref{isomorphism-equivalent-criteria} $p_u$ and hence $l$ are isomorphisms.
\end{proof}
	
\subsection{Categories factoring orthogonally to \texorpdfstring{$\el_\cU$}{el_U}}
	
	With the combined tools of bridgeable categories and amnestic isofibrations, we can now show that a wide variety of wild categories factor orthogonally to $\el_\cU$.
	
\begin{prop}\label{ipa-implies-factor-orthogonally}
	Suppose $\cU$ satisfies IPA. If $\cC$ is a complete category which admits an amnestic isofibration to $\Set^X$ for some $X : \cU$ then $\cC$ factors orthogonally to $\el_\cU$. This includes the following categories:
\begin{itemize}
	\item $\Set$, $\cat{Pos}$, $\cat{Top}$, $\cat{Met}$,\footnote{Here $\cat{Met}$ uses short i.e.\ distance-nonincreasing morphisms and distances are valued in extended lower reals.}
	\item any Grothendieck topos (presented as a reflective subcategory of a presheaf category) and
	\item any category of algebras (models of an algebraic theory).
\end{itemize}
	Additionally, the collection of categories $\cC$ with this property is closed under:
\begin{itemize}
	\item formation of functor categories $\cC^\cD$ for any $\cU$-small category $\cD$,
	\item reflective subcategories and
	\item the category of algebras associated to a monad.
\end{itemize}
\end{prop}
\begin{proof}
	That such categories factor orthogonally to $\el_\cU$ follows straightforwardly from \cref{bridges-imply-factoring-orthogonally} using \cref{pullbacks-imply-bridges} and completeness to obtain bridges and using \cref{amnestic-isofibration-isomorph-equivalence} and IPA to obtain the $\isos\cC- \perp T$.
	
	Showing that each listed category has an amnestic isofibration to some $\Set^X$ follows from some application of \cref{amnestic-isofibrations-big-list}; completeness of these categories is standard.
\end{proof}

\begin{corol}\label{theorem-B-expanded}
	Assume the universe $\cU$ satisfies IPA. Let $\cC$ be any of the categories from the above \cref{ipa-implies-factor-orthogonally}, and $\cD$ be any locally $\cU$-small category. For all functors $F,G : \cC \to \cD$, all families $\alpha : \prod_{X : \cD} \hom_\cD(F(X),G(X))$ and all morphisms $h : \hom_\cC(X, Y)$, the naturality equation $G(h) \after \alpha_X = \alpha_Y \after F(h) : \hom_\cD(F(X), G(Y))$ holds.
\end{corol}
\begin{proof}
	Immediate from \cref{ipa-implies-factor-orthogonally} and \cref{transformations-are-natural}: $\cC$ factors orthogonally to $\el_\cU$ and hence also to $\Hom(\cD)$.
\end{proof}

\begin{prop}\label{upa-implies-factor-orthogonally}
	Suppose $\cU$ satisfies UPA. If $\cC$ is a complete univalent category then $\cC$ factors orthogonally to $\el_\cU$.
\end{prop}
\begin{proof}
	Follows straightforwardly from \cref{bridges-imply-factoring-orthogonally} using \cref{pullbacks-imply-bridges} and completeness to obtain bridges and using univalence to obtain $\isos\cC A \cong \1$ hence the $\isos\cC- \perp T$.
\end{proof}

\begin{prop}
	Suppose $\cU$ satisfies UPA. Any univalent category $\cC$ with all filtered colimits (and $\0_\cU \to \Ob_\cC$ contractible) factors orthogonally to $\cU$. In particular, this includes any finitely\footnote{Removing ``finitely'' seems to be nontrivial, both because of the lack of a constructive theory of sound limit doctrines as of writing and because $\varphi$-ary pushouts aren't necessarily $\kappa$-directed when $\kappa$ includes infinite sets} accessible category.
\end{prop}
\begin{proof}
	This follows from \cref{bridges-imply-factoring-orthogonally} using that univalent categories $\cC$ have $\isos\cC A \perp T$ automatically by virtue of $\isos\cC A \cong 1$, using that  that $\cC$ is $(\Prop_\cU,\1,\0_\cU)$-bridgeable and $\Prop_\cU$ is $\cU$-superconnected. $\cC$ is $(\Prop_\cU,\1,\0_\cU)$-bridgeable as $\cC^\op$ is $(\Prop_\cU,\0_\cU,\1)$-bridgeable by \cref{pullbacks-imply-bridges}, using that $\varphi$-ary pullbacks in $\cC^\op$ are filtered colimits in $\cC$ when $\varphi$ is a proposition.
\end{proof}

\begin{prop}\label{ipa-implies-select-categories-factor-orthogonally}
	If $\cU$ satisfies IPA, then the following wild categories factor orthogonally to $\el_\cU$:
	\begin{itemize}
		\item $\cU^A$ and $(\cU^A)^\op$ for any type $A$
		\item The wild category of (co)algebras of any wild functor $F : \cU^A \to \cU^A$ (assuming, in the coalgebra case, that $\cU$ has pushouts)
	\end{itemize}
\end{prop}
\begin{proof}
	$\cU^A$ and $(\cU^A)^\op$ have wide pullbacks constructed componentwise, hence by \cref{pullbacks-imply-bridges-wildly} are $(\cU,\0_\cU,\1)$-bridgeable. (In $\cU$ the $I$-ary pushout of $C \mor{f_i} B_i$ can be given by coequaliser of two morphisms $C \to C + \sum_i B_i$, and that coequaliser and $+$ can be constructed from pushout and $\0_\cU$.)
	
	For any $B : A \to \cU$, $\isos{\cU^A}B$ is equivalent to $\prod_{a:A} \isos\cU{B(a)}$ which is left-orthogonal to $\el_\cU$ by IPA. Similarly for $(\cU^A)^\op$.
	Hence by \cref{bridges-imply-factoring-orthogonally} $\cU^A$ and $(\cU^A)^\op$ factor orthogonally to $\el_\cU$.
	
	By \cref{wild-category-of-algebras}, the category of algebras of a wild functor $F : \cU^A \to \cU^A$ admits an amnestic isofibration to $\cU^A$. Similarly for the category of coalgebras (after applying opposites twice, using \cref{amnestic-isofibrations-big-list}).
	
	The wild category of $F$-algebras has its limits computed as in $\cU^A$ and the opposite of the wild category of $F$-coalgebras has its limits computed as in $(\cU^A)^\op$. The proofs that their limits (in particular, wide pullbacks) can be constructed in this way is exactly as in the 1-categorical case, appealing to \cref{awesome-wild-cat-coherence} in order to get all of the required coherence. Then \cref{bridges-imply-factoring-orthogonally} gives that these categories factor orthogonally to $\el_\cU$.
\end{proof}

\begin{prop}
	Suppose that $\cU$ is a univalent universe. Then $\cU$ satisfies UPA iff for all $A : \cU$, the map $(a \mapsto \lambda X.\lambda f.f(a)) : A \to \prod_{X:\cU} (A \to X) \to X$ is an equivalence.
\end{prop}
\begin{proof}
	Firstly suppose $\cU$ satisfies UPA. Note that by the above, the wild category $\cU$ factors orthogonally to $\el_\cU$. Then $\prod_{X:\cU} (A \to X) \to X$ is the type of transformations from the functor $-^A$ to $\id_\cU$. All such transformations are natural by \cref{transformations-are-natural}, so any $\alpha : \prod_{X:\cU} (A \to X) \to X$ satisfies $\alpha_X(f) = \alpha_X(f \after \id_A) = f(\alpha_A(\id_A))$ for all $f : A \to X$. This shows $\alpha \mapsto \alpha_A(\id_A)$ is inverse to $(a \mapsto \lambda X.\lambda f.f(a))$, so this is an equivalence.
	
	Conversely, suppose that for all $A : \cU$, the map $(a \mapsto \lambda X.\lambda f.f(a)) : A \to \prod_{X:\cU} (A \to X) \to X$ is an equivalence. Let $c : \cU \to A$ and $u : \cU$ be arbitrary. Then define $\alpha : \prod_{X:\cU} (A \to X) \to X$ as $\alpha_X(f) = f(c(\neg\mathsf{isEquiv}(f) \times u))$. Note $\alpha_A(\id_A) = c(u)$. By assumption $\alpha_X(f) = f(\alpha_A(\id_A)) = f(c(u))$ always holds. In particular, for $f = \id : A \to A$,
	\[c(\0_\cU) = c(\neg\mathsf{isEquiv}(\id_A) \times u) \equiv \alpha_X(\id_A) = \id_A(c(u)) = c(u)\]
	so $c(\0_\cU) = c(u)$. As $u$ was arbitrary, $c$ is constant, so $\cU \perp A$ for all $A : \cU$.
\end{proof}

\subsection{Impredicative universes are almost parametric}	
		
	For this subsection, suppose $\cU$ is a universe closed under arbitrary (possibly-not-$\cU$-small) products; we want to show that the parametricity condition that $\cU$ is $\cU$-superconnected almost holds.

	Recall the definitions $\modal A \defeq \prod_{X :\cU} X^A \to X$ and $\eta_A \defeq \lambda aXf.f(a) : A \to \modal A$ from \cref{impredicative-reflection-definition}.
	
\begin{lemma}\label{eta-constant-equiv-superconnectedness}
	For an inhabited large type $P$, the following are equivalent:
\begin{enumerate}
	\item $P$ is $\cU$-superconnected
	\item $\eta_P$ is constant
	\item $\modal P \cong \1$
\end{enumerate}
\end{lemma}
\begin{proof}
	(1) implies (3): let $p : P$ and $q_0,q_1 : \modal P$, then $q_0 = \const_{q_0}(p) = \const_{q_1}(p) = q_1$.
	
	(3) implies (2) as functions into $\1$ are constant. In particular, if (3) then (2) is a (homotopy) proposition also.
	
	(2) implies (1): constancy of $\eta_P$ implies there is $c : \modal P$ for which for any $p,q : P$, $A : \cU$ and function $f : P \to A$, $f(p) = \eta_P(p)(A)(f) = c(A)(f)$, so $f$ is constant with value $c(A)(f)$. As $P$ is inhabited, \cref{all-const-implies-orthogonal} implies $P \perp A$.
	
	(1) and (3) are propositions by construction, and (2) is a proposition if true (via (3)) so is a proposition, hence these bi-implications are equivalences.
\end{proof}
	
	Suppose that there is a poset $(\Prop_{\neg\neg},\leq)$ with the following properties:
\begin{itemize}
	\item $\leq$ is valued in $\cU$-small propositions
	\item $\Prop_{\neg\neg}$ is a complete lattice (including non-$\cU$-small meets and joins)
	\item The only function $f : \Prop_{\neg\neg} \to \Prop_{\neg\neg}$ with $f(\bot) = \bot$ and $f(\top) = \top$ is $\id$
	\item $\bot \neq \top$
\end{itemize}
	
	If there is a type $\Prop_\cU$ of $\cU$-small propositions which satisfies propositional extensionality (such as if $\cU$ is univalent), we can take $\Prop_{\neg\neg} = \set{\varphi : \Prop_\cU}{\varphi = \neg \neg \varphi}$ and $a \leq b$ iff $a \to b$.
	
	One might more generally try to define $\Prop_{\neg\neg}$ to be the quotient set $\set{A : \cU}{A \cong (A \to \0) \to \0}/\leftrightarrow$, but in absence of some form of propositional extensionality this set might not form a complete lattice. (The meets would be computed as a product in $\cU$; to compute the meet $\bigwedge m$ of the family $m : X \to \Prop_{\neg\neg}$ this family ought to factor through $\cU$. $m$ might not factor through $\cU$ if the quotient map from $\set{A : \cU}{A \cong (A \to \0) \to \0}$ to $\Prop_{\neg\neg}$ doesn't have a section.)
	
\begin{thm}\label{impredicatively-not-not-parametricity}
	$\Prop_{\neg\neg}$ is not not $\cU$-superconnected.
\end{thm}
\begin{proof}
	Suppose towards contradiction that $\neg (\eta_{\Prop_{\neg\neg}}(\bot) = \eta_{\Prop_{\neg\neg}}(\top))$. Let $f$ be the composite
	\[\Prop_{\neg\neg} \mor{\eta_{\Prop_{\neg\neg}}}\modal \Prop_{\neg\neg} \mor{=\eta_{\Prop_{\neg\neg}}(\top)} \Prop_{\neg\neg}\]
	and note that $f(\bot) = \bot$ so $f = \id$ by the third bullet above.
	
	Hence $\Prop_{\neg\neg}$ is isomorphic to the set of fixed points of $\eta_{\Prop_{\neg\neg}} \after (=\eta_{\Prop_{\neg\neg}}(\top)) : \modal \Prop_{\neg\neg} \to \modal \Prop_{\neg\neg}$ so the set $\Prop_{\neg\neg}$ is essentially $\cU$-small. For notational convenience we assume it is.
	
	This lets us construct the covariant endofunctor $P : \Set \to \Set$ with $P(X) = {\Prop_{\neg\neg}}^X$ and for $f : X \to Y$, $P(f)(\varphi)(y) = \bigwedge_{x\in \fibre fy} \varphi(x)$. The category of $P$-algebras is large-complete because $\Set$ is and the forgetful functor to $\Set$ creates all limits; the limit of the identity functor on $P\text{-}\mathbf{Alg}$ is an initial algebra $I \cong {\Prop_{\neg\neg}}^I$. Then by Lawvere's fixed point theorem or Cantor's diagonal argument, $\neg : \Prop_{\neg\neg} \to \Prop_{\neg\neg}$ defined by $\neg p = \bigwedge_{p = \top} \bot$ has a fixed point, which is absurd (for $p$ a fixed point of $\neg$, $p = \top$ iff $p \neq \top$).
	
	Hence $\neg \neg (\eta_{\Prop_{\neg\neg}}(\bot) = \eta_{\Prop_{\neg\neg}}(\top))$. If $\eta_{\Prop_{\neg\neg}}(\bot) = \eta_{\Prop_{\neg\neg}}(\top)$ then for any $\tau : \Prop_{\neg\neg} \to T$, define the function $f$ as $f(b) = \tau(\varphi \land b)$ so that
\begin{multline*}
	\tau(\bot) = \tau(\varphi \land \bot) = f(\bot) = \eta_{\Prop_{\neg\neg}}(\bot)_T(f) \\
	= \eta_{\Prop_{\neg\neg}}(\top)_T(f) = f(\top) = \tau(\varphi \land \top) = \tau(\varphi)~,
\end{multline*}
	so $\tau$ is constant, so $\Prop_{\neg\neg}$ is $\cU$-superconnected. As actually it is only the case that $\neg \neg (\eta_{\Prop_{\neg\neg}}(\bot) = \eta_{\Prop_{\neg\neg}}(\top))$, we unconditionally get that $\Prop_{\neg\neg}$ is not not $\cU$-superconnected.
\end{proof}
	
	I don't know if $\Prop_{\neg\neg}$ is always $\cU$-superconnected.
	
\begin{corol}\label{rpa-almost-holds-impredicatively}
	Suppose $\cU$ has $(\varphi=\top)$-realignment for each $\varphi : \Prop_{\neg\neg}$. Then $\neg\neg$RPA($\cU$).
\end{corol}
	
\begin{corol}
	Let $T : \cU$ and suppose that for any $a,b : T$ that $\neg \neg(a = b)$ implies $a = b$. Then $\Prop_{\neg\neg} \perp T$.
\end{corol}
\begin{proof}
	If $\tau : \Prop_{\neg\neg} \to T$ then as $\neg \neg (\eta_{\Prop_{\neg\neg}}(\bot) = \eta_{\Prop_{\neg\neg}}(\top))$, then $\neg \neg (\tau(\varphi) = \tau(\psi))$. Hence $\tau(\varphi) = \tau(\psi)$ and $\Prop_{\neg\neg} \perp T$.
\end{proof}
	
	In particular, this means that impredicative universes which are univalent or with realignment types automatically satisfy ``enough'' parametricity to get naturality in some restricted cases, such as the following:
	
	Let $\Set_{\neg\neg}^{\mathit{sep}}$ denote the full subcategory of $\Set$ on `$\neg\neg$-separated' sets $A$ satisfying $\forall a,b : A.\neg \neg(a = b) \to a = b$.
\begin{corol}
	Suppose $\cU$ has $(\varphi=\top)$-realignment for each $\varphi : \Prop_{\neg\neg}$. For any functors $F,G : \Set_{\neg\neg}^{\mathit{sep}} \to \Set_{\neg\neg}^{\mathit{sep}}$ and family of functions $\alpha_A : F(A) \to G(A)$ for each $\neg\neg$-separated set $A$, $\alpha$ is natural.
\end{corol}
\begin{proof}
	For any $\neg\neg$-separated sets $A$ and $T$, \cref{realigning-family-transfers-orthogonality} gives $\isos{\Set_{\neg\neg}^{\mathit{sep}}}A \perp T$. As $\Set_{\neg\neg}^{\mathit{sep}}$ has all small limits and $\Prop_{\neg\neg} \perp T$ when $T$ is $\neg\neg$-separated, \cref{pullbacks-imply-bridges} gives that $\Set_{\neg\neg}^{\mathit{sep}}$ is $(\Prop_{\neg\neg},\top,\bot)$-bridgeable. \cref{bridges-imply-factoring-orthogonally} and $\Prop_{\neg\neg} \perp T$ hence give that $\Set_{\neg\neg}^{\mathit{sep}}$ factors orthogonally to each $\neg\neg$-separated set $T$. In particular, for $A,B : \Set_{\neg\neg}^{\mathit{sep}}$, $\hom(A,B)$ is $\neg\neg$-separated also, so \cref{transformations-are-natural} lets us conclude that $\alpha$ is necessarily natural.
\end{proof}

\section{Models of the axioms} \label{section-A5}

	\emph{[References only section \S2 and subsections \S4.0, \S4.1.0 and \S4.2.]}

	The previous sections have established that parametricity axioms, in particular the realignment parametricity axiom (see \cref{axiom-rpa}), are sufficient to derive powerful and useful parametricity results. However, and axiom is useless without models. As IPA is a consequence of RPA by \cref{rpa-implies-ipa} and UPA is equivalent to RPA plus univalence by \cref{rpa-plus-univalence-equals-upa}, focus will primarily be on models of RPA.
	
	Most models considered are constructed in three steps. Firstly, the base model $\cS$ is extended into a presheaf model $[\cC^\op,\cS]$. Secondly, a universe $\cU$ in $\cS$ is lifted to a universe $\widetilde{\cU}$ of $[\cC^\op,\cS]$; this is then shown to have realignment or univalence as appropriate. Thirdly, a (usually reflective) subuniverse $\widetilde{\cU}^\modal$ of $\widetilde{\cU}$ is produced, and $\widetilde{\cU}^\modal$ is shown to satisfy the realignment/univalence and orthogonality conditions needed for it to model the parametricity axiom.
	
\begin{figure}[b]
\begin{center}
\begin{tabular}{|c|c|c|c|c|} \hline
	Universe
	& $\cU$ & $\Delta\cU$ & $\widetilde\cU^\modal$ & $\widetilde\cU$ \\ \hline
	Lives in
	& $\cE$ &$[\cC^\op,\cE]$&$[\cC^\op,\cE]$&$[\cC^\op,\cE]$\\
	Satisfies IPA
	& ?      & ?         & Yes       & ? \\ 
	Is univalent
	& ?      & Iff $\cU$ & Iff $\cU$ & Iff $\cU$ \\ 
	Has $\widetilde\2$-realignment
	& N/A    & No        & Yes       & Yes \\
	Satisfies AC/LEM
	& ?      & Iff $\cU$ & No        & No \\ 
	Has subobject classifier
	& ?      & Iff $\cU$ & No        & Iff $\cU$ \\
	Has propositional resizing
	& ?      & No        & Iff $\cU$ & Iff $\cU$ \\
	Satisfies CC/LPO
	& ?      & Iff $\cU$ & Iff $\cU$ & Iff $\cU$ \\ 
	Has quotients/HITs/etc.
	& ?      & Iff $\cU$ & Partial   & Iff $\cU$ \\ \hline
\end{tabular}
	\caption{Table of universes in a model of IPA.}\label{figure-universe-table}
\end{center}\vspace{-12pt}
\end{figure}
	A summary of the properties these universes typically possess is given in \cref{figure-universe-table}.
	
	A `?' denotes that this property may vary between choices of $\cU$. The `Partial' in the last row refers to \cref{subuniverse-HITs}: that if $\cU$ has enough quotient/higher inductive types, then $\widetilde\cU^\modal$ has inductive types that typically only eliminate to types in $\widetilde\cU^\modal$ (or more generally $\modal$-modal types), and may not agree with the inductive types computed in a larger universe. Above, $\cV$ is said to have a subobject classifier iff there is some $\Omega \in \cV$ classifying $\cV$-small subobjects, and to have propositional resizing iff all (large) propositions are $\cV$-small.
	
	There are also two previously-studied models of type theory which are shown to each have universes modelling the Univalent Parametricity Axiom. In Cohesive HoTT \cite{RealCohesiveHoTT}, the internal universe of discrete ($\smallint$-modal) objects often satisfies UPA. Also, the cubical assemblies model \cite{CubicalAssembliesUemura} of HoTT validates UPA for the universe of modest assemblies.
	
	Models constructed by gluing are not considered here. Such models are used to prove canonicity for cubical type theory \cite{CubicalNormalisation} and allow one to internalise a form of logical relations, the main tool used in relational parametricity.
	
\subsection{Realignment in presheaf categories}
	To construct models of RPA in $\PSh\cC$, it is necessary that $\PSh\cC$ has $\varphi$-realignment types for enough propositions $\varphi$. 
	
	Let $\cU$ be a universe in $\Set$ and $\cC$ be a category in $\Set$.  A universe $\widetilde \cU$ in $\PSh\cC$ is defined following the Hofmann-Streicher lifting \cite{HofmannStreicherUniverse}.
	Recall that for a presheaf $F : \PSh\cC$, that the slice category $\PSh\cC / F$ is equivalent to the presheaf category $\PSh{\operatorname{elts}(F)}$ for $\operatorname{elts}(F)$ the category of elements of $F$, whose objects are pairs $(c : \cC, x : F(c))$ and morphisms $(c,x) \to (c',x')$ are morphisms $f : c \to c'$ such that $F(f)(x') = x$.
	
	The presheaf $\widetilde \cU$ is defined by
\begin{align*}
	\widetilde \cU(c) &\defeq \hom_{\cat{Cat}}((\cC/c)^\op, \cU) \\
	\widetilde \cU(f : c \to c') &: \hom_{\cat{Cat}}((\cC/c')^\op, \cU) \to \hom_{\cat{Cat}}((\cC/c)^\op, \cU) \\
	\widetilde \cU(f : c \to c') &\defeq x \mapsto x \after (\cC/f)^\op
\end{align*}
	and the type family $\el_{\widetilde \cU}$, seen as a presheaf on $\operatorname{elts}(\widetilde \cU)$, is given by
\begin{align*}
	\el_{\widetilde \cU}(c : \cC, x : (\cC/c)^\op \to \cU) &\defeq
	x(\id_c) \\
	\el_{\widetilde \cU}(f : (c, x) \to (c', x')) &: x'(\id_{c'}) \to x' (f) \\
	\el_{\widetilde \cU}(f : (c, x) \to (c', x')) &\defeq 
	x'(f : \hom_{(\cC/c')^\op}(f,\id_{c'}))
\end{align*}
	noting in the bottom two lines that $x = x' \after (\cC/f)^\op$ and hence $x(\id_c) = x'(f)$.
	
	This construction can be done for an arbitrary type family.
	
\begin{prop}\label{presheaf-topoi-universes-realignment}
	Let $\cU$ be a universe in $\Set$, $\bbP$ be a family of $\cU$-small sets, and $\cC$ be a category in $\Set$.
	If in $\Set$, $\cU$ has $\varphi$-realignment for all $\varphi : \bbP$, then in $\PSh\cC$, $\widetilde \cU$ has $\varphi$-realignment for all $\varphi : \widetilde \bbP$.
\end{prop}
\begin{proof}
	This is proved by Proposition 10 of Uemura \cite{CubicalAssembliesUemura}, taking $\mathsf{Cof} = \bbP$. Uemura's axiom 10 holding for $\mathsf{Cof}$ and $\cU$ is equivalent to the category $\cU$ having $\varphi$-realignment for all $\varphi : \mathsf{Cof}$. The proof doesn't use axioms 6, 7 and 9, or that $\cU$ is impredicative.
\end{proof}
	
	This proof is valid constructively, which will be important for application to the category of assemblies later.
	
\begin{corol}\label{presheaf-topoi-decidable-presheaf-realignment}
	Let $\cU$ be a universe in $\Set$ and $\cC$ be a category in $\Set$. Then $\widetilde \2$ is a realigning $\widetilde \cU$-family for the universe $\widetilde \cU$.
\end{corol}
\begin{proof}
	Immediate from the preceding theorem, that $\cU$ has both $\0_\cU$- and $\1$-realignment, and that the elements $\const_0, \const_1$ of $\widetilde\2$ have $\el_{\widetilde\2}(\const_0) \cong \Delta\0_\cU \cong \0_{\widetilde\cU}$ and $\el_{\widetilde\2}(\const_1) \cong \Delta\1 \cong \1$.
\end{proof}
	
	Note that $\widetilde \2(c)$ can be identified with the set of sieves $S$ on $c : \cC$ for which a morphism $f$ into $c$ is either in $S$ or not in $S$. In particular, if LEM holds in $\Set$, $\widetilde \2$ is the subobject classifier $\Omega$ of $\PSh\cC$. Sometimes $\widetilde\2$ is denoted as $\Omega_{dec}$ (e.g.\ Definition 8.3 of \cite{OrtonPittsAxioms}).
	
	It is also known that, if $\Set$ satisfies the axiom of choice, then any Grothendieck topos over $\Set$ has $\varphi$-realignment for all propositions $\varphi : \Omega$ \cite[Corollary 4.3.3]{RealignmentForGrothTopoi}, with the equivalence to the notion of realignment used herein given by Lemmas 5.1.5 and 5.1.6 of that paper.
	
\subsection{Parametricity axioms in reflective subuniverses}\label{section-axioms-in-reflective-subuniverses}
	
	We now proceed to obtain models of RPA of a particular form: as reflective subuniverses of universes in presheaf categories.
	
\subsubsection{Generalities regarding reflective universes}
	
\begin{prop}\label{reflective-subuniverses-give-models}
	Let $\cU$ be a universe and $(\varphi_p)_{p : \bbP}$ be a realigning $\cU$-family of propositions for $\cU$.
	Let $(A_i)_{i:I}$ be a $\cU$-small family of inhabited $\cU$-small types,
	and $\modal$ be the modality generated by nullifying the $(A_i)_{i:I}$. If $\bbP$ is $\modal$-connected then $\cU^\modal$ satisfies RPA.
\end{prop}
\begin{proof}
	As the subuniverse $\cU^\modal \subseteq \cU$ is closed under isomorphism, $\isos{\cU^\modal} A \cong \isos \cU A$, so if $\cU$ has $\varphi$-realignment then so does $\cU^\modal$.
	
	Let $\varphi$ be a proposition in $\cU$. For each $i:I$, as $A_i$ is inhabited, $(A_i \to \varphi) \leftrightarrow \varphi$, so $A_i \perp \varphi$. Hence $\varphi$ is $\modal$-modal, so in $\cU^\modal$, and $(\varphi_p)_{p : \bbP}$ is a realigning $\cU$-family for $\cU$.
	
	Lastly, if $\modal \bbP$ is $\modal$-connected, then $\bbP \perp A$ for any $A : \cU^\modal$.
\end{proof}
	
\begin{corol}\label{reflective-subuniverses-give-upa-models}
	Let $\cU$ be a univalent universe and $\modal$ be the modality formed by nullifying the $\cU$-small types $(A_i)_{i:I}$.
	If all $A_i$ are inhabited and there is some $A_i$ which is a set containing unequal points $a_0 \neq a_1$ then UPA holds for $\cU^\modal$.
\end{corol}
\begin{proof}
	If $\cU$ is univalent, $\cU$ has $\varphi$-realignment for all types $\varphi$, so by the above theorem if $\mathsf{hProp}_\cU$ is $\modal$-connected then $\cU^\modal$ satisfies RPA. \cref{prop-is-orthogonal-corollary} implies that $\mathsf{hProp}_\cU$ is $\modal$-connected and \cref{rpa-plus-univalence-equals-upa} gives that as $\cU$ is univalent and satisfies RPA, it satisfies UPA.
\end{proof}
	
	Also, note that $\cU^\modal$ has HITs which eliminate into $\modal$-modal types:
	
\begin{prop}\label{subuniverse-HITs}
	Let $\cU$ be a universe which has HITs (resp.\ QITs) and $\modal$ be the modality formed by nullifying the $\cU$-small types $(A_i)_{i:I}$.
	Then the reflective subuniverse $\cU^\modal$ has HITs (resp.\ QITs) restricted to have \emph{small elimination} wherein the induction principle is restricted to land in type families in $\cU^\modal$.
\end{prop}
\begin{proof}
	To any HIT or QIT $\alpha(x:X)$ parametrised by $x:X$, define a new HIT/QIT $\alpha'(x:X)$ which has the constructors of $\alpha(x:X)$ and the constructors of $\modal$. As the constructors include those of $\modal$, the produced type must be $\modal$-modal. Eliminating from $\alpha'$ requires eliminating the constructors of $\alpha$ and also proving that the output types are all $\modal$-modal, which (as a type can be $\modal$-modal in at most one way) is equivalent to eliminating the constructors of $\alpha$, restricted to eliminating into types that are $\modal$-modal.
\end{proof}
	
\begin{remark}
	It is not generally the case that the $\cU^\modal$-HITs agree with the HITs: for example, if some $A_i$ is $\2$ then the $\cU^\modal$-inductive type for $\1 + \1$ is $\modal \2 \cong \1$, not $\2$. Parameters not in $\cU^\modal$ can also pose a problem: given $B : \cU$, the inductive type $\alpha$ that has a single unary constructor $B \to \alpha$ will become $\modal B$ as a $\cU^\modal$-type.
\end{remark}
	
\subsubsection{Models in presheaf categories}
	
	Let $\FinNE$ be the category of finite nonempty sets. In what follows $\FinNE$ could be replaced by any small category $\cC$ such that $\cC$ has finite products, all objects of $\cC$ have a morphism from $\1$, some object has multiple distinct morphisms from $\1$, and for which ``$f: 1 \to b$ factors through $g : a \to b$'' is a decidable property of morphisms.
	
\begin{thm}\label{presheaves-model-rpa}
	Let $\cU$ be a universe of sets in $\Set$. Let $\modal$ be the modality in $\PSh\FinNE$ which nullifies $\yon n$ for each $n \in \FinNE$. Then
	the universe $\widetilde \cU^\modal$ in $\PSh\FinNE$ satisfies RPA. Moreover, the universe $\Delta\cU$ is included as a subuniverse of $\widetilde{\cU}^\modal$.
\end{thm}
\begin{proof}
	Firstly, we wish to apply \cref{reflective-subuniverses-give-models} in $\PSh\FinNE$. Note $(\yon n)_{n : \Delta \FinNE}$ is a $\widetilde{\cU}$-small family of inhabited types. Also, $(\el_{\widetilde \2}\varphi)_{\varphi : \widetilde \2}$ is a realigning $\widetilde\cU$-family of propositions for $\widetilde\cU$ by \cref{presheaf-topoi-decidable-presheaf-realignment}.
	
	Instead of applying \cref{reflective-subuniverses-give-models} directly to the family $(\el_{\widetilde \2}\varphi)_{\varphi : \widetilde \2}$, it will be applied to the subfamily $(\el_{\widetilde \2}(b = \yon 1))_{b : \yon \2}$ formed by restricting along the morphism $(- = \yon 1) : \yon \2 \to \widetilde \2$ (which concretely can be defined as an element of $\hom_{\cat{Cat}}((\FinNE/\2)^\op, \2)$ by sending morphisms $f : \mathbf{n} \to \2$ whose image includes $1$ to $1$ and other morphisms to $0$).
	
	As this family includes the propositions $\0_{\widetilde\cU}$ and $\1$, and $\yon \2$ is $\modal$-connected (on account of being in the generating family of nullified types), $\widetilde \cU^\modal$ satisfies RPA.
	
	To see that $\Delta\cU$ is included in $\widetilde \cU^\modal$, it suffices that $\prod_{A : \Delta \cU} \prod_{C : \Delta \FinNE} \yon C \perp A$. Using that dependent products over $\Delta X$ are equivalent to products over $X$, this can be checked for each $A$ and $C$ individually.
	
	For any set $A$ in $\cU$ and any object $C$ of $\FinNE$, we see in $\PSh\FinNE$ that naturally in $D : \FinNE$:
\begin{align*}
	(\Delta A)(D)
	&\equiv (\Delta A)(C \times D)\\
	&\cong \hom(\yon (C \times D), \Delta A)\\
	&\cong \hom(\yon C \times \yon D, \Delta A)\\
	&\cong (\Delta A)^{\yon C}(D)
\end{align*}
	with these isomorphisms composing to the $D$-component of the diagonal map $\Delta A \to (\Delta A)^{\yon C}$, so $\yon C \perp \Delta A$.
\end{proof}
	
	From a universe $\cU$ in $\Set$, this constructs three universes $\Delta\cU, \widetilde\cU^\modal, \widetilde\cU$ in $[\FinNE^\op,\Set]$ with $\widetilde\cU^\modal$ satisfying IPA. However, this proof is constructive, so can be applied to other topoi besides $\Set$, including $[\FinNE^\op,\Set]$. This gives nine universes in $[\FinNE^\op,[\FinNE^\op,\Set]]$, five of which satisfy IPA, and two modalities (associated to nullifying $\angles{m \mapsto n \mapsto \hom(m,k)}_{k : \FinNE}$ or $\angles{m \mapsto n \mapsto \hom(n,k)}_{k : \FinNE}$). This suggests that parametricity can be stacked and may itself behave parametrically, but we do not investigate this further.
	
\begin{remark}\label{models-over-CZF}
	The presheaf model constructed above can be used to give a model of IPA in CZF or IZF (from a universe therein), as these are closed under a presheaf interpretation \cite[Section 6]{PresheafModelsCST}. However, this presheaf interpretation doesn't in general necessarily contain the representable presheaves. To show that it does, it's enough to show that each $\yon n$ for $n : \FinNE$ bijects with a set in $V$. This is \emph{essentially} as, writing $\ul{0},\cdots,\ul{n-1}$ for the global points of $\yon n$, the function $f : \yon n \to \cP(n)$ given by $k \in f(m)$ iff $m = \ul{k}$ is injective, and so image of $f$ is a set in $V$.\footnote{For general $\cC$ this doesn't work (e.g.\ if $\cC$ is a nontrivial groupoid), but could be fixed by allowing a set of atoms and working in CZFA/IZFA. Taking $A$ to be the set of atoms of $\Set$, one can take $A' \defeq A + \sum_{c : \cC} \yon c$ to be the set of atoms of $\PSh\cC$ and modify the iterated powerset construction $X \mapsto \cP(X)$ to instead use $X \mapsto A' + \cP(X)$.}
\end{remark}
	
	It was noted in \cref{lem-sad} that LEM implies that orthogonality ($\perp$) is trivial, and so a nontrivial universe $\cU$ cannot satisfy both RPA and LEM. However, it is still possible for two universes to coexist with a smaller one satisfying LEM or AC contained in a larger one satisfying RPA:
	
\begin{prop}\label{constant-universes-nice}
	Let $\cU$ be a universe in $\Set$. If $\cU$ contains a classifier for $\cU$-small subobjects, satisfies LEM, satisfies RPA, or satisfies AC, then so does $\Delta\cU$ in $\PSh\FinNE$.
\end{prop}
\begin{proof}
	Note that the diagonal functor $\Delta : \Set \to \PSh{\cC}$ preserves indexed (co)products, $2$, $\exists$, $\forall$, $\to$, and so on. As the properties ``$\cU$ contains a classifier for $\cU$-small subobjects'', ``$\cU$ satisfies LEM'', ``$\cU$ satisfies RPA'' and ``$\cU$ satisfies AC'' of a family of sets $\cU$ can all be phrased in terms of these connectives preserved by $\Delta$, if these properties held for $\cU$ in $\Set$ then they also hold for $\Delta\cU$ in $\PSh\FinNE$.
\end{proof}
	
	Lastly, for illustration purposes, we give a description of the $\widetilde\cU^\modal$-small types. These are precisely the types which are both $\widetilde{\cU}$-small and which are $\modal$-modal. A presheaf $F : \FinNE^\op \to \Set$ is $\widetilde{\cU}$-small iff $F$ factors through the inclusion $\cU \hookrightarrow \Set$. A presheaf $F : \FinNE^\op \to \Set$ is $\modal$-modal iff it is constant, as nullifying at $\yon n$ implies that the the function $\hom(\yon k,F) \cong \hom(\yon k \times \yon n,F)$ induced by the projection $\yon k \times \yon n \to \yon k$ is an isomorphism, which in particular implies $F(!_n) : F(\1) \cong F(n)$.
	
	This in particular implies that the global points functor $\hom_{\PSh\FinNE}(\1,-)$ in $\PSh\FinNE \to \Set$ sends the internal category $\widetilde\cU^\modal$ to a category equivalent to $\cU$.
	
	More generally, let $I$ be a type and $(X_i)_{i:I}$ be a type family over $I$. For the type family $X$ to be $\widetilde\cU$-small (i.e.\ a pullback of $\el_{\widetilde\cU}$), it is necessary and sufficient that for each $c : \hom(\yon n, I)$ that $c^*X : \PSh\FinNE /\yon n \cong \PSh{\FinNE/n}$ is valued in $\cU$-small sets (up to a family of isomorphisms parametrised in $(n,c)$). $(X_i)_{i:I}$ is moreover $\widetilde\cU^\modal$-small iff for any $k,n$ in $\FinNE$ the function $X(n) \to X(n \times k) \times_{I(n \times k)} I(n)$ induced by the total space projection $X \to I$ and the product projection $n \times k \to n$ is an isomorphism.

\subsubsection{Models in \texorpdfstring{$\infty$}{∞}-topoi}
	
	Recall that classically any $(\infty,1)$-topos $\cE$ has a presentation as a model category for which it models HoTT with strict univalent universes \cite{ToposStrictUnivalentUniverses}.
	
	Let $\cube$ be some $1$-category with finite products for which $\hom(1,-)$ is faithful and conservative, all objects of $\cC$ have a morphism from $\1$, and with an object $\bbI$ with two distinct points e.g.\ the category $\cat{FinSet}_{\neq\emptyset}$ of nonempty finite sets.
	
	We shall construct a $(\infty,1)$-topos analogue of the model of type theory from \cref{presheaves-model-rpa}. For each $(\infty,1)$-topos $\cE$, morphisms $U_\kappa^\cube$, $U_\kappa^p$ and $\Delta U_\kappa^\cE$ in a presentation of $[\cube^\op,\cE]$ exist which represent universes that play analogous roles to $\widetilde \cU$, $\widetilde \cU^\modal$ and $\Delta \cU$.
	
\begin{thm}\label{upa-models-in-grothendieck-topoi}
	Assume the axiom of choice. Let $\kappa$ be an inaccessible cardinal and $\cE$ be a locally $\lambda$-presentable $(\infty,1)$-topos for $\lambda < \kappa$ regular. Then $\cE$ has a morphism $U_\kappa^\cE$ satisfying univalence and for which the relatively $\kappa$-presentable morphisms of $\cE$ are the pullbacks of $U_\kappa^\cE$.
	
	There is a presentation of $[\cube^\op,\cE]$ as a type theoretic model topos for which there are morphisms $\Delta U_\kappa^\cE, U_\kappa^p, U_\kappa^\cube$ with:
\begin{enumerate}
	\item $\Delta U_\kappa^\cE$ is internally a pullback of $U_\kappa^p$ along an embedding
	\item $U_\kappa^p$ is internally a pullback of $U_\kappa^\cube$ along an embedding
	\item $U_\kappa^\cube$ is a univalent universe in the sense of Definition 5.1 of \cite{ToposStrictUnivalentUniverses} and is closed under $\Sigma$ types, $\Pi$ types, binary sum types and path types, and contains $0$,$1$,$2$,$\bbN$ and $S^n$
	\item $U_\kappa^p$ satisfies UPA
	\item $\Delta U_\kappa^\cE$ and $U_\kappa^\cE$ are equivalent over $\cE$ in the sense that $[\cube^\op,\cE](\Delta -,\Delta U_\kappa^\cE)$ and $\cE(-,U_\kappa^\cE)$ are equivalent $\infty$-functors $\cE^\op \to \infty\cat{Grpd}^\to$
\end{enumerate}
\end{thm}
\begin{proof}
	The main statement of this theorem and (3) are both contained in Theorem 11.2 of \cite{ToposStrictUnivalentUniverses}.
	
	(2) and (4) follow from \cref{reflective-subuniverses-give-upa-models} by taking $U_\kappa^p$ to internally be the subuniverse on objects $A$ for which $\yon \bbI \perp A$ holds internally for $\bbI$ the interval object of $\cube$; that the two global points of $\yon \bbI$ are unequal follows from every object of $\cC$ having a global point. (It is not given that this subuniverse is reflective as $U_\kappa^\cube$ isn't stated to be closed under HITs.)
	
	(5) follows from that the diagonal functor $\Delta : \cE \to [\cube^\op,\cE]$ is fully faithful as $\cube^\op$ has terminal object hence is weakly contractible. (1) follows from that $\Delta U_\kappa^\cE$ is internally a pullback of $U_\kappa^\cube$ as $\Delta$ preserves relatively $\kappa$-presentable morphisms (and is pullback via an \emph{embedding} as $\Delta U_\kappa^\cE$ is univalent as $\Delta$ is a locally cartesian closed $\cE$-indexed functor (hence preserves univalence of type families)); that this embedding factors through the embedding from (2) amounts to showing that internally $\yon\bbI \perp \delta A$ for all $A$ in $U_\kappa^\cE$, which can be done using the same proof as the last paragraph of \cref{presheaves-model-rpa}.
\end{proof}
	
\begin{remark}
	The notion of universe used by \citeauthor{ToposStrictUnivalentUniverses} \cite{ToposStrictUnivalentUniverses} is relative to a chosen model category presenting type theory and corresponds to classifying a specified notion of fibred structure. It is stronger than the notion of universes used herein, although it seems plausible that $U_\kappa^p$ and $\Delta U_\kappa^\cE$ are universes in that stronger sense also.
\end{remark}
	
\subsubsection{Models via cohesive HoTT}
	
	Recall Axiom C2 of Cohesive HoTT \cite{RealCohesiveHoTT}:
\begin{defn}[Axiom C2 of Cohesive HoTT]
	In the context of cohesive HoTT, axiom C2 is said to hold (for a universe $\cU$) when there is a type family $R :: I \to \cU$ such that a crisp type $A :: \cU$ is discrete (qua $(-)_\flat : \flat A \to A$ being an equivalence) iff $R_i \perp A$ for all $i:I$ and, additionally, there is some $r : \prod_{i:I} R_i$ and some $i_0 : I$ and $r_0, r_1 : R_{i_0}$ such that $R_{i_0}$ is a set and $r_0 \neq r_1$.
\end{defn}
	
\begin{thm}
	Let $\cU$ be a univalent universe satisfying axiom C2. The subuniverse $\cU_{\mathsf{discrete}}$ of types which are discrete satisfies UPA.
\end{thm}
\begin{proof}
	Note that by definition (specifically, Definition 8.2 of \cite{RealCohesiveHoTT}), a type $A : \cU$ is discrete iff $R_i \perp A$ for all $i:I$. Hence \cref{reflective-subuniverses-give-upa-models} immediately gives UPA.
\end{proof}
	
	The corresponding modality $\modal$ is referred to as ``shape'' $\smallint$ in cohesive HoTT.
	
	Note that in particular for any $A :: \cU$, $\flat A$ is in $\cU_{\mathsf{discrete}}$, so the universe $\mathsf{Disc}$ of crisp discrete types is a subuniverse of $\cU_{\mathsf{discrete}}$. The axiom C2 is also consistent with the axiom $\flat$LEM stating that LEM holds in $\mathsf{Disc}$.	

\subsection{Realisability Models}
	
	It is unfortunately the case that the parametricity axioms fail in the category of assemblies with the standard choice of universe.
	
\begin{prop}\label{assemblies-fail-rpa}
	For any nontrivial PCA $\bbA$, IPA is false in the impredicative universe $\mathbf{PER}$ in $\cat{Asm}(\bbA)$.
\end{prop}
\begin{proof}
	It is sufficient to find PERs $A,B$ and a function $\isos{\mathbf{PER}} A \to B$ which isn't constant.
	
	For a PER $A$, $\isos{\mathbf{PER}} A$ is the assembly described as follows: the underlying set consists of pairs $(S,e)$ for $S$ a PER and $e : |S| \cong |A|$ an isomorphism of PERs, and $a \in \bbA$ realises $(S,e)$ iff $\mathsf{fst}~a$ tracks $e : |S| \to |A|$ and $\mathsf{snd}~a$ tracks $e^{-1} : |A| \to |S|$.
	
	Let $A = \bbA$. Then $a$ realises $(A,\id) \in \isos{\mathbf{PER}}\bbA$ iff for all $x : \bbA$, $\mathsf{fst}~a~x = x$ and $\mathsf{snd}~a~x = x$. If $a$ in addition realises $(B,e) \in \isos{\mathbf{PER}}\bbA$, then as $\mathsf{fst}~a$ tracks $e$, $e([x]) = [x]$, and as $e$ is invertible, $(B,e) = (\bbA,\id)$.
	
	Now define $R$ to be the PER where $a~R~b$ is true when $( a\text{ realises }(A,\id) \in \isos{\mathbf{PER}}\bbA ) \leftrightarrow ( b\text{ realises }(A,\id) \in \isos{\mathbf{PER}}\bbA )$, and define $f : \isos{\mathbf{PER}}\bbA \to R$ by taking $(B,e)$ to the equivalence class of any realiser of $(B,e)$. This function is tracked by $\id$, and is nonconstant as there are non-identity isomorphisms out of $\bbA$ (such as $\bbA \cong (\1 \times \bbA)$ with the standard encoding).
\end{proof}
	
\begin{remark}
	For some PCAs, there is stronger failure of parametricity results. \citeauthor{PolynatInPER} has shown \cite{PolynatInPER} that for a well-chosen combinatory algebra $\bbA$, there are non-standard numbers in $\prod_X X^X \to X^X$ in the PER semantics over $\bbA$, and direct computation shows that this PER is isomorphic to the assembly internally computed by $\prod_{X:\cU} X^X \to X^X$ for $\cU$ the universe of PERs over $\bbA$. In contrast, it is noted there that $\prod_{X:\cU} X^X \to X^X$ is standard for PCAs with a strong equality combinator (some $\delta$ such that $\delta abxy$ is $x$ if $a=b$ and $y$ otherwise), such as $(\bbN,\varphi_-(-))$.
\end{remark}
	
	There are two potential solutions to this problem: either try to select another impredicative universe in $\cat{Asm}(\bbA)$ which does satisfy the parametricity axiom, or modify the category of assemblies to get models where RPA does hold. We take the latter route.
	
	Fortunately, we can still use assemblies to get a model of the parametricity axiom, and this model will still embed $\mathbf{PER}$.
	
\begin{thm}\label{assemblies-presheaf-model}
	The category of internal functors $[\FinNE^\op,\cat{Asm}(\bbA)]$ contains an impredicative universe $\cU$ which satisfies RPA.
	Moreover, the externalisation of this internal category $\cU$ is equivalent to the category $\mathbf{PER}_\bbA$ of PERs over $\bbA$.
\end{thm}
\begin{proof}
	Immediate from \cref{presheaves-model-rpa} and the discussion immediately following, applied in the internal logic of $\cat{Asm}(\bbA)$.
\end{proof}
	
\begin{thm}
	In Uemura's cubical assemblies model \cite{CubicalAssembliesUemura} of realisability, UPA holds for the universe of modest assemblies $\cU$ (and any reflective subuniverse thereof).
\end{thm}
\begin{proof}
	Work internal to the category of assemblies. Let $\cube$ be the category of cubes used in the model, $I = \nabla 2$ be the assembly with two points $0,1$ with are both realised by all members of the PCA, and $\Delta I$ be the constant presheaf valued in $I$. As this is a constant presheaf, is discrete and has a fibration structure i.e.\ is interpreted as a type. For any $a,b : I$, $a = b$ is a subterminal PER so $I$ is locally $\mathbf{PER}$-small; $\Delta I$ is similarly locally $\cU$-small. Hence, by \cref{rpa-plus-univalence-equals-upa} and univalence of $\cU$, to conclude UPA it suffices to show that $\Delta I$ is $\cU$-superconnected.
	
	To show this, we need that $[\![A : \cU \vdash \Delta I \perp A]\!]$. As $\PSh\cube/\cU \cong \PSh{\int_\cube\cU}$ (the category of elements of $\cU$), this is equivalent to asking that, internal to $\PSh{\int_\cube\cU}$, that $u^* \Delta I \perp \cE$ where $u^*$ is the pullback functor (and in particular $u^* \Delta I$ is the constant $I$-valued presheaf on $\int_\cube\cU$) and $\cE$ is the family of $\cU$-small types, indexed over $\cU$. $\cE$ in particular is valued in $\mathbf{PER}$ and $u^* \Delta I$ is well-supported, so \cite[Proposition 21]{CubicalAssembliesUemura} the diagonal function $\cE \to (u^* \Delta I \to \cE)$ is an isomorphism internal to $\PSh{\int_\cube\cU}$, hence $u^* \Delta I \perp \cE$ as desired.
	
	Lastly let $\cV$ be a reflective subuniverse of $\cU$. $\cU$ is univalent so $\cV$ is. Given $A : \cV$ and $\cU \perp A$ then, as $\cV$ is a retract of $\cU$,  $\cV \perp A$: for any $f : \cV \to A$, $f = f \after \modal \after \iota = \const_a \after \iota = \const_a$ for a $a : A$.
\end{proof}

\section{Discussion} \label{section-A6}

\subsection{Related work}
	
	Parametricity is usually formulated in a relational guise following Reynolds' relational parametricity \cite{ReynoldsRelationalParametricity}, but there is precedent for a functor-based formulation of parametricity \cite{FunctorialPolymorphism,LogicForParaPoly}.
	
	This work takes a semantically-inspired approach to parametricity, axiomising the properties required to obtain parametricity results. This contrasts somewhat with previous work \cite{InternalParaCubical,ParametricQuantifiers,ComputationalInterpretationOfParametricity,PresheafModelOfParametricTypeTheory} that augments the syntax directly and adds pervasive rules. These include by adding a substructural interval variable $\bbI$
	\cite{InternalParaCubical,PresheafModelOfParametricTypeTheory}, comonadic modalities \cite{ParametricQuantifiers}, or primitive relations and hypercubes of terms \cite{ComputationalInterpretationOfParametricity}. Some of these allow one to apply parametricity to itself \cite{PresheafModelOfParametricTypeTheory,ComputationalInterpretationOfParametricity}, and the notion of `bridge' has also previously been used for parametricity results \cite{InternalParaCubical,ParametricQuantifiers}.
	
	Fully coherent impredicative encodings of higher inductive types have also previously been investigated---\citeauthor{ImpEncodingsPaper} \cite{ImpEncodingsPaper} constructed coherent impredicative encodings for several HITs, albeit with elimination rules restricted to types of bounded h-level. Progress removing these h-level restrictions has been made for some HITs \cite{ImpEncodingsBlog}, although a complicated encoding was still required. The present work indicates that plausibly, in the presence of univalence, the na\"ive encodings for HITs obtain their full induction principles.
	
	The notion of a `parametricity axiom' has been used \cite{ParametricHOASForMechanisedSemantics,ProofsForFreeParametricityForDependentTypes} to refer to an axiom schema that for any closed term and type $a : \alpha$ that the instance of relational parametricity corresponding to $a : \alpha$ holds. Notably, this doesn't apply to open terms. The results we obtain provide a more powerful alternative to the relational parametricity schema, and may be useful for obtaining stronger results regarding parametric higher-order abstract syntax.
	
	This work is close in spirit to \citeauthor{ParametricityViaCohesion}'s approach \cite{ParametricityViaCohesion}, which obtains parametricity results in Cohesive HoTT with sufficient cohesion, formulated through postulating a strictly bipointed weakly connected type $I$. The current work differs from this in some key aspects: the parametricity theorems obtained are in the context of a framework that easily scales to complex structures without having to apply parametricity individually at each step; and no cohesion structure is required (although a $\smallint$-like modality is helpful), which enables our results to automatically also hold in more general settings of impredicative universes and stably locally connected ($\infty$-)toposes.
	
	Because the current work can be carried out in a traditional type theory without any additional judgmental structure (unlike other works \cite{InternalParaCubical,ParametricQuantifiers,ParametricityViaCohesion}), the standard semantics for MLTT can be immediately used and applied. Further, because this system applies to possibly-non-definable terms of the theory, parametricity results can be applied to functors whose well-definedness relies on additional axioms such as countable choice, as long as such are semantically justified.\footnote{For example, presheaf topoi over a topos satisfying countable choice (such as $\Set$) also satisfy countable choice, so choosing a (sufficiently nontrivial) cohesive presheaf topos over $\Set$ will also satisfy countable choice, and hence both countable choice and Parametricity will be satisfied in the model.}
	
\subsection{Future work}
	
	This work lays the foundations for a new approach to parametricity results, which can hopefully be integrated cleanly into mathematical practice. Although I'm optimistic that this is useful (it can even be directly implemented into proof assistants without modification) it hasn't been stress-tested. Is the parametricity axiom convenient to work with in practice; is it beneficial to have in a proof assistant?
	
	Much of the metatheory of the parametricity axiom has been studied, but a key question remains open: is asserting that universes $\cU_i$ are contained in parametric universes $\cV_i$ a conservative extension? That is, for $\cT'$ the extension of $\cT$ adjoining parametric universes, given closed terms $\vdash_\cT A : \cU_i$ and $\vdash_{\cT'} a : A$, are there also closed terms $\vdash_\cT a' : A$ and $\vdash_{\cT'} p : a = a'$? If so results following from the axiom can't actually \emph{require} the axiom. This holds over MLTT with extensional equality ---\cref{presheaves-model-rpa} constructively gives presheaf models, which then model extensional type theory--- but applying this directly for intensional type theory (with UIP) runs into coherence difficulties.
	
	It's unclear how this notion of parametricity relates to the traditional technique of relational parametricity. It seems plausible that the parametricity axiom could be used to obtain internal forms of relational parametricity; it's not clear to me what relationship the parametricity axiom and external relational parametricity might have. Can the parametricity axiom be used to derive internal relational parametricity? There are a couple of ways to make this precise, such as interpreting a logic for parametric polymorphism \cite{LogicForParaPoly} using the parametricity axiom and interpreting relational parametricity in the logic. 
	
	A key property of many type theories is that all expressions reduce to normal forms, and that judgemental equality can be tested by directly comparing normal forms; this provides both decidability of judgemental equality and information on the possible structure of proofs e.g.\ any proof of $\exists n : \bbN. \varphi(n)$ first proves $\varphi(k)$ for some $k \in \bbN$. Adding axioms to the theory can break the second of these properties (though fortunately not the first), so there's interest in giving a computational interpretation to axioms which restores this nice behaviour of normal forms (most notably, the construction of cubical type theory as an extension of homotopy type theory \cite{HoTTBook} which has normalisation \cite{CubicalNormalisation}). Is there a computational interpretation of the parametricity axiom?
	
	In \cref{impredicatively-not-not-parametricity}, it was shown that impredicative univalent universes $\cU$ don't not satisfy the parametricity axiom. Do such $\cU$ satisfy the parametricity axiom?
	
	In \cref{section-axioms-in-reflective-subuniverses}, models of the parametricity axiom in the reflective subuniverses $\cU^\modal$ are given (the collection of types $A$ with $\bbI \perp A$). If $\bbI \perp \0$ and $\bbI \perp \2$ then $\cU^\modal$ is closed under finite sums. $\cU^\modal$ has coequalisers, quotients, and (ordinary, quotient or higher) inductive types (\cref{subuniverse-HITs}), but only for elimination to types in $\cU^\modal$; these may not agree with the ``actual'' quotients/etc.\ in $\cU$. In the presheaf models we consider, $\bbI$ is a tiny object (meaning $-^\bbI$ has a \emph{right} adjoint) so \emph{closed} types are closed under colimits (this is similar to Theorem 6.21 and Lemma 8.10 of \cite{RealCohesiveHoTT} which imply in cohesive HoTT that discrete types in crisp contexts are closed under coequalisers). Is it possible that the universe $\cU^\modal$ is closed under actual quotients, (higher) inductive types, and so on?
	
	IPA gives a universe $\cU$ which satisfies various useful parametricity results, but this can't necessarily be applied to itself: there needn't be a universe $\cV$ containing $\cU$ which satisfies IPA also. It would be nice to improve on this. One can iterate the model construction of \cref{presheaves-model-rpa} to get any finite number of layers of parametricity corresponding to nullifying objects $\bbI, \bbI', \bbI''\cdots$; can one have infinitely many dimensions of parametricity (which can be quantified over), so that parametricity results can be applied to parametric universes uniformly?
	
	Using the univalent parametricity axiom, it's possible to talk about fully coherent $\infty$-functors between fully coherent $\infty$-categories (\cref{section-full-coherence}), provided that the $\infty$-categories are locally $\cU$-small and have enough colimits. It's not possible to directly talk about small fully coherent $\infty$-categories in this way, but perhaps it's possible to talk about them indirectly? In particular, assuming the univalent parametricity axiom for $\cU$, is it possible to detect when a wild functor from a $\cU$-small $1$-category is the Yoneda embedding?

\newpage
\printbibliography	
\end{document}